\documentclass[aps,prresearch,reprint,superscriptaddress,amsmath,amssymb,floatfix,longbibliography]{revtex4-2}

\usepackage{graphicx}
\newsavebox{\fittobox}
\newcommand{\fitto}[2]{\sbox{\fittobox}{#2}\ifdim\wd\fittobox>#1\relax\resizebox{#1}{!}{\usebox{\fittobox}}\else\usebox{\fittobox}\fi}
\usepackage{booktabs}
\usepackage{xcolor}
\usepackage{algpseudocode}
\usepackage{etoolbox}
\makeatletter
\newcounter{algorithm}
\renewcommand{\thealgorithm}{\arabic{algorithm}}

\def\fps@algorithm{tbp}\def\ftype@algorithm{4}\def\ext@algorithm{loa}
\def\fnum@algorithm{Algorithm~\thealgorithm}
\newenvironment{algorithm}{\@float{algorithm}}{\end@float}
\newcommand{\alg@caption}[1]{\refstepcounter{algorithm}\hrule height 0.8pt\kern 2pt
  {\raggedright\noindent\textbf{Algorithm~\thealgorithm}\ #1\par}\kern 2pt\hrule\kern 2pt}
\AtBeginEnvironment{algorithm}{\let\caption\alg@caption}
\AtEndEnvironment{algorithm}{\par\kern 2pt\hrule}
\makeatother
\usepackage[hidelinks]{hyperref}
\makeatletter\def\theHALG@line{\thealgorithm.\arabic{ALG@line}}\makeatother

\newcommand{\tb}[1]{$#1\times$}               
\newcommand{\epsc}{\varepsilon_c}
\newcommand{\var}{\operatorname{var}}

\begin{document}

\title{A spiral of silence in temporal group interactions slows consensus\\ and shifts it toward the majority}

\author{Christos Charalambous}
\email{charalambous.christos.2@ucy.ac.cy}
\affiliation{Department of Economics, University of Cyprus, Nicosia, Cyprus}

\date{\today}

\begin{abstract}
People often keep quiet in a group when they expect the others to disagree. We study how this selective silence affects the merging of two opinion camps of unequal size when people meet in small groups that form, last and dissolve. In a meeting, members move to the mean of the opinions they hear if these lie within a confidence bound, so silent members are pulled but pull nobody. Members learn how much disagreement to expect from the voices they hear, never from silence, and speak less when they expect more. This norm's strength is calibrated to survey data. A person alone with $K-1$ members of the other camp can move them only if the confidence bound exceeds $d\sqrt{2/K}$, where $d$ is the distance between the camps. This bound, known for fixed hypergraphs, also holds for groups that change in time and no matter who speaks. We prove that it is the exact threshold for consensus if each camp starts with a single opinion, groups mix at random and people decide independently whether to speak. In contact data from two schools and a workplace, the threshold with everyone speaking lies just below $d\sqrt{2/K}$ for the largest groups in which one person meets only the other camp. Silence affects when the camps merge and where the final opinion lies, more than whether they merge. At the calibrated strength it barely moves the threshold, but it makes consensus two to three times slower near it and moves the final opinion toward the majority. Mostly because the minority keeps quiet when it first meets the other camp, its weight in the final opinion falls about a tenth below its share of the population, and by almost half under strong norms. Silence decides whether the camps merge in only two cases: when one or two people connect them, and when there is barely enough time to merge. A silence in which everyone expects disagreement lasts for a time that grows exponentially with the norm's strength.
\end{abstract}

\maketitle

\section{Introduction}\label{sec:intro}

People do not always say what they think. In a meeting, a class or a dinner with friends, many keep quiet when they expect the others to disagree. \citet{NoelleNeumann1974} argued that this can feed on itself. People who believe that they hold a minority view speak less, so the view seems rarer than it is, and even fewer people voice it. Surveys find that the link between the support people perceive for their opinion and their willingness to speak out is weak but reliable. A meta-analysis of 66 studies reports a mean correlation of $R=0.10$, which rises to $0.29$ when the people one would talk to are family, friends or neighbors \citep{Matthes2018}.

Most of this talk happens in small groups that form, meet for a while and dissolve, such as classes, project teams, committees and groups of friends. Data from wearable sensors show that most such groups are small, that many recur, and that large groups are rare and brief \citep{Cencetti2021,Iacopini2024,Mastrandrea2015,Stehle2011}. Models of opinion change have long described influence between pairs of people \citep{Deffuant2000,Hegselmann2002,Castellano2009,Flache2017}. In a group, however, influence is not a sum of pairs \citep{Battiston2020,Battiston2026}. Group interactions have been studied with nonlinear consensus \citep{Neuhauser2020,Sahasrabuddhe2021}, majority rules \citep{Noonan2021} and social contagion \citep{Iacopini2019} on hypergraphs. \citet{Hickok2022} extended bounded confidence to groups, so that a group pulls its members to its mean opinion only when the opinions in it are close enough together. They also proved that two camps linked only by small groups can stay apart forever. Group rules of this kind change the transition between consensus and polarization \citep{Schawe2022}, and whether larger groups help or hinder consensus depends on how the spread of opinions in a group is measured \citep{Schawe2022,Agostinelli2026}. Groups also change in time. \citet{Agostinelli2026} let groups split and merge according to the opinions of their members, and \citet{Zarei2024} show that bursts of contacts slow down the Deffuant model and keep more opinions alive. In face-to-face data, group interactions are bursty and have memory, within and across group sizes \citep{Cencetti2021,Gallo2024}, and consensus on temporal hypergraphs can be slower than on their static versions \citep{Neuhauser2021}.

A second line of work asks who speaks. In the models of \citet{Gaisbauer2020} and \citet{Banisch2022}, agents learn from the approval and disapproval of others whether to express an opinion that does not change, and \citet{Castillo2026} study this process on clustered networks. Agent-based models of the spiral of silence read the opinion climate from those who speak \citep{SohnGeidner2016,Sohn2022,Ross2019}. \citet{SohnGeidner2016} find that a spiral reaches the whole population only when people observe large parts of it, and \citet{Sohn2022} finds that on networks of everyday size spirals stay local. Other models let people say something different from what they think \citep{Ye2019,Kaminska2025}. \citet{Aranda2024} let silent agents listen without passing their view on. A single silent agent can then cut a network in two, and private opinions can agree while the voiced ones look divided. \citet{CentolaWillerMacy2005} show how unpopular norms can survive when people judge the climate from small local samples. On hypergraphs, \citet{Yao2026} add a spiral of silence to a diffusion model with binary opinions, and \citet{Liu2025} include members who receive information but do not pass it on.

Reading the climate only from those who speak, and silent agents who still listen, are therefore not new ideas. To our knowledge, however, no model brings together (i) bounded-confidence opinion change in groups, applied to what is actually heard, (ii) a decision to speak that is learned meeting by meeting from voices only, so that silence itself is never seen, (iii) groups that form, last and dissolve, synthetic or taken from contact data, and (iv) a calibration to survey data. \citet{Gaisbauer2020} keep opinions fixed (``Change in opinion is not included'') and suggest that ``a combination of models of opinion change and opinion expression might be in order in a multi-layer network approach''. This paper builds such a combination. Expression in our model is honest, in the sense that a speaker always states its current opinion. Any gap between what people think and what a group hears comes only from who speaks.

We ask when influence inside groups lets two opinion camps merge, and how this changes when people may keep their views to themselves. The paper makes four contributions.
\begin{enumerate}
\item We propose a model that combines the four parts above. It contains known models as special cases: the group bounded-confidence model of \citet{Hickok2022} when everyone speaks, the Deffuant model \citep{Deffuant2000} when groups are pairs, and the expression model of \citet{Gaisbauer2020} and \citet{Castillo2026} when opinions are fixed and silence is counted as in their models (net feedback).
\item We extend a known bound and put it to use. A lone member of the other camp can move a group of $K$ people only if the confidence bound exceeds $d\sqrt{2/K}$, where $d$ is the distance between the camps. \citet{Hickok2022} proved this for fixed hypergraphs in which everyone speaks. Because what people hear is a part of their group, it also holds for groups that change in time and for any rule about who speaks. For camps that start as points, we prove that the bound is the exact threshold when groups keep mixing at random and people decide independently whether to speak (Proposition~2). For spread camps and contact data, it is a benchmark that we set before the runs.
\item We show that silence changes when the camps merge and where they land more than whether they merge. At the calibrated strength it barely moves the threshold, but it makes consensus two to three times slower near the transition and moves the final opinion toward the majority, mostly because of when people are silent. An exact identity and a rule for who pulls whom show why. Silence decides whether the camps merge only where a bridge rests on one or two people or where the time available is about one to three times what the merge needs. Under strong norms, silence that cannot be seen sustains itself and can prevent consensus, which silence that is counted, as in net feedback, does not.
\item We test the bound in contact data from a high school, a primary school and a workplace. A handful of meetings sets the threshold, in one school two meetings per pass among about $10^5$ groups. Strong norms act much like removing these meetings, and a bridge that rests on a single person is used up because that person falls silent after crossing over.
\end{enumerate}

Table~\ref{tab:related} places the model among related models. Section~\ref{sec:model} describes the model and its calibration, Sec.~\ref{sec:analysis} gives the analytical results and Sec.~\ref{sec:results} the simulations. Section~\ref{sec:discussion} discusses what they mean and how they compare with empirical studies, and Sec.~\ref{sec:conclusion} sums up the findings, the limitations and the next steps. Appendix~\ref{app:algorithm} gives the algorithm of the model, Appendix~\ref{app:escape} derives the escape times of Sec.~\ref{sec:escape}, Appendix~\ref{app:robust} summarizes the robustness checks and further checks, and Appendix~\ref{app:proof} proves Proposition~2. The Supplemental Material (SM) \cite{SM}, which includes Refs.~\cite{Holme2012,Matthes2010,Kianercy2012,Morris1991,Garimella2017,Musco2018,Bail2018,Matias2019}, holds the full description of the model, the empirical basis of each of its parts, a comparison of its results with empirical findings, the mean-field analysis, two interventions and the data behind the further checks.

\begin{table*}[!t]
\caption{Related models. $^{a}$Agents move on a grid in \citet{SohnGeidner2016}, and the network is fixed in \citet{Sohn2022}.}\label{tab:related}
\centering
\small
\begin{tabular}{p{0.29\linewidth}p{0.12\linewidth}p{0.07\linewidth}p{0.13\linewidth}p{0.22\linewidth}}
\toprule
Model & Opinions change & Groups & Groups change & Silence\\
\midrule
\citet{Gaisbauer2020}; \citet{Banisch2022}; \citet{Castillo2026} & no & no & no & learned from approval and disapproval\\
\citet{Cabrera2021}; \citet{Vilone2024} & no & no & no & from the climate among neighbors\\
\citet{SohnGeidner2016}; \citet{Sohn2022} & strength only & no & partly$^{a}$ & threshold; climate from those who speak\\
\citet{Ross2019} & no & no & no & fixed threshold; climate from those who speak\\
\citet{Ye2019}; \citet{Kaminska2025} & yes & no & no & none; expressed $\neq$ private\\
\citet{Aranda2024} & yes (averaging) & no & no & fixed rule; silent agents listen\\
\citet{Liu2025} & yes (group average) & yes & no & fixed rates\\
\citet{Yao2026} & yes (binary) & yes & no & fixed thresholds; climate of neighbors\\
\citet{Hickok2022}; \citet{Schawe2022} & yes (bounded confidence) & yes & no & none\\
\citet{Zarei2024} & yes (bounded confidence) & no & yes (bursts of contacts) & none\\
\citet{Agostinelli2026} & yes (bounded confidence) & yes & yes (driven by opinions) & none\\
\textbf{This paper} & \textbf{yes (bounded confidence)} & \textbf{yes} & \textbf{yes} & \textbf{learned from voices; silence not seen}\\
\bottomrule
\end{tabular}
\end{table*}

\section{Model}\label{sec:model}

\subsection{Overview}

\begin{figure*}[!t]
\centering
\includegraphics[width=\textwidth]{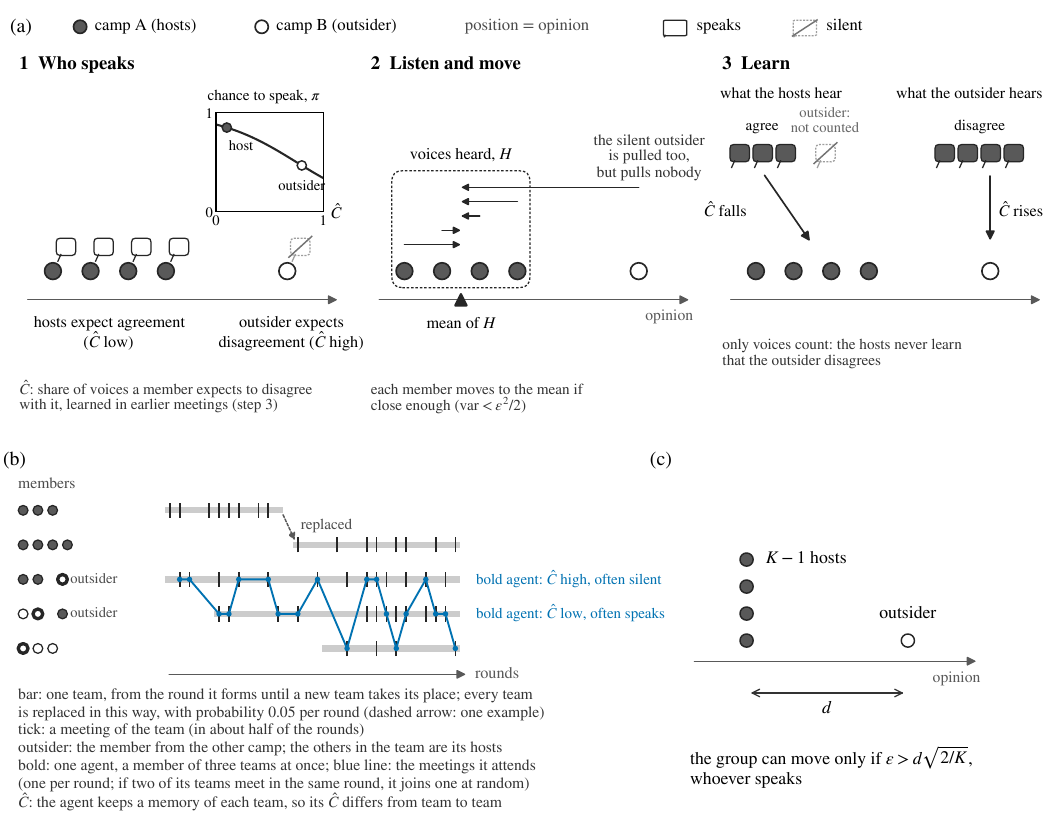}
\caption{The model. (a) One meeting of a group with four hosts of camp $A$ (filled) and one outsider of camp $B$ (open), placed by opinion. Step 1: each member speaks with probability $\pi=\sigma(a_0-\beta\hat C)$, where $\hat C$ is the share of voices it expects to disagree with it, and the inset shows $\pi$ at the calibrated norm. Step 2: each member hears the voices of the speakers, $H$. If $H$ and its own opinion have a variance below $\varepsilon^2/2$, it moves to their mean \citep{Hickok2022}. Silent members are pulled but pull nobody. Step 3: members update $\hat C$ from the voices they heard. Silence is not counted, so the hosts do not learn that the outsider disagrees. (b) Teams over time. Each row is a team, from the round it forms until a new team takes its place (dashed arrow: one example). Every team is replaced in this way, with probability 0.05 per round. The ticks are its meetings, in about half of the rounds. The bold agent belongs to three teams at once, and the blue line marks the meetings it attends, one per round. If two of its teams meet in the same round, it joins one of them at random. It is the outsider in one team and a host in another. Since $\hat C$ mixes a memory of each team with a general expectation [Eq.~\eqref{eq:mix}], it expects disagreement in the first team and agreement in the second. (c) A lone outsider at distance $d$ from $K-1$ hosts. The heard set has variance $d^2/K$, so the group can move only if $\varepsilon>d\sqrt{2/K}$. A heard set is part of a group, so this holds for any rule about who speaks.}
\label{fig:model}
\end{figure*}

The model has $N$ agents in two communities, and each agent holds a continuous opinion. Agents meet in small groups, and every meeting has three steps (Fig.~\ref{fig:model}(a)). First, the members decide at the same time whether to speak, using what they learned in earlier meetings. Second, every member, whether it spoke or not, updates its opinion from what it heard. Third, every member updates what it expects about disagreement, using the voices it heard. Who meets whom is set by a structure of groups that changes in time (Fig.~\ref{fig:model}(b)) and is either synthetic or taken from contact data. The model comes in a minimal version with ten parameters and in a full version that adds teams that last (Table~\ref{tab:params}). Appendix~\ref{app:algorithm} gives one run and one meeting in pseudocode. A description following the ODD protocol, common in agent-based modeling \citep{Grimm2020}, is given in the SM, together with a table of the empirical basis of each part of the model, with references.

\subsection{Agents and camps}

A share $r$ of the agents belongs to community $B$, the minority ($r=0.3$ unless stated), and the rest to community $A$. Each community is also an opinion camp. Opinions lie in $[-1,1]$ and start at
\begin{equation}
x_i(0)=\operatorname{clip}_{[-1,1]}\big(\varsigma_i\,x_0+\xi_i\big),\qquad \xi_i\sim\mathcal N(0,s_0^2),
\label{eq:init}
\end{equation}
with $\varsigma_i=+1$ in $A$ and $-1$ in $B$, $x_0=0.5$ and $s_0=0.2$. The camps start at distance $d=2x_0=1$, each with a spread $s_0$ around its center. Multiplying all opinions, the confidence bound and $s_0$ by the same factor leaves the dynamics unchanged, so $x_0$ only sets the scale. Opinion camps that coincide with social groups are common, since people associate mostly with others like them \citep{McPherson2001}. The Gaussian shape and the spread $s_0$ are modeling choices, and $s_0$ is varied from 0 to 0.3 in the checks.

\subsection{Who meets whom}\label{sec:meet}

\textbf{Minimal model.} In every round the agents are drawn into groups. Group sizes $k=2,\dots,k_{\max}$ follow $P(k)\propto q^{\,k-2}$ with $k_{\max}=6$ and $q=0.6$, so pairs and triads are most common, as in face-to-face data \citep{Cencetti2021,Iacopini2024}. These sizes are close to those of freely forming conversation groups, which have two, three, four and five members in 54\%, 27\%, 14\% and 5\% of cases and rarely more \citep{Dunbar1995}. Here the shares are 43\%, 26\%, 16\%, 9\% and 6\% for two to six members. Each group has a home community ($A$ with probability $1-r$). Each member comes from the home community with probability $1-m$ and from the other community with probability $m$, so that groups form mostly within a community, as in most social settings \citep{McPherson2001}. We use a mixing of $m=0.05$, 0.1 and 0.2. In these synthetic teams, 9\%, 18\% and 32\% of a member's group-mates come from the other community. In the contact data the share is 1\% in the high school and 4--7\% in the primary school, so our values range from about the primary school to much more mixed settings. There are $N/\langle k\rangle$ groups per round, and an agent drawn into two groups attends only the first. Groups are drawn anew in every round, so they have no lasting identity and no memory.

\textbf{Full model.} The full model replaces the groups of each round by teams that recur. There are $\operatorname{round}(o\,N/\langle k\rangle)$ teams, drawn as above, so each agent belongs to $o=3$ teams on average. In each round the teams are visited in random order. A team meets with probability $a=0.5$, its members who are not already in a meeting attend, and the meeting is held if at least two attend. At the end of each round each team is replaced by a new one with probability $1-p$, so with $p=0.95$ a team lasts 20 rounds on average. This gives groups that recur and have a memory, as in face-to-face data \citep{Gallo2024}. The values of $o$, $a$ and $p$ are set by hand. All three enter the sensitivity analysis, and $p$ is varied up to 1 (Appendix~\ref{app:robust}). Long-lasting contacts slow down spreading on temporal networks \citep{Masuda2013}, but in our model lasting teams do not slow consensus when everyone speaks (SM). Unless stated otherwise, results are for the full model, and the minimal model gives the same picture (Appendix~\ref{app:robust}).

\textbf{Contact data.} In Sec.~\ref{sec:schools} the meetings come from contact data recorded with wearable sensors in two schools and a workplace \citep{Mastrandrea2015,Stehle2011,Genois2018}. As in Refs.~\citep{Cencetti2021,Iacopini2024}, the meetings of a round are the maximal cliques of the contact graph in one 20-second window. This infers groups from pairwise proximity, an approach that has been questioned \citep{Peixoto2026}. A clique that is seen again later is the same team, so team memory builds up over its meetings. The cliques of a round are visited in random order, and a person who is in two cliques of the same window attends only the first. This happens in 8\% (workplace), 13\% (high school) and 23\% (primary school) of the windows in which a person has a contact. Section~\ref{sec:schools} also builds the groups in two other ways. Windows without any contact are left out, so nights and weekends are skipped. A run starts at a random round of the recording and goes through the data several times. One such pass covers the whole recording once, and each pass is followed directly by the next.

\subsection{Speaking}

The members of a meeting decide at the same time. Member $i$ speaks with probability
\begin{equation}
\pi_i=\sigma\big(a_0-\beta\,\hat C_i\big),\qquad \sigma(u)=\frac{1}{1+e^{-u}},
\label{eq:speak}
\end{equation}
where $\hat C_i\in[0,1]$ is the share of disagreeing voices that $i$ expects in this meeting and $a_0$ is a baseline propensity to speak. The weight $\beta$ sets how much the expected disagreement matters. It plays the role of the fear of isolation in the spiral of silence. The expectation mixes a memory of the team $\tau$ with a general expectation,
\begin{equation}
\hat C_i=w_{i\tau}\,C_{i\tau}+(1-w_{i\tau})\,C_i,\qquad w_{i\tau}=\frac{f_{i\tau}}{f_{i\tau}+f_0},
\label{eq:mix}
\end{equation}
where $f_{i\tau}$ counts the earlier meetings of team $\tau$ that $i$ attended and $f_0=1$. In a new team an agent relies on its general experience, and in a familiar team on the history of that team, in line with the view that the climate for speaking up is partly a shared belief of a team \citep{Edmondson1999}. Surveys point the same way. Willingness to speak out follows the perceived climate among family and friends more closely than the climate in society \citep{Matthes2018}. The weight $w_{i\tau}$ is the one that a Bayesian observer gives to $f_{i\tau}$ meetings of a team when its prior is worth $f_0$ meetings. In the minimal model there is no team memory and $\hat C_i=C_i$.

The logistic form follows from a choice between the benefit of contributing and an expected social cost, with random noise in utility (a logit choice). The same benefit--cost structure underlies a model of self-censorship online \citep{CharalambousTsakas2026}. A probability, rather than a threshold, matches the weak but consistent link found in surveys \citep{Matthes2018}, and a threshold is the limit $\beta\to\infty$. The expectation $\hat C$ is the agent's reading of the opinion climate \citep{NoelleNeumann1974}. People often misread the views of their peers, so $\hat C$ is learned from what can be observed instead of being set equal to the true distribution of opinions. Members decide from what they learned before, and not from what is said in the current meeting, so the model needs no assumption about who speaks first. A version in which members decide in turn is one of the robustness checks (Appendix~\ref{app:robust}). With $\beta=0$, silence is random. All agents share the same $a_0$ and $\beta$, although the climate matters less to those who are certain of their view (SM). Three options add such differences: differences in talkativeness, conviction, and a norm that weighs less on members with extreme views, as a simple proxy for certainty (Appendix~\ref{app:robust}).

\subsection{Listening and opinion change}

Let $S_e$ be the set of speakers of meeting $e$, and let $H_i=S_e\cup\{i\}$ be what member $i$ hears, together with its own view. Every member, speaker or silent, updates
\begin{equation}
x_i\;\leftarrow\;x_i+\mu\,\big(\bar x_{H_i}-x_i\big)\qquad\text{if } |H_i|\ge 2 \text{ and } \var(H_i)<\frac{\varepsilon^2}{2},
\label{eq:opinion}
\end{equation}
and keeps its opinion otherwise. Here $\bar x_{H_i}$ is the mean and $\var(H_i)$ the sample variance of the opinions in $H_i$ (with denominator $|H_i|-1$, as in Ref.~\citep{Hickok2022}), all members use the opinions held at the start of the meeting, and $\mu=1$.

This is the group bounded-confidence rule of \citet{Hickok2022}, applied to what is heard. When everyone speaks, it is their model on a hypergraph that changes in time. When groups are pairs, it is the Deffuant model with confidence bound $\varepsilon$, because for a pair $\var=\frac12(x_i-x_j)^2$. If the voices of a group are close together, every speaker moves to their mean. If they are too spread out, no speaker moves. A silent member moves when its own opinion and the voices pass the test together, which can happen in both cases. No sum of pairwise pulls behaves in this way, and this is what makes the model higher-order. The model is higher-order through this rule, not through a fixed structure of groups \citep{Bick2023}, since the minimal model needs no fixed hypergraph, only the groups that meet in each round. What a meeting adds over separate pairs is that all its members hear the same voices at the same time. Silent members listen and can change their minds, but they do not pass their views on, so a silent member is pulled but pulls nobody. This is how silence acts on opinions. Group rules based on the range of opinions in a group ($\max-\min<\varepsilon$) predict the opposite effect of group size, because one dissenter blocks the whole group \citep{Schawe2022,Agostinelli2026}. Under the variance rule a lone outsider weighs less in a larger group, which is the basis of the bound in Sec.~\ref{sec:analysis}.

Experiments support this rule in part. People move toward the opinions they meet, and in some experiments this pull weakens as opinions grow far apart \citep{Moussaid2013}, while in others it does not \citep{Takacs2016}. The SM lists further studies. A confidence bound is a stylized form of the first finding, and the form used by the models we extend \citep{Deffuant2000,Hegselmann2002,Hickok2022}. That a group pulls only when its voices are close together matches the strong pull of a unanimous majority and its loss when a single member dissents \citep{Asch1955}. That silent members can change their minds matches the finding that comments which people only read change both what they think others think and their own opinion \citep{Neubaum2017}. With $\mu=1$ a member moves all the way to the mean of what it hears, whereas in experiments on advice people move on average 39\% of the way toward a single advice \citep{Bailey2023}. A meeting here stands for a whole conversation rather than a single piece of advice, and the bound does not depend on $\mu$. With $\mu=0.4$, and with a soft bound in which the pull fades as the voices spread out, the main results stay (Appendix~\ref{app:robust}).

\subsection{Learning what to expect}\label{sec:learning}

After the update, each member $i$ looks at the other members who spoke. If $n_i\ge1$ of them spoke and $d_i$ of them are further than $\varepsilon$ from $x_i$, it observes $o_i=d_i/n_i$ and updates
\begin{equation}
C_{i\tau}\leftarrow C_{i\tau}+\lambda\,(o_i-C_{i\tau}),\qquad C_i\leftarrow C_i+\lambda\,(o_i-C_i),
\label{eq:learn}
\end{equation}
with $\lambda=0.2$. If nobody else spoke, nothing is learned. A voice counts as disagreeing when it lies further than $\varepsilon$ from the listener, which is what disagreement means in a pair, where such a voice could not move the listener. This follows social judgment theory, in which one latitude of acceptance separates the positions that can persuade from those that are rejected \citep{SherifHovland1961}. A fixed distance of 0.5, or half of $\varepsilon$, changes the shift of the threshold by at most 0.007 (Appendix~\ref{app:robust}). This delta rule is the simplest form of reinforcement learning, and posting online follows a rule of this kind, since people post more often when their posts earn approval \citep{Lindstrom2021}. The rate $\lambda=0.2$ is set by hand, and 0.05 and 0.5 give about the same shifts (Appendix~\ref{app:robust}). Reading the climate from the voices one meets is the quasi-statistical sense of \citet{NoelleNeumann1974}. A silent member gives no signal and counts neither as agreement nor as disagreement. Online, most users never post (about 80\% in four health communities \citep{vanMierlo2014}), so their silence cannot be seen. Face to face it partly can, which the visibility option below tests. If one camp stays silent, the others hear only their own camp, while the silent camp hears only the other side. Expectations can then drift away from the true opinions in the room. This is pluralistic ignorance \citep{Prentice1993,CentolaWillerMacy2005}, but in our model it has to emerge from who speaks, since it is not built into the rule.

Each run starts with a warm-up of 50 rounds in which everyone speaks and opinions do not change, so that agents learn the climate they would see if everyone spoke. The speaking rule is then switched on. Without the warm-up the shift of the threshold is nearly the same (Appendix~\ref{app:robust}). Runs with synthetic groups last up to 3000 rounds and stop early when no opinion moves by more than $10^{-6}$ in 200 rounds.

Two options test the role of unseen silence (Sec.~\ref{sec:strong}). With a visibility $\nu\in[0,1]$, each silent member counts, with weight $\nu$, as a voice that does not disagree. Then $o_i=d_i/(n_i+\nu\,(k-1-n_i))$ in a meeting of size $k$, and a meeting in which nobody else speaks teaches ``no disagreement'' at rate $\nu\lambda$. The rule above is the case $\nu=0$, and $\nu=1$ counts silence as agreement. Under net feedback \citep{Gaisbauer2020}, each other member present counts $+1$ if it voiced disagreement, $-\eta$ if it voiced agreement and $0$ if it was silent. With frozen opinions, pairs and fixed teams, net feedback with $\eta=1$ follows the same mean-field equations as the models of \citet{Gaisbauer2020} and \citet{Castillo2026} (SM), and $\nu=1$ is exactly net feedback with $\eta=0$.

\subsection{Calibration}\label{sec:calib}

For each $\beta$ on a grid, $a_0$ is set so that members speak in 87.5\% of their meetings. Then the correlation between perceived support, $1-\hat C$, and speaking is measured in the simulated meetings, and $\beta$ is chosen where it equals the meta-analytic value $R=0.10$ \citep{Matthes2018}. This gives $\beta=2.67$ and $a_0=2.01$ ($N=500$, $\varepsilon=0.6$, $r=0.3$). A member then speaks with probability 0.88 when it expects no disagreement, 0.66 when it expects half of the voices to disagree with it, and 0.34 when it expects all of them to disagree. At twice the calibrated $\beta$, the last two values fall to 0.34 and 0.03. The inset of Fig.~\ref{fig:model}(a) shows the whole curve. The speaking share is an upper reference. In a survey of the Pew Research Center, 86\% of adults in the United States were willing to discuss a political issue (government surveillance) in at least one in-person setting, and fewer in any given setting \citep{Hampton2014}. Appendix~\ref{app:robust} repeats the calibration for 60\%, 75\% and 80\%.

Besides the average of 0.10, the meta-analysis reports 0.29 for close ties (Sec.~\ref{sec:intro}) and 0.34 at most. Calibrating in the same way to the close-ties value of 0.29 gives $\beta=6.3$ and $a_0=2.18$, which is 2.35 times the calibrated $\beta$. The largest value, 0.34, gives 2.8 times. The correlation also depends on the regime. With the calibrated $\beta$ it is 0.10 in runs that reach consensus but 0.26 in runs in which the camps stay apart, and in such runs 0.29 and 0.34 are reached already at about 1.1 and 1.3 times the calibrated $\beta$. The survey range thus extends to between 1.3 and 2.8 times the calibrated $\beta$, depending on the regime. We also run 2, 4 and more times the calibrated value, written \tb{2}, \tb{4} and so on, and we call this multiple the strength of the norm. For close ties, such as classmates and teammates, \tb{2} lies within the survey range of the correlation in the regime used for the calibration, though not in polarized runs, and it gives odds of speaking far above those found in a survey (Sec.~\ref{sec:calibrated}). Strengths of \tb{4} and more lie beyond it in every regime. They stand for settings with a much stronger norm, such as moralized issues or repressive settings, and they show what strong norms can do rather than what they usually do. One limit of the calibration is that the meta-analysis mostly measures the stated willingness to speak, often in hypothetical situations, and not observed speaking.

These targets fix $\beta$ only roughly. The survey correlation is measured across respondents and the model's across simulated meetings, and the model's value depends on the setting in which it is measured. With the speaking share fixed at 87.5\%, the $\beta$ that gives $R=0.10$ lies between about 0.8 and 1.9 times the calibrated value in runs that reach consensus ($\varepsilon=0.6$--0.7, $m=0.05$ and 0.2), and below 0.6 times in polarized runs (SM). We therefore treat the calibrated $\beta$ as a reference point within a plausible range, from about half to about three times its value, and we report the main results at several strengths, up to eight times the calibrated value. The odds of speaking found in a survey, which the calibration did not use, point to the lower part of this range (Sec.~\ref{sec:calibrated}). The speaking share points the other way, since lower shares give larger effects of silence (Appendix~\ref{app:robust}), so 87.5\% is the conservative choice. Figures with the norm strength on an axis shade the range from 0.5 to 3 times the calibrated $\beta$.

\begin{table*}[!t]
\caption{Parameters. The minimal model draws new groups in every round and has no team memory.}\label{tab:params}
\centering
\small
\begin{tabular}{lp{0.42\linewidth}ll}
\toprule
Symbol & Meaning & Value & Role\\
\midrule
\multicolumn{4}{l}{\emph{Minimal model}}\\
$N$ & number of agents & 500 (500--4000) & size\\
$r$ & share of the minority community $B$ & 0.3 (0.5) & scenario\\
$s_0$ & initial spread of the camps & 0.2 & fixed\\
$k_{\max}$, $q$ & largest group size, decay of group sizes & 6, 0.6 & fixed (varied)\\
$m$ & mixing between the communities & 0.05, 0.1, 0.2 & scenario\\
$\varepsilon$ & confidence bound (variance threshold $\varepsilon^2/2$) & -- & control\\
$a_0$ & baseline propensity to speak & 2.01 & calibrated\\
$\beta$ & weight of expected disagreement & 2.67 (\tb{0}--\tb{8}) & calibrated\\
$\lambda$ & learning rate & 0.2 & fixed\\
\midrule
\multicolumn{4}{l}{\emph{Full model (replaced by contact data in Sec.~\ref{sec:schools})}}\\
$o$ & teams per agent & 3 & fixed\\
$a$ & probability that a team meets in a round & 0.5 & fixed\\
$p$ & persistence of teams & 0.95 (0.95--1) & fixed (varied)\\
$f_0$ & familiarity scale of team memory & 1 & fixed\\
\midrule
\multicolumn{4}{l}{\emph{Fixed by design}}\\
$x_0$ & center of the camps & 0.5 & scale\\
$\mu$ & speed of opinion change & 1 & as in \citet{Hickok2022}\\
$\delta$ & distance at which a voice counts as disagreeing & $\varepsilon$ & tied\\
$T_w$, $T$ & warm-up rounds, main rounds & 50, 3000 & procedure\\
\midrule
\multicolumn{4}{l}{\emph{Options (off by default)}}\\
$\nu$ & visibility of silence & 0 & Sec.~\ref{sec:strong}\\
$\eta$ & weight of approval under net feedback & -- & Sec.~\ref{sec:strong}\\
\bottomrule
\end{tabular}
\end{table*}

\subsection{Versions, controls and measures}

Every result is compared across four versions, run on the same meetings and the same initial opinions. In the first, \emph{everyone speaks}. In \emph{random silence}, the overall speaking share is the same as in the selective run, and in \emph{random silence per agent} each agent has the same speaking share as in the selective run. The fourth, \emph{selective silence}, is the model itself. The differences between them split any effect of silence into three parts: the amount of silence (from everyone speaking to random silence), who is silent (from random silence to random silence per agent) and when they are silent (from random silence per agent to selective silence). This last part is a remainder, which holds everything that selective silence adds once each agent's speaking share is matched. Two finer controls test whether this last part is about where rather than when people are silent. They give each agent the speaking share it had in the selective run separately in meetings with only its own camp and in mixed meetings and, in the finer of the two, also separately in mixed meetings where it is outnumbered, that is, where fewer than half of the other members are of its camp. A last control also copies the timing. In each of 15 time windows of a run, it scales these shares so that each camp, in each position, speaks as much as in the selective run with the same seed. A further control keeps the speaking share fixed while $\beta$ changes, by setting $a_0$ again.

A run ends in consensus when the gap between the mean opinions of the two camps is below 0.1 and at least 90\% of the agents are within 0.1 of the median opinion. The critical confidence $\epsc$ is the value of $\varepsilon$ at which the probability of consensus within a run is one half. We obtain it from a logistic fit of the outcome of every run against $\varepsilon$, and all values of $\epsc$ in this paper come from this one estimator. Since runs have a finite length, $\epsc$ is an estimate, whereas Proposition~2 below is about the limit of long times. We measure speed by the half-time, the time until the gap between the camps is half its initial value, averaged over the runs in which this happens. A slowing factor is a ratio of half-times. Where consensus lands is measured by the weight of the minority in the final opinion,
\begin{equation}
w_B=\frac{\bar x_A(0)-x_{\mathrm{end}}}{\bar x_A(0)-\bar x_B(0)},
\label{eq:wb}
\end{equation}
which equals the minority's share of the people when everyone speaks. We also record speaking rates and misperception, defined as the expected minus the real share of disagreement among the others present. Finally, we call a meeting with members of both camps a mixed meeting.

\section{Analytical results}\label{sec:analysis}

\subsection{The lone-outsider bound}

In a mixed meeting in which one camp has a single member, we call that member the lone outsider and the others its hosts. Such a meeting can pull the camps together. We call it a bridging meeting, and the group it comes from a bridging group. The following bound says when a bridging meeting can move anyone.

\textbf{Proposition 1.} Let two clusters of opinions lie on the two sides of a gap of width $d$, so that every opinion of one cluster is at least $d$ below every opinion of the other, and let the clusters meet in groups of at most $K$ members. Then any heard set that contains members of both clusters has a sample variance of at least $d^2/K$. Hence, if $\varepsilon\le d\sqrt{2/K}$, no meeting moves anyone from one cluster toward the other, whatever the rule about who speaks.

\emph{Proof.} Take a heard set of $n\le K$ opinions, $n_1$ in one cluster and $n_2=n-n_1\ge1$ in the other, with cluster means $\bar y_1$ and $\bar y_2$. Its sample variance is $\big[W+\tfrac{n_1n_2}{n}(\bar y_2-\bar y_1)^2\big]/(n-1)$, where $W\ge0$ is the spread within the clusters. Since $|\bar y_2-\bar y_1|\ge d$ and $n_1n_2\ge n-1$, the variance is at least $d^2/n\ge d^2/K$, with equality for point-like clusters and a single outsider. Rule \eqref{eq:opinion} needs a variance below $\varepsilon^2/2$. A member that moves therefore moves to the mean of a heard set within its own cluster, so each cluster stays inside the interval its opinions span, the gap of width $d$ is kept, and the statement holds at all later times. $\square$

\citet{Hickok2022} prove this for fixed hypergraphs in which everyone speaks (their Theorem~3.18, with the lone-outsider computation in their Equation~3.8). Their confidence bound $c$ is our $\varepsilon^2/2$. Our addition is simply that the bound does not depend on who speaks. A heard set is part of a group, and a silent member who hears others is pulled only if its heard set passes the same test. The bound also holds when groups change in time. Silence therefore leaves the bound unchanged. Above the bound, who speaks decides how often bridging meetings succeed and which way people move. The step is short, but it gives a benchmark for thresholds in contact data, set by the size of the largest bridging groups before any run (Sec.~\ref{sec:schools}).

When groups draw their members at random and members decide independently whether to speak, each with a probability bounded away from zero, bridging meetings of $K$ members in which all are heard keep happening. Two camps that are point-like at distance $d$ then merge with probability one when $\varepsilon>d\sqrt{2/K}$ (Proposition~2 below). In the simulations, spread camps that start at distance $d=1$ can also merge below this value, but only in the first rounds, through their inner tails (the people who start closer than $d$ to the other camp), before each camp contracts around its center. For spread camps the bound is thus a benchmark, not a strict limit. When everyone speaks, every meeting keeps the sum of its members' opinions, but this alone does not make the means of the two camps move closer, since members of the two camps can overlap. In the simulations the threshold approaches the bound when groups are large enough for the tails to matter little. Under strong norms the extreme part of a camp can stay behind as a separate cluster, further than $d$ from the other camp, and consensus can then fail above $\sqrt{2/K}$ (Sec.~\ref{sec:strong}).

\subsection{Camps that start as points}

\textbf{Proposition 2.} Let the two camps start as points ($s_0=0$) at distance $d>0$, let the largest group size $K$ be an integer with $2\le K\le N$, let the step $0<\mu\le1$ be fixed, and let each agent attend at most one meeting per round. Let groups draw their members at random: whatever happened before, any given set of two or of $K$ agents meets as a whole group within the next $L$ rounds with a probability of at least $\delta>0$. Let the meetings of a round be set before anyone decides to speak, and, given the past and these meetings, let the members of a meeting decide independently whether to speak, each with a probability of at least $\pi_{\min}>0$. Let
\begin{equation}
N>(K-2)\big\lceil\sqrt{K/2}\,\big\rceil .
\label{eq:Ncond}
\end{equation}
Then for $\varepsilon\le d\sqrt{2/K}$ no opinion ever changes, and for $\varepsilon>d\sqrt{2/K}$ all opinions converge to a single value with probability one. The threshold does not depend on how often people speak, but silence can change how long consensus takes and where it lands.

The first part follows from Proposition~1, which includes equality because the test is strict. Appendix~\ref{app:proof} proves the second part in two steps. First, the opinions converge. Once the meeting is known, the expected pulls between two of its members are in the ratio of how likely they are to speak (Sec.~\ref{sec:drift}), so on average no set of agents pulls the others much more than it is pulled by them, and every agent keeps a weight of at least $1/K$ on its own opinion. These are the conditions of a theorem on random averaging whose randomness depends on the past \citep{Touri2014}, which carries over to random processes the cut-balance condition under which deterministic consensus systems converge \citep{Hendrickx2013}. Second, the limit is a single value. Every pair and every set of $K$ agents keeps meeting with all members speaking, so if two clusters remained, a bridging meeting or a meeting of a pair would still move someone by a fixed amount. The only other case, a few small clusters far apart, is ruled out by Eq.~\eqref{eq:Ncond} (9 agents for $K=6$). The minimal model, with new groups in every round, and the full model, whose teams are replaced with probability $1-p>0$, both meet the condition on groups when $0<m<1$ and groups of 2 and of $K$ members can form (Appendix~\ref{app:proof}), and the speaking rule, Eq.~\eqref{eq:speak}, gives $\pi_{\min}=\sigma(a_0-\beta)$. The contact data do not meet it, because many pairs and sets of $K$ agents never meet there as a group. \citet{Hickok2022} give consensus results above the bound for fixed hypergraphs in which everyone speaks: on complete hypergraphs when $N$ is large enough (their Theorem~3.11), and, with a probability that tends to one as $N$ grows, on hypergraphs with large communities (their Theorems~3.15--3.16 and Remark~3.19). Our count of clusters is close to their Lemma~3.9. For random pairwise interactions on a line, the exact threshold of the Deffuant model has also been proved \citep{Lanchier2012,Haggstrom2012}. What we add are groups of bounded size that are drawn over time, and silence that depends on the past and makes influence one-sided. The simulations agree with Proposition~2 for every $K$ from 2 to 10, with and without silence (Sec.~\ref{sec:results}). In the three contact data sets the threshold for point-like camps matches the bound with everyone speaking, within the values of $\varepsilon$ we tested (Appendix~\ref{app:robust}). With silence it can lie above the bound there, because a bridge that rests on one or two people can be used up (Sec.~\ref{sec:schools}).

Proposition~2 does not cover camps that are spread out, but it suggests how silence can shift the threshold there. In the simulations, silence slows the early bridging through the inner tails, while each camp contracts at almost the same speed as before. The shift then appears to be the outcome of a race in the first rounds, between bridging and contraction.

\subsection{End states}

Two clusters that stay apart while pairs from them keep meeting, with both members heard, are at least $\varepsilon$ apart. If $K-1$ members of one cluster also keep meeting one member of the other, with all of them heard, the clusters are at least $\varepsilon\sqrt{K/2}$ apart, since otherwise such meetings would pass the test and keep moving someone (Appendix~\ref{app:proof}). The larger gap thus needs a cluster of at least $K-1$ members, and the largest group size alone does not impose it, since two clusters of one agent each can stay closer than $\varepsilon\sqrt{K/2}$. \citet{Hickok2022} give the larger gap as a sufficient condition for a split state to be final (their Theorem~3.18). In long runs without consensus (Sec.~\ref{sec:strong}), where the clusters are large, the distance between neighboring clusters divided by $\varepsilon$ lies between 1.742 and 1.950, above $\sqrt3=1.732$ for $K=6$.

\subsection{An identity for the landing point}\label{sec:drift}

Silence can also move the point where the camps meet, and this can be written down exactly. In a meeting, every speaker hears the same set $S$ of voices, so either all speakers move to its mean $\bar x_S$ or none of them does, and the sum of their opinions is kept. A silent member $t$ that moves goes to the mean of $S\cup\{t\}$. This is a step of $\frac{s}{s+1}(\bar x_S-x_t)$, with $s=|S|$, and nobody moves the other way in return. Summed over all meetings of a run, these steps give the drift $D$ of the mean opinion. A run that reaches consensus ends at $x_{\mathrm{end}}=\bar x(0)+D$, and the weight of the minority, Eq.~\eqref{eq:wb}, is
\begin{equation}
w_B=r-\frac{D}{\bar x_A(0)-\bar x_B(0)},\qquad D=\frac1N\sum_{t}\frac{s}{s+1}\,\big(\bar x_S-x_t\big),
\label{eq:drift}
\end{equation}
where the sum runs over every silent member $t$ that moves, in every meeting, with the $s$ speakers of that meeting. With everyone speaking, $D=0$ and $w_B=r$. In runs with silence, the change of the mean opinion equals $D$ to rounding error, which a test of the code checks. Silence moves the landing point only through silent members who are pulled while they are far from the voices they hear. The same silence moves it much less once the camps have met, because then $\bar x_S$ is close to $x_t$. Where consensus lands thus depends on when people are silent, and not only on how much. This differs from nonlinear consensus on hypergraphs, where the mean opinion is not kept, so that group interactions alone can move the final opinion and, on temporal hypergraphs, the groups that meet first can gain influence \citep{Neuhauser2020,Neuhauser2021}. In our rule the voices of a meeting keep their sum, so with everyone speaking the mean is kept whatever the order of meetings. The identity holds for any $\mu$, with each step multiplied by $\mu$. It does not hold when members are also pulled toward their initial opinions (the anchoring variant of Appendix~\ref{app:robust}), since that pull moves the mean opinion too.

The identity says where the final opinion moves, but not how far. A rule for who pulls whom gives an estimate. Take two members $i$ and $j$ of a meeting, and let $n'$ be the number of the other members who speak. If $j$ speaks, $i$ moves toward $j$ by $(x_j-x_i)/(n'+2)$, whether $i$ speaks or not, provided that the opinions of $i$, $j$ and the other speakers pass the test of Eq.~\eqref{eq:opinion}. This is the same test that decides whether $i$ pulls $j$ when $i$ speaks, so the confidence bound treats both directions alike. Given the past and the meeting, members decide independently, so the expected pull of $j$ on $i$ is $\pi_j\langle 1/(n'+2)\rangle(x_j-x_i)$, where the mean is over the speaking of the others and counts zero when the test fails, and that of $i$ on $j$ is $\pi_i\langle 1/(n'+2)\rangle(x_i-x_j)$, with the same factor. Each member thus pulls in proportion to how likely it is to speak, and in every meeting the weighted sum $\sum_i\pi_ix_i$, with the speaking probabilities of that meeting, does not change on average. A test of the code checks this over all speaking patterns. A process that keeps a weighted average with positive weights is cut-balanced \citep{Hendrickx2013}. Here the weights are the speaking probabilities, and the weighted average is kept only on average, as the plain average is in broadcast gossip, where only the value of the node that broadcasts spreads \citep{Aysal2009}. The probabilities change from meeting to meeting, so this sum is not kept over a whole run. When all members of each meeting are equally likely to speak, the sum is the total of the opinions, so the mean opinion does not change on average. This is why random silence does not move the final opinion on average, although a single run can end elsewhere. Now take two camps that are narrow compared with the gap between them, and whose members speak in mixed meetings with probabilities $\pi_A$ and $\pi_B$. Treating each camp as a point, the expected movement of the majority, as a share of the expected closing of the gap, is
\begin{equation}
\rho=\frac{r\,\pi_B}{r\,\pi_B+(1-r)\,\pi_A}
\label{eq:rho}
\end{equation}
(SM). Since $w_B$ is the share of the gap that the majority covers [Eq.~\eqref{eq:wb}], the minority weighs $w_B\approx\langle\rho\rangle$, the mean of $\rho$ over the closing of the gap. This is only an estimate, because real camps have a spread and how likely people are to speak differs between members and meetings. Each camp counts with its size times how often its members speak in mixed meetings while the gap closes, and $w_B\approx r$ when both camps speak equally.

\subsection{Leaving a silent state}\label{sec:escape}

Suppose that everyone expects disagreement ($C=1$), so that almost nobody speaks. In meetings with one's own camp most of the voices that are heard agree, so expectations fall, but only when a voice is heard at all. Let $h(C)=1-\big(1-\sigma(a_0-\beta C)\big)^{\bar k}$ be the probability that at least one of the $\bar k$ other members present speaks, and $\rho$ the number of meetings per agent per round. Then
\begin{equation}
\frac{dC}{dt}=-\lambda\rho\,\Big[h(C)\,(C-C^*)+\nu\,\big(1-h(C)\big)\,C\Big],
\label{eq:escape}
\end{equation}
where $C^*$ is the mean share of disagreeing voices in the meetings in which someone speaks, and the second term is the visibility of silence. We set $C^*=0$, as if the voices of one's own camp always agreed. Appendix~\ref{app:escape} shows what this and the other simplifications leave out. With $\nu=0$, the time to reach $\sigma(a_0-\beta C)=1/2$ is about $e^{\beta-a_0}/(\lambda\rho\bar k\beta)$, which grows exponentially with $\beta$. With $\nu>0$ it stays below $\ln(1/C_{1/2})/(\lambda\rho\nu)$, where $C_{1/2}=a_0/\beta$ is the expectation at which half of the members speak. Under net feedback a silence counts as zero, and the time stays below $\ln(\beta/a_0)/(\lambda\rho)$, which grows only with the logarithm of $\beta$ (8--17 rounds for the norms we tested). Appendix~\ref{app:escape} derives these times and compares them with simulations. Silence that cannot be seen sustains itself, but silence that is even slightly visible does not. The exponential growth itself follows from the speaking rule, since a member who expects disagreement speaks with a probability of order $e^{a_0-\beta}$. How fast a whole population escapes depends also on how much its members differ. Appendix~\ref{app:escape} gives a second mean field that follows the number of voices each member has heard. Under strong norms it gets the growth of the time with $\beta$ almost right (Sec.~\ref{sec:strong}).

The SM also gives two mean fields of the speaking rule with frozen opinions, one for teams that last forever and one for groups that are new in every meeting. They bracket the simulations. Runs with teams that never change are within 0.06 of the first, and runs with new groups within about 0.08 of the second. A lasting team with members of both camps can have two stable states, in which one camp speaks and the other is silent.

\section{Simulation results}\label{sec:results}

Unless stated otherwise, runs use the full model with $N=500$, $r=0.3$ and the calibrated $a_0$ and $\beta$, with 40--200 runs per point. Standard errors of $\epsc$ are 0.001--0.003. The versions of the model run on the same seeds, so differences between them are paired, with standard errors of 0.0004--0.0018 for the shifts of the threshold in synthetic groups. From the second school on, we wrote down predictions before each set of runs. Of these 109 predictions, 67 held, 30 held only in part and 12 failed. The repository of the code lists them with their outcomes \cite{Code}, and the SM gives the tables behind this section.

\subsection{Everyone speaks}

\begin{figure*}[!t]
\centering
\includegraphics[width=\textwidth]{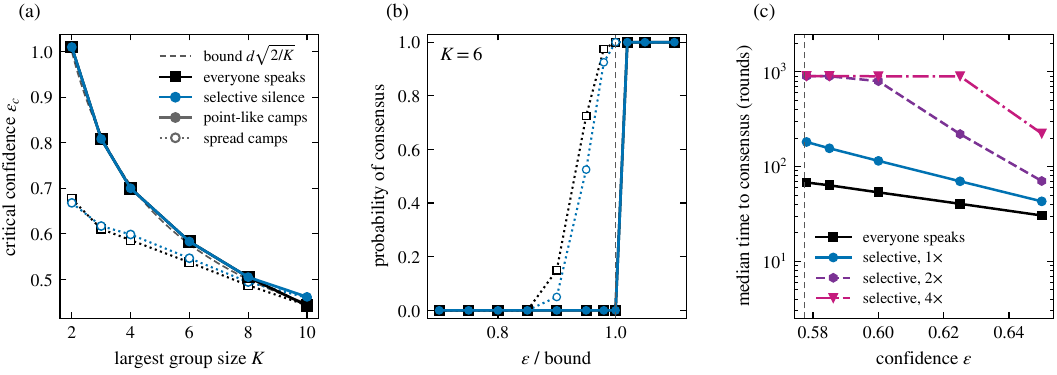}
\caption{The group-size bound (camps at distance $d=1$, $N=500$, $r=0.3$, $m=0.2$, 40 runs per point). (a) Critical confidence $\epsc$ against the largest group size $K$, for camps that start as points (filled markers, solid lines) and for spread camps ($s_0=0.2$, open markers and dotted lines), with everyone speaking and with selective silence. Dashed: the bound $\sqrt{2/K}$. For point-like camps both versions sit on the bound. (b) $K=6$: probability of consensus against $\varepsilon$ divided by the bound, with symbols and lines as in (a). (c) Point-like camps, $K=6$: median time to consensus, in the runs that reach it, with everyone speaking and with selective silence at \tb{1}, \tb{2} and \tb{4} the calibrated $\beta$. Dashed: the bound. Silence changes the time, not the threshold.}
\label{fig:bound}
\end{figure*}

With everyone speaking, the group rule merges the camps much more easily than a pairwise rule on the same meetings ($\epsc=0.558$ against 0.768 with equal camps and $m=0.05$), because a large group can absorb a single outsider at a distance that a pair cannot bridge. Figure~\ref{fig:bound} tests the bound directly. When the camps start as points, $\epsc$ matches the bound for every $K$ from 2 to 10, with everyone speaking and with selective silence (Fig.~\ref{fig:bound}(a), for $K=10$ with selective silence only in runs longer than 3000 rounds). At $K=6$, for example, the probability of consensus jumps from 0 to 1 between $\varepsilon=0.577$ and 0.578, around the bound of 0.5774, in every version (Fig.~\ref{fig:bound}(b)). Silence does not move this step, but it makes consensus slower. At $\varepsilon=0.6$, the median time is 54 rounds with everyone speaking and 115 to 898 rounds with selective silence at \tb{1} to \tb{4} (Fig.~\ref{fig:bound}(c)). When the camps are spread out ($s_0=0.2$), the threshold lies below the bound, from 0.75 times the bound for $K=3$ to 0.99 times for $K=10$, because the inner tails of the camps matter less in large groups.

\subsection{Silence at the calibrated strength}\label{sec:calibrated}

\begin{figure*}[!t]
\centering
\includegraphics[width=\textwidth]{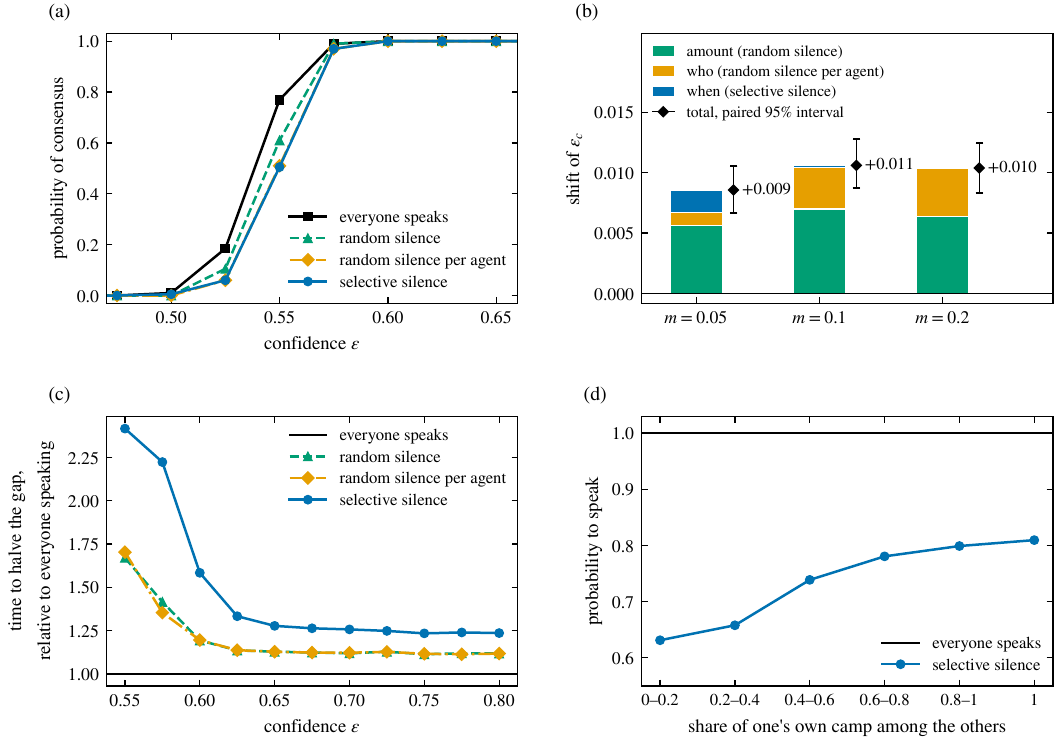}
\caption{Selective silence at the calibrated strength ($N=500$, $r=0.3$, 200 runs per point, 10 runs in (d)). (a) Probability of consensus against $\varepsilon$ for the four versions ($m=0.2$). (b) Shift of $\epsc$ from everyone speaking, split into the part due to the amount of silence (random silence of the same share), to who is silent (random silence with the same share per agent) and to when people are silent (selective silence). Diamonds: the total shift with its paired 95\% interval (bootstrap over seeds). (c) Mean time to halve the gap between the camps, relative to everyone speaking (black line, $m=0.2$), at the values of $\varepsilon$ at which at least half of the runs of every version halve the gap. (d) Probability to speak against the share of one's own camp among the other members of the meeting (selective silence, $\varepsilon=0.5$, $m=0.2$, second half of the main run, last bin: only one's own camp). Black line: everyone speaks.}
\label{fig:calibrated}
\end{figure*}

Silence at the calibrated strength barely moves the threshold. One might expect otherwise, since silent people pass nothing on and a single silent agent can cut a network in two \citep{Aranda2024}. Yet selective silence raises $\epsc$ by only about 0.01 ($+0.009$ to $+0.011$ for $m=0.05$ to 0.2, paired standard error 0.001, Figs.~\ref{fig:calibrated}(a) and \ref{fig:calibrated}(b)), and by about the same amount ($+0.012$) for every $N$ from 500 to 4000. Most of this shift comes from the amount of silence, a little from who is silent, and almost nothing from when people are silent. Nor is the shift small for lack of room, because where the threshold lies 0.12 to 0.21 below the bound, for $K=3$ and 4, silence moves it about as much. Proposition~2 suggests where the shift comes from. For camps that start as points silence cannot move the threshold, so the shift must come from the spread of the camps, where silence slows the early bridging through their inner tails.

Silence matters much more for time (Fig.~\ref{fig:calibrated}(c)). Near the transition, consensus takes 2.1 to 2.4 times longer with selective silence than with everyone speaking, and up to 2.9 times longer in larger populations. Far above the transition the factor is 1.2. The amount of silence is not the main reason. Random silence with the same speaking share for each agent is 1.3 to 1.5 times faster than selective silence, and a control that also copies when people are silent is as slow as selective silence. For time, unlike the threshold, when people are silent matters most.

Members speak less where their camp is outnumbered (Fig.~\ref{fig:calibrated}(d)). In runs in which the camps stay apart, a member of the local minority speaks 0.64--0.69 of the time and a member of the local majority 0.78--0.83, which gives the local majority about twice the odds of speaking. A US survey, which the calibration did not use, found odds ratios of 1.4 to 2.9 between people who thought that their audience agreed with them and the others \citep{Hampton2014}. Counted, as in the survey, by the disagreement a member expects, the odds ratio in the model is higher, 4.0 to 6.5, and it falls within the survey range at half the calibrated $\beta$. The survey thus places the norm between about half and the full calibrated strength. Overall, at $m=0.2$, the minority casts 0.29 of the voices but makes up 0.34 of those present. Groups that change do not remove this pattern, because members bring their expectations into new teams, where the minority starts silent and learns nothing.

\subsection{Where consensus lands}\label{sec:landing}

\begin{figure*}[!t]
\centering
\includegraphics[width=\textwidth]{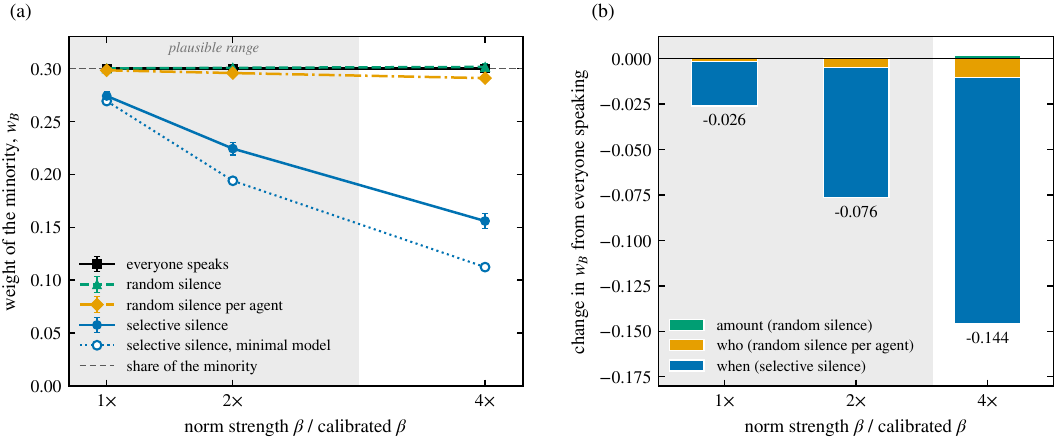}
\caption{Where consensus lands ($\varepsilon=0.7$, 40 runs per point, all runs reach consensus except one of the 40 in the minimal model at \tb{4}). (a) Weight of the minority in the final opinion, $w_B$, against the norm strength, for the four versions (full model, $m=0.2$, 95\% intervals) and for selective silence in the minimal model. Dashed: the minority's share of the people (0.30). (b) Change of $w_B$ from everyone speaking, split as in Fig.~\ref{fig:calibrated}(b) (full model, $m=0.2$). The finer controls of Sec.~\ref{sec:landing} stay within 0.005 of 0.30. Grey band: the plausible range of the norm strength, 0.5 to 3 times the calibrated $\beta$ (Sec.~\ref{sec:calib}).}
\label{fig:landing}
\end{figure*}

Because silent members are pulled but do not pull, the camp that speaks more weighs more in the final opinion. With everyone speaking, consensus lands at the starting mean, and the minority weighs $w_B=0.30$, its share of the people. Random silence keeps this weight on average. Selective silence lowers it (Fig.~\ref{fig:landing}(a)): at $\varepsilon=0.7$ and $m=0.2$ the minority weighs 0.27, 0.22 and 0.16 at \tb{1}, \tb{2} and \tb{4} the calibrated $\beta$. At \tb{2}, which the survey correlation suggests for close ties, the minority thus counts for 0.22 instead of 0.30. Almost all of the fall comes from when people are silent (Fig.~\ref{fig:landing}(b)): at \tb{4} the amount of silence changes $w_B$ by $+0.002$, who is silent by $-0.011$ and when by $-0.135$.

The timing matters because the minority is silent early. Matching each agent's speaking share separately in own-camp meetings, in mixed meetings and in meetings where it is outnumbered leaves $w_B$ at 0.295--0.30. But while the gap between the camps is above three quarters of its initial value, in about the first 60 rounds, minority members speak in only 65\%, 41\% and 19\% of their mixed meetings at \tb{1}, \tb{2} and \tb{4}, against 80--86\% in this control. Once the camps have merged, they speak as often as in the control. In the warm-up the minority has learned that mixed meetings bring disagreement, and it speaks again only as the camps draw closer. A control that copies this timing gives about 70\% of the fall of $w_B$ at $m=0.2$ and most or all of it at $m=0.05$.

Equation~\eqref{eq:drift} confirms when the final opinion moves: 71--73\% of the fall of $w_B$ happens before the gap falls below a quarter of its initial value, in the first 70--80 rounds. Equation~\eqref{eq:rho}, with the speaking shares measured in the mixed meetings of each phase and no fitted coefficient, predicts a fall of 0.017, 0.049 and 0.100 at \tb{1}, \tb{2} and \tb{4} while the camps are still apart, against 0.018, 0.053 and 0.104 in the runs.

\subsection{Strong norms and unseen silence}\label{sec:strong}

\begin{figure*}[!t]
\centering
\includegraphics[width=\textwidth]{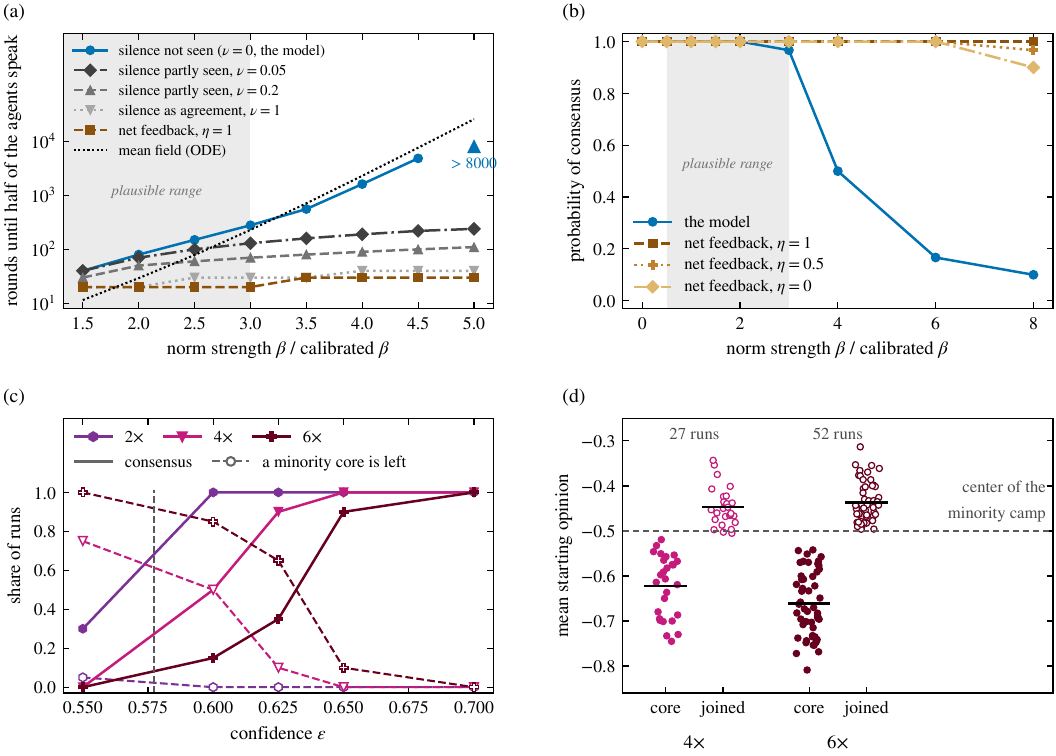}
\caption{Strong norms. (a) Rounds until half of the agents speak again, starting from a silent state ($\hat C=1$, $\varepsilon=0.3$, $m=0.2$, median of 12 runs), for the model (silence not seen), for rules in which silence is partly seen (weight $\nu$) or counted as agreement ($\nu=1$), and for net feedback. Dotted: Eq.~\eqref{eq:escape} for silence not seen ($\nu=0$). Triangle: no escape within 8000 rounds. (b) Probability of consensus at $\varepsilon=0.6$ against norm strength, for the model and for net feedback with three weights $\eta$ (each rule calibrated in the same way, 30 runs per point). (c) Long runs without early stop (15,000 rounds, 20 runs per point): share of runs that end in consensus (solid) or with a core of the minority left (dashed). Vertical line: the bound for $K=6$. (d) Mean starting opinion of the minority members left in the core and of those who joined the majority, one point per run (filled: core, open: joined, bars: means over runs). Dashed: the center of the minority camp at the start, $-0.5$. Grey band in (a) and (b): the plausible range of the norm strength, 0.5 to 3 times the calibrated $\beta$ (Sec.~\ref{sec:calib}).}
\label{fig:strong}
\end{figure*}

Under strong norms the effects of silence grow, and silence that cannot be seen sustains itself. Stronger norms move the threshold toward the bound: with the speaking share held fixed, $\epsc$ rises from 0.542 at $\beta=0$ to 0.574 at \tb{4} ($m=0.2$, bound 0.577). In runs at \tb{4} in which the camps stay apart, the minority speaks only 4\% of the time and overestimates the disagreement it faces by 0.47.

To see how long silence lasts, we start runs from a silent state, in which everyone expects disagreement, at $\varepsilon=0.3$ so that the camps stay apart. The time until half of the agents speak grows exponentially with $\beta$ (Fig.~\ref{fig:strong}(a)): from 40 rounds at \tb{1.5} to 4880 rounds at \tb{4.5}, with no escape within 8000 rounds at \tb{5} ($m=0.2$). The exponential law follows from the speaking rule, but its slope is smaller than Eq.~\eqref{eq:escape} predicts (0.58--0.60 per unit of $\beta$, against 0.81). The reason is that members differ. A member who hears a voice lowers its expectation at once and then speaks much more than the average member. A mean field that follows how many voices each member has heard gets the slope under strong norms almost right (0.74 against 0.72 from \tb{3} upward, Appendix~\ref{app:escape}). When silence is even partly seen, the growth disappears. With $\nu=0.05$, the time at \tb{5} is 240 rounds, and under net feedback it stays at 20--40 rounds.

The lock also changes the outcome. At $\varepsilon=0.6$ and \tb{8} the calibrated $\beta$, the model reaches consensus in 10\% of the runs, whereas net feedback reaches it in 90--100\% (Fig.~\ref{fig:strong}(b)). After a silent start speaking recovers, but meetings within each camp recover first, so each camp contracts before the camps hear each other, and the early bridges are lost. Beyond about \tb{2.5} to \tb{3} at $\varepsilon=0.6$, a silent start then reaches consensus in fewer than half of the runs, even though people speak again.

Long runs without early stop (15,000 rounds) show how strong norms fail (Fig.~\ref{fig:strong}(c)). At the calibrated $\beta$, runs that fail end as two intact camps. At \tb{4} and \tb{6}, most of the minority joins the majority and a core of it stays apart, in 50\% and 85\% of the runs at $\varepsilon=0.6$. The core is the most extreme part of the minority (Fig.~\ref{fig:strong}(d)), because the minority is absorbed from its moderate side. This resembles the ``hard core'' of \citet{NoelleNeumann1974}, although nobody in the model has a fixed opinion.

\subsection{Real contact data}\label{sec:schools}

\begin{table*}[!t]
\caption{Real contact data. Top: groups per pass through the data in which one camp has a single member, and the bound of the largest such group. Below: $\epsc$ (standard errors 0.002--0.005). Every run starts at a random round of the recording and lasts up to 30 passes. Knock-out: the lone outsider is taken out of the groups of four (high school, first split, workplace) or five (second split). The control takes one random member out of as many groups of the same size whose members all belong to one camp.}\label{tab:schools}
\centering
\small
\fitto{\textwidth}{\begin{tabular}{p{0.38\linewidth}cccc}
\toprule
 & high school & primary school & primary school & workplace\\
camps & biology $|$ others & grades 1--2 $|$ 3--5 & grades 1--3 $|$ 4--5 & one department $|$ eleven\\
\midrule
people (in the smaller camp) & 327 (110) & 232 (97) & 232 (90) & 217 (57)\\
groups per pass with a lone outsider, $k=3$, 4, 5 & 133, 3, 0 & 1133, 55, 0 & 535, 21, 2 & 439, 5, 0\\
bound of the largest such group & 0.707 & 0.707 & 0.632 & 0.707\\
\midrule
\multicolumn{5}{l}{\emph{$\epsc$, consensus within 10 passes}}\\
everyone speaks & 0.695 & 0.682 & 0.629 & 0.688\\
random silence & 0.697 & 0.682 & 0.636 & 0.701\\
random silence per agent & 0.699 & 0.683 & 0.644 & 0.707\\
selective silence, \tb{1} & 0.701 & 0.687 & 0.650 & 0.718\\
selective silence, \tb{2} & 0.737 & 0.692 & 0.668 & 0.735\\
selective silence, \tb{4} & 0.775 & 0.698 & 0.686 & 0.751\\
\midrule
\multicolumn{5}{l}{\emph{$\epsc$, consensus within 30 passes}}\\
everyone speaks & 0.695 & 0.682 & 0.629 & 0.688\\
selective silence, \tb{1} & 0.698 & 0.687 & 0.650 & 0.718\\
selective silence, \tb{2} & 0.701 & 0.692 & 0.668 & 0.735\\
selective silence, \tb{4} & 0.717 & 0.698 & 0.686 & 0.751\\
\midrule
\multicolumn{5}{l}{\emph{$\epsc$ after the knock-out, everyone speaks, within 10 passes}}\\
lone outsider out of the largest bridging groups & 0.775 & 0.740 & 0.687 & 0.728\\
\quad and out of the groups of four & -- & -- & 0.754 & --\\
control & 0.696 & 0.682 & 0.630 & 0.694\\
\bottomrule
\end{tabular}}
\end{table*}

\begin{figure*}[!t]
\centering
\includegraphics[width=\textwidth]{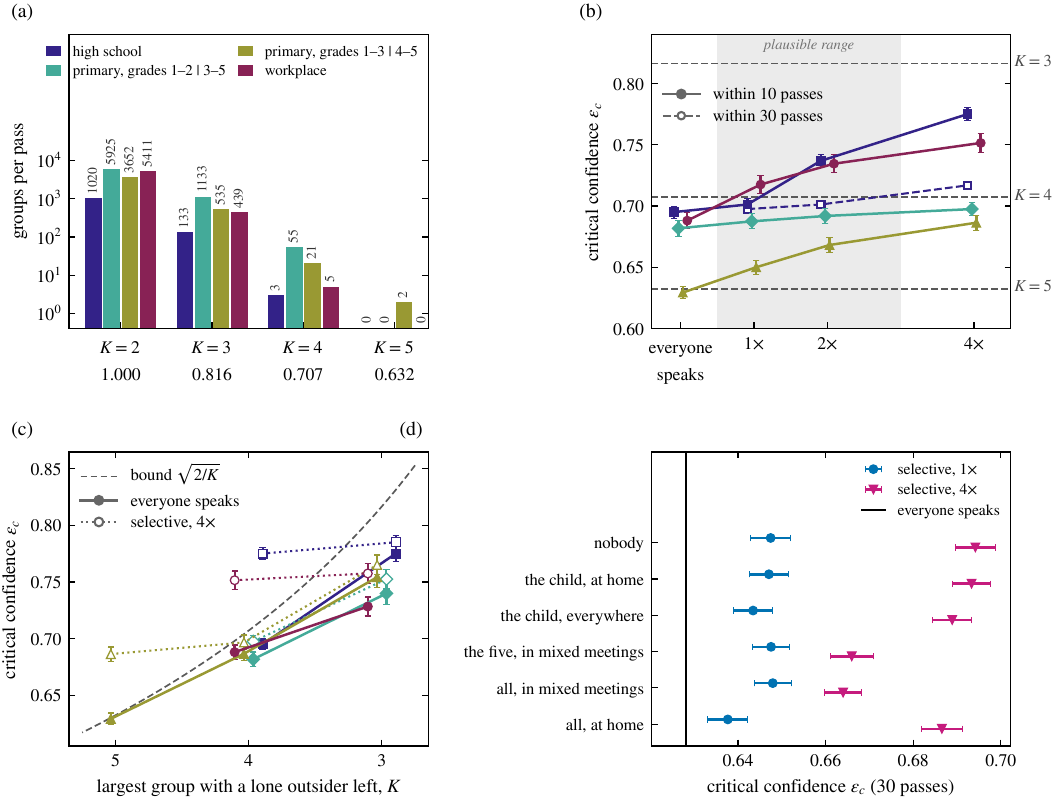}
\caption{Real contact data. (a) Groups per pass through the data in which one member meets only members of the other camp (a lone outsider), by group size $K$, with the bound $\sqrt{2/K}$ under each $K$. (b) $\epsc$ with everyone speaking and with selective silence at \tb{1}, \tb{2} and \tb{4}. Grey band: the plausible range of the norm strength, 0.5 to 3 times the calibrated $\beta$ (Sec.~\ref{sec:calib}). Solid: consensus within 10 passes. Dashed, open markers: within 30 passes, shown for the high school only (the other cases give the same values). Dashed horizontal lines: the bounds for $K=3$, 4 and 5. (c) Knock-out: $\epsc$ (within 10 passes) against the largest group with a lone outsider that is left after the lone outsiders of the largest bridging groups are taken out, with everyone speaking (filled) and with selective silence at \tb{4} (open). Dashed: the bound. In (a)--(c) every run starts at a random round of the recording. (d) Primary school, grades 1--3 $|$ 4--5, runs that start at the beginning of the recording (30 passes, no early stop): $\epsc$ when chosen people are made to speak, whatever the rule says. ``At home'' means meetings with only one's own camp, ``mixed meetings'' are meetings with both camps, and ``the five'' are the bridging child and its four hosts. Vertical line: everyone speaks. Error bars: 95\% intervals. Runs per point: 40 for the original data and 30 for the knock-outs in (a)--(c), 50 in (d).}
\label{fig:schools}
\end{figure*}

We now run the model, with the same calibration, on contact data from a high school \citep{Mastrandrea2015}, a primary school \citep{Stehle2011} and a workplace \citep{Genois2018}. In the high school the camps are the three biology classes (110 of 327 students) and the other six classes. In the primary school they are grades 1--2 or 1--3 against the higher grades (97 or 90 of 232 children, without the teachers). In the workplace they are one department (57 of 217 employees) and the other eleven, chosen so that the camps meet as rarely as possible. Where in a recording a run starts changes $\epsc$ by up to 0.08, as for other processes on temporal networks \citep{Holme2015}. Every run therefore starts at a random round and goes through the data, cycled, up to 30 times (Appendix~\ref{app:robust}). Runs with the same seed share their start point in every version, so comparisons are paired. We report $\epsc$ for consensus within 10 and within 30 passes.

To apply the bound we need the size of the largest bridging groups, the largest groups in which one camp has a single member. Such groups are rare when they are large (Table~\ref{tab:schools}, Fig.~\ref{fig:schools}(a)). Per pass, the high school has three groups of four with a lone outsider, the first split of the primary school 55 and the workplace five, which involve only two different outsiders. The second split also has two groups of five. Before running the primary school, we wrote down four predictions from the bound, for example that the two groups of five per pass would move $\epsc$ of the second split down toward their bound of 0.632. All four held. With everyone speaking, $\epsc$ sits a little below the bound of the largest bridging group in all four cases: 0.695, 0.682 and 0.688 against 0.707, and 0.629 against 0.632. It lies below because the camps start spread out. With camps that start as points, it matches the bound in all three data sets (Appendix~\ref{app:robust}).

Silence matters most where the bridge rests on very few people. In the second split of the primary school, one child meets the same four children twice per pass, and in the workplace the bridging meetings involve only two people. There even random silence raises $\epsc$, by up to 0.015 and 0.019, and selective silence raises it by $+0.021$ and $+0.030$ at \tb{1} and by about 0.06 at \tb{4}, within 10 and within 30 passes alike. Where the bridging groups involve many different people, random silence changes $\epsc$ by less than 0.005, and strong norms mostly slow consensus. In the high school, with three bridging groups of four per pass, selective silence at \tb{4} gives $\epsc=0.775$ within ten passes but 0.717 within 30 (Fig.~\ref{fig:schools}(b)). Near the bound, consensus takes a median of 3.4 passes with everyone speaking and 24 passes at \tb{4}. Over a fixed time this slowing looks like a higher threshold (Sec.~\ref{sec:deadline}).

To test whether the largest bridging groups set the threshold, we took the lone outsider out of them, while the hosts still meet (Fig.~\ref{fig:schools}(c)). In the second split of the primary school, taking one child out of two meetings per pass, among about $10^5$ groups, moves $\epsc$ from 0.629 to 0.687, just below the bound for groups of four. In the other three cases, taking the outsider out of the groups of four raises $\epsc$ by 0.04 to 0.08, whereas controls that take a random member out of as many groups within one camp change nothing. Strong norms act much like this knock-out, because a bridge of $K$ members works only when all of them are heard. In the high school at \tb{4}, $\epsc$ within ten passes is 0.775, the same as without the groups of four. Within 30 passes it falls to 0.717, so there the likeness is one of time. In the second split it lasts (0.686 at \tb{4} against 0.687 without the bridge).

The one-child bridge of the second split shows how a bridge is used up. We followed runs that start at the beginning of the recording and never stop early (30 passes, in which $\epsc$ is 0.628 with everyone speaking, 0.647 at \tb{1} and 0.694 at \tb{4}). With selective silence the bridge works only early. In most runs that fail above the bound, the bridging child crosses early and ends in the other camp, while its hosts never move toward the child's camp, so the groups of five no longer hold a lone outsider. With everyone speaking the child never crosses. Once it has crossed, the child falls silent among its own camp, where its speaking falls from 0.87 to 0.35 at \tb{1} and to 0.13 at \tb{4}. Under strong norms its first move is one-way. At \tb{4} it was silent at its first move in 91\% of the crossings, so its hosts barely moved.

Is the child's silence the cause of the failure or a consequence of it? Making the child speak, whatever the rule says, moves $\epsc$ by at most 0.005 (Fig.~\ref{fig:schools}(d)), so its silence is a consequence. At the calibrated $\beta$ the bridge is weakened by silence spread through the population, and only making everybody speak among their own camp helps. Under strong norms the bridging meeting matters. Making the five children speak in their mixed meetings brings $\epsc$ about 40\% of the way back to its value with everyone speaking, whereas making only the child speak hardly helps, because when the child speaks its hosts hear disagreement and fall silent.

\textit{Further checks.} Three further checks leave these results in place. A visibility of silence of $\nu=0.2$ changes every threshold by less than 0.005. Groups built from 60-second windows or as connected components of the contacts change the thresholds a lot, but in all twelve cases (four data sets, three ways) $\epsc$ lies at or below the bound of the largest bridging groups that recur, and strong norms raise it in eleven. Threshold values depend on how groups are inferred \citep{Peixoto2026}, but their relation to the bound depends on it much less. And when the 20-second windows of each pass are put in a random order, which removes all temporal correlations \citep{Cencetti2021,Gallo2024}, the threshold hardly changes where many people bridge the camps, but rises above the bound where the bridge rests on one or two people: the one-child bridge works because its two meetings come about 80 seconds apart.

\subsection{Silence under a deadline}\label{sec:deadline}

\begin{figure*}[!t]
\centering
\includegraphics[width=\textwidth]{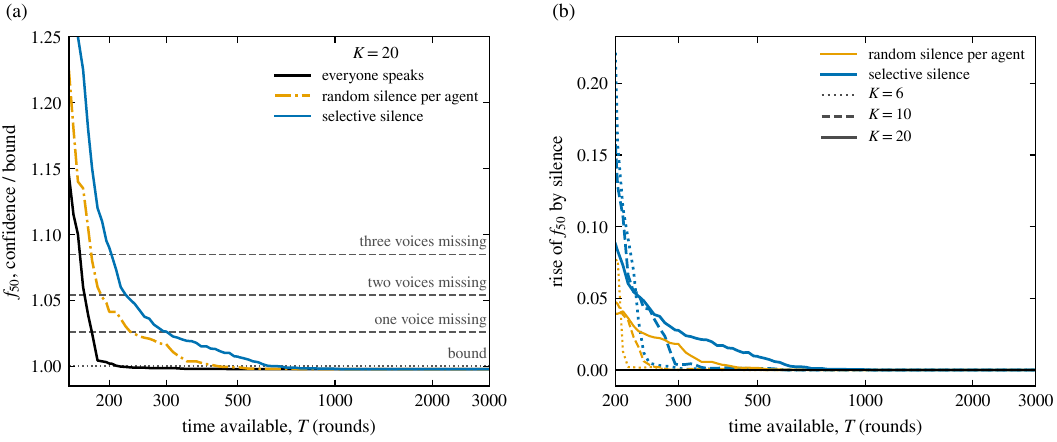}
\caption{Silence under a deadline (fixed teams of $K$ members, $p=1$, $o=3$, $a=0.5$, $m=0.01$, camps that start as points, calibrated norm, 40 runs of 3000 rounds per point). (a) Groups of 20: the confidence, in units of the bound, at which half of the runs have merged within $T$ rounds, $f_{50}$, against $T$, with everyone speaking, random silence with the same speaking share for each agent, and selective silence. Dashed: the bound with one, two and three of the other voices missing, $\sqrt{K/(K-j)}$ times the bound for $j=1$, 2, 3. Dotted: the bound. (b) Rise of $f_{50}$ by silence, against $T$, for $K=6$, 10 and 20 (from $T=200$, since below about 190 rounds few runs merge even with everyone speaking).}
\label{fig:deadline}
\end{figure*}

Over a fixed time a slowing can look like a higher threshold, as in the high school. To see when this happens, we ran synthetic structures in which a few fixed teams bridge the camps. All teams have $K$ members and never change ($p=1$), each agent belongs to three of them, each team meets in half of the rounds, and with $m=0.01$ about seven teams hold a lone outsider. The camps start as points, and the norm has the calibrated strength. With everyone speaking, the camps merge at the bound after about 900 to 1400 meetings of the bridging teams, or 130 to 195 rounds. For each time $T$ we took the confidence $f_{50}$, in units of the bound, at which half of the runs have merged within $T$ (Fig.~\ref{fig:deadline}).

What silence does depends on the time available. With much more time than the merge needs, from about 700 rounds on, silence does not move $f_{50}$ and only slows the merge. With much less time, nobody merges, whoever speaks. In between, silence raises $f_{50}$, and selective silence raises it more than random silence with the same speaking share for each agent (Fig.~\ref{fig:deadline}(b)). At $T=200$ selective silence raises it by 0.22, 0.16 and 0.09 times the bound for $K=6$, 10 and 20, two to three times as much as random silence. The window is widest for groups of 20, where $f_{50}$ rises in steps of whole missing voices (Fig.~\ref{fig:deadline}(a)). Near the bound a meeting pulls a lone outsider only when all the other members are heard. With one voice missing, the heard set has one member less and the bound rises to $d\sqrt{2/(K-1)}$, which is 1.026 times the bound for $K=20$. With selective silence $f_{50}$ lies there at $T=300$, and at about three missing voices at $T=200$. Selective silence falls on the members of the bridging teams, who learn there to expect disagreement, so it removes such voices more often than random silence does.

In the long run, neither large groups nor fixed teams make silence move the threshold much: with groups of 6, 10 or 20 members, drawn anew in every round or fixed, the shift within 3000 rounds stays below 0.05 times the bound (SM). Silence thus changes whether the camps merge when the time available is about one to three times what the merge needs with everyone speaking, and most so in large groups and when it falls on those who bridge.

\section{Discussion}\label{sec:discussion}

Some of our results were to be expected. That silence slows consensus, that the quieter side counts less in the final opinion, and that a silent state lasts longer under a stronger norm all follow, at least in direction, from the assumptions of the model. Our contribution there is to measure how large these effects are and to show where they come from. Other results were not expected. Silence at the calibrated strength barely moves the threshold, although silent people pass nothing on. This is a finding in its own right. For camps that start as points and groups that keep mixing, silence cannot change whether the camps merge in the long run (Proposition~2), only when and where. Its effect on where consensus lands, and most of its effect on time, come from when people are silent, not from how much or in which kind of meeting. Its effect on the outcome is large under three conditions: where a bridge rests on one or two people (Sec.~\ref{sec:schools}), where the time available is close to what the merge needs (Sec.~\ref{sec:deadline}), and where the norm is strong, as the survey correlation suggests for close ties (Sec.~\ref{sec:landing}). The calibration fixes the strength of the norm only roughly, within about half to three times the reference value. The odds of speaking found in a survey point to the lower part of this range, where the effects are smaller, and a lower speaking share would make them larger.

The bound turns a question about dynamics into a question about structure. Two camps that start as points can merge only if they meet in mixed groups that are large enough to absorb a lone outsider, and only if enough members of those groups are heard. In all three data sets a handful of meetings set the threshold. Who meets whom in large mixed groups, and whether everyone there feels able to speak, may therefore matter more than the number of contacts between the camps, in line with the finding that the effect of contact between groups depends on its conditions \citep{Pettigrew2006}. For modelers, the bound offers a check that needs no simulation. In any data set of group contacts, the size of the largest bridging groups that recur gives a benchmark for the threshold. The check also shows how much depends on the way groups are inferred from pairwise contacts, so studies of higher-order dynamics on such data should say how their groups were built. Group structure also sets how long it takes until groups can connect a population in temporal higher-order networks \citep{DiGaetano2024}, and whether group interactions promote or reduce polarization can depend on how sparse the contacts are \citep{PerezMartinez2025}.

Silence slows consensus most near the transition, in larger populations and where bridging groups are rare. Because school years, projects and campaigns end, such slowing can decide the outcome. In the high school, if a pass through the data is read as one school week, a norm of the strength that the survey correlation suggests for close ties (\tb{2}) stretches the time to consensus near the bound from about three or four weeks to about 11. The fixed teams of Sec.~\ref{sec:deadline} show that slowing decides the outcome when the time available is about one to three times what the merge needs with everyone speaking. Citizens' assemblies, juries and committees meet a fixed number of times, so in them silence may decide whether the two sides come together. Silence also shapes where consensus lands. The side that speaks less counts less, which links the spiral of silence to the literature on influence weights in averaging models \citep{Friedkin1990,Ye2019}. In our model each member pulls in proportion to how likely it is to speak (Sec.~\ref{sec:drift}), counted in the mixed meetings where the camps merge, so the weight of a camp depends on who is silent there and much less on the total amount of silence.

The lock under strong norms requires that silence cannot be seen. In a meeting, people can often see who keeps quiet, whereas online they see only the posts. Anonymous polls, or simply making the silent visible, turn silence into information and remove the lock (Appendix~\ref{app:robust}). In the contact data, however, a visibility of $\nu=0.2$ leaves the thresholds as they are, because visibility removes the exponential lock after a silent start, not the effects of silence in the bridging meetings. This is one reason to expect stronger effects of silence online than offline, although the meta-analysis finds the link between climate and speaking to be no weaker online \citep{Matthes2018}.

Bridges that rest on a single person are fragile, since they can be used up and depend on timing. The child who crosses over in the primary school falls silent among its own camp, which is close to the silent bridge of \citet{Aranda2024}, but making that child speak does not save the bridge. In Asch's experiments a single ally made dissent easier \citep{Asch1955}. Here, a single dissenting voice makes the majority of a meeting quieter, because the hosts expect disagreement. The workplace, whose bridging meetings involve only two people, points the same way, although we did not follow these two people.

Our results also separate three meanings of group size. How many people one observes matters for whether a spiral of silence spreads (Sec.~\ref{sec:intro}). How many people one would speak to does not change the link between climate and speaking \citep{Matthes2018}. How many people are in the group where one talks sets the bound. Models should state which of these they mean. Groups that change over time do not remove silence either. In the model of \citet{CentolaWillerMacy2005}, random long ties stop false norms because they give people better samples of opinion. In our model, people bring their learned expectations into new groups, and a group in which nobody else speaks teaches them nothing.

\textit{Comparison with empirical studies.} The SM compares each result with empirical studies in a table. Two numbers that the calibration did not use can be checked: the odds of speaking, which suggest that the calibrated norm is, if anything, on the strong side (Sec.~\ref{sec:calibrated}), and the speaking share, which may be lower than our 87.5\%, since about four in ten Americans say that they do not feel free to speak their mind \citep{Gibson2023}. At a share of 60\%, consensus near the transition takes 10 to 14 times longer than with everyone speaking (Appendix~\ref{app:robust}). Two differences from empirical studies were tested in the model. Correcting misperceived norms changed behavior in field experiments \citep{Bursztyn2020,SchroederPrentice1998}, but in the model showing people the true opinions helps only where the climate is misread. Elsewhere it exposes real disagreement in mixed meetings, where people then fall silent, much as people who know that their partners disagree take part less \citep{Mutz2002}. And social influence grows less than in proportion to group size \citep{Latane1981}, with conformity in Asch's experiments rising no further beyond a majority of three \citep{Asch1955,Bond2005}. When members attend to at most three other voices, the effects of silence keep their direction (Appendix~\ref{app:robust}). Several results are consistent with findings that the model was not built to reproduce: speaking time shapes influence in small groups \citep{MacLaren2020,StasserTitus1985}, early signals weigh more than later ones \citep{Weisband1992,Muchnik2013}, people hide disagreement from those who disagree with them \citep{CowanBaldassarri2018}, the voices that are heard can be more extreme than the people \citep{Westfall2015}, and moderated groups of voters from both parties reduced polarization \citep{Fishkin2021}. Some findings lie beyond the model. Like-minded groups become more extreme after discussion \citep{Isenberg1986}, whereas our members move toward the mean of what they hear \citep{Flache2017}.

Finally, a spiral of silence can be strong where it matters and still be hidden in averages. In the high school, mixed meetings make up less than 1\% of all meetings, and this is where selective silence acts. Speaking in mixed meetings falls from 0.70 at the calibrated $\beta$ to 0.48 at \tb{4}, while overall speaking stays at 0.88. This matches spirals that are local but rarely global \citep{Sohn2022} and the hidden consensus of \citet{Aranda2024}. Surveys that ask about speaking in general may therefore miss the places where silence matters.

\section{Conclusion}\label{sec:conclusion}

We asked when influence inside small groups lets two opinion camps merge, and how this changes when people may keep their views to themselves. Our answer is that group size sets the limit, while silence mostly sets the pace and the place where the camps meet. A lone outsider can move a group of $K$ people only if the confidence bound exceeds $d\sqrt{2/K}$, in groups that change in time and for any rule about who speaks. Camps that start as points cannot merge at or below this bound, and when groups keep mixing at random and people decide independently whether to speak, they merge above it (Proposition~2). Camps that start spread out can merge a little below it. Silence does not change the bound. It changes how long merging takes and where the camps end up, and it decides whether they merge within the time available only when a bridge rests on very few people or when that time is close to what the merge needs.

At the calibrated strength, selective silence barely moves the threshold in synthetic groups, makes consensus two to three times slower near the transition and moves the final opinion toward the majority, and these effects grow with the strength of the norm. Most of the slowing beyond that of random silence, and most of the shift of the final opinion, come from when people are silent, because the minority keeps quiet in the mixed meetings of the first rounds, which decide where the camps meet. When silence cannot be seen and the norm is strong, a silent state sustains itself, and a hard core of the minority can be left behind. In contact data, a handful of bridging meetings decides whether the camps merge, and a bridge that rests on one person can be used up. Two interventions in the SM point the same way. Bridges built on purpose help only early, and showing people the true opinions helps only where the climate is misread.

\textbf{Limitations.} Expression is honest by design, and people who state an opinion other than their own are left to models of expressed and private opinions \citep{Ye2019,Kaminska2025}. Opinions have one dimension, there are two camps, and members average what they hear, so the model cannot produce the polarization of like-minded groups. Agents learn the climate only from their meetings, whereas in the spiral of silence the mass media are a second source \citep{NoelleNeumann1974}. The calibration rests on two survey numbers from different settings and on stated willingness to speak rather than observed speaking. A third survey number, the odds of speaking by perceived agreement, points to a weaker norm. In the contact data, camps are given by class, grade or department, not by measured opinions, so the results show what the structure of real contacts allows, not what happened in these schools and this office. Thresholds there depend on where in the recording a process starts, which we average over, on the order of meetings where a bridge rests on one or two people \citep{Gallo2024,Zarei2024}, and on how groups are inferred from pairwise contacts. Model time is not real time, and the reading of a pass as one week is only an illustration. The parameters of the synthetic structure, the learning rate and the familiarity scale are set by hand, and the update rule moves members further than people move in experiments on advice. A sensitivity analysis, 22 variants of the model and the checks of Appendix~\ref{app:robust} give the same picture, with effects that keep their direction but change in size. The one exception is a pairwise rule, under which silence no longer raises the threshold. The SM lists the empirical basis of each part of the model.

\textbf{Outlook.} Five extensions follow directly. A density description of bounded confidence on hypergraphs \citep{ChuPorter2023} may give a theory of the race between bridging and contraction that puts the threshold of spread camps below the bound. A share of members who always speak would show how large a committed minority must be to break the lock \citep{Xie2011,Centola2018}, and the runs in which chosen people are made to speak are a first step. A cost of speaking that grows with group size would test the third meaning of group size in Sec.~\ref{sec:discussion}. Experiments or survey panels that record who speaks in which group would test the core assumption, that silence is learned from voices only. And recordings of deliberation in small groups, such as deliberative polls \citep{Fishkin2021} and citizens' assemblies, could measure how often each person speaks in each meeting, whether people speak less when they are outnumbered there, and how their opinions move. This would calibrate the norm on observed speaking rather than on stated willingness, and, since such groups meet a fixed number of times, it would test whether silence matters most when time is short.

In practical terms, bringing two camps together requires mixed groups that are large enough, that meet early, and in which everyone is heard.

\section*{Data availability}
The data that support the findings of this article are openly available \cite{Code}. The model is written in Julia. The repository holds the code, the scripts and notebooks that produce every figure and number in this article and in the SM, the simulation results, and a script that checks in a few minutes that a computer reproduces these results exactly. The contact data are published by the SocioPatterns collaboration (\url{http://www.sociopatterns.org}): the school data under a CC BY-NC-SA license \cite{Mastrandrea2015,Stehle2011} and the workplace data under a public-domain dedication \cite{Genois2018}. The repository explains how to get them, gives their checksums, and its scripts download them.

\section*{AI use disclosure}
The author used Claude Opus 5.5 (Anthropic) to write and test the simulation code, run and analyze the simulations, and help write the text. The author set the research question and the scope, chose among the options that the tool proposed, decided what to run and what to report, and checked the results: the code was tested against cases with known results and reproduces every result with one script, and the numbers in the text were traced back to the result files. The author takes full responsibility for the content of this article.

\begin{acknowledgments}
This project has received funding from the European Union's Horizon 2020 research and innovation programme under the Marie Sk{\l}odowska-Curie grant agreement No.~101034403 (ONISILOS). We thank the SocioPatterns collaboration for making the contact data available.
\end{acknowledgments}

\appendix

\section{Algorithm}\label{app:algorithm}

Algorithms~\ref{alg:run} and \ref{alg:meeting} give one run of the full model with synthetic groups and one meeting. Inside a meeting, all means, variances and distances use the opinions held at its start, so the order in which members are treated does not matter. Each agent attends at most one meeting per round, so the meetings of a round do not interact.

\begin{algorithm}[b]
\caption{One run of the full model}\label{alg:run}
\begin{algorithmic}[1]
\small
\Require the parameters of Table~\ref{tab:params}
\State draw communities and opinions $x_i(0)$, Eq.~\eqref{eq:init}
\State draw the teams; set $C_i\gets0$ for all $i$
\For{$t=1,\dots,T_w+T$}
  \State $\mathit{warm}\gets(t\le T_w)$
  \For{each team $\tau$, in random order}
    \If{$\tau$ meets (probability $a$)}
      \State $e\gets$ members of $\tau$ not yet in a meeting
      \If{$|e|\ge2$}
        \State \Call{Meeting}{$\tau,e,\mathit{warm}$}
      \EndIf
    \EndIf
  \EndFor
  \State replace each team by a new one with probability $1-p$ and delete its memories
  \State every 200 main rounds: stop if no opinion has moved by more than $10^{-6}$ since the last check
\EndFor
\end{algorithmic}
\end{algorithm}

\begin{algorithm}[!t]
\caption{\textsc{Meeting}$(\tau,e,\mathit{warm})$}\label{alg:meeting}
\begin{algorithmic}[1]
\small
\State $x^{\mathrm{old}}_j\gets x_j$ for all $j\in e$
\For{each $i\in e$} \Comment{1. decide}
  \If{$\mathit{warm}$}
    \State $s_i\gets1$
  \Else
    \State $\hat C_i$ by Eq.~\eqref{eq:mix}; $\pi_i\gets\sigma(a_0-\beta\hat C_i)$
    \State $s_i\gets1$ with probability $\pi_i$, else $s_i\gets0$
  \EndIf
\EndFor
\State $S\gets\{j\in e:s_j=1\}$
\If{not $\mathit{warm}$} \Comment{2. listen}
  \For{each $i\in e$}
    \State $H_i\gets S\cup\{i\}$
    \If{$|H_i|\ge2$ and $\var(H_i)<\varepsilon^2/2$}
      \State $x_i\gets x^{\mathrm{old}}_i+\mu\,(\bar x_{H_i}-x^{\mathrm{old}}_i)$
    \EndIf
  \EndFor
\EndIf
\For{each $i\in e$} \Comment{3. learn}
  \State $n_i\gets|S\setminus\{i\}|$
  \State $d_i\gets|\{j\in S\setminus\{i\}:|x^{\mathrm{old}}_j-x^{\mathrm{old}}_i|>\varepsilon\}|$
  \If{$n_i\ge1$}
    \State $o_i\gets d_i/n_i$; update $C_{i\tau}$ and $C_i$, Eq.~\eqref{eq:learn}
  \EndIf
  \State $f_{i\tau}\gets f_{i\tau}+1$
\EndFor
\end{algorithmic}
\end{algorithm}

When agent $i$ first meets in team $\tau$, its team memory starts at $C_{i\tau}=C_i$ with $f_{i\tau}=0$. In the minimal model, new groups are drawn in every round (Sec.~\ref{sec:meet}), there is no team memory, and $\hat C_i=C_i$. With a visibility $\nu>0$, step 3 uses $o_i=d_i/(n_i+\nu\,(|e|-1-n_i))$, and a meeting with $n_i=0$ gives $o_i=0$ with the learning rate $\nu\lambda$ (Sec.~\ref{sec:learning}). With contact data, the meetings of a round are the cliques of one 20-second window. A run then starts at a random window, goes through the recording again and again, and stops after a whole pass in which no opinion moves by more than $10^{-4}$ (Sec.~\ref{sec:schools}).

\section{Derivation of the escape times}\label{app:escape}

Here we derive Eq.~\eqref{eq:escape} and the escape times of Sec.~\ref{sec:escape}, give a second mean field that allows members to differ, and compare both with simulations.

\textbf{Setting.} All agents start with $C_i=1$, so that almost nobody speaks, and the camps stay apart. We follow one typical member and assume that all members have the same expectation $C$. A new team memory starts at the general expectation, and both move toward the same observations, so we take $\hat C=C$. Each member then speaks with probability $\pi(C)=\sigma(a_0-\beta C)$, independently of the others. Let $\bar k$ be the mean number of other members present in a meeting, as seen by a member, and $\rho$ the mean number of meetings per agent per round. For the full model, $\bar k=1.94$ and $\rho=0.68$, measured from the schedule of meetings.

\textbf{Expected change.} At least one of the other members speaks with probability $h(C)=1-(1-\pi(C))^{\bar k}$. Using the mean $\bar k$ in the power, instead of the mix of group sizes, is a further approximation. In the settings we checked, it changes the times below by less than 6\%. If someone speaks, the member observes the share of disagreeing voices. We write $C^*$ for its mean and set $C^*=0$, as if the voices of one's own camp always agreed. The delta rule~\eqref{eq:learn} then changes $C$ by $-\lambda(C-C^*)$ on average. If nobody else speaks, the core rule changes nothing. With a visibility $\nu$, such a meeting gives $o=0$ at the rate $\nu\lambda$ and changes $C$ by $-\nu\lambda C$. (With $\nu>0$, silent members also lower $o$ in meetings with voices, but with $C^*=0$ this makes no difference.) Weighting the two cases by $h$ and $1-h$ and multiplying by the $\rho$ meetings per round gives the expected change of $C$ per round. Treating it as a derivative gives Eq.~\eqref{eq:escape}.

\textbf{Silence that cannot be seen.} We call the member escaped when it speaks with probability one half, that is, at $C_{1/2}=a_0/\beta$. With $\nu=0$, Eq.~\eqref{eq:escape} can be integrated directly,
\begin{equation}
T=\frac{1}{\lambda\rho}\int_{C_{1/2}}^{1}\frac{dC}{h(C)\,(C-C^*)}.
\label{eq:Tint}
\end{equation}
Under strong norms a member who expects disagreement speaks rarely. For $\pi\ll1$ we have $\pi\approx e^{a_0-\beta C}$ and $h\approx\bar k\pi$, so that
\begin{equation}
T\approx\frac{e^{-a_0}}{\lambda\rho\bar k}\int_{C_{1/2}}^{1}\frac{e^{\beta C}}{C}\,dC\approx\frac{e^{\beta-a_0}}{\lambda\rho\bar k\,\beta}.
\label{eq:Tapprox}
\end{equation}
Since the integrand grows like $e^{\beta C}$, the integral comes mostly from values of $C$ within about $1/\beta$ of $C=1$, where $\pi$ is indeed small. This gives the last step, with a relative error of order $1/\beta$. Near $C_{1/2}$ the approximation fails, but this part adds a time that does not grow exponentially with $\beta$. So almost all the time is spent at the start, when almost nobody speaks and little is learned. From $3\times$ upward, Eq.~\eqref{eq:Tapprox} lies 8--17\% below the integral~\eqref{eq:Tint} (Table~\ref{tab:escape}).

\textbf{Silence that can be seen.} With $\nu>0$, Eq.~\eqref{eq:escape} reads $dC/dt=-\lambda\rho\,C\,[h+\nu(1-h)]$. The bracket is at least $\nu$, so $C(t)\le e^{-\lambda\rho\nu t}$ and
\begin{equation}
T\le\frac{\ln(1/C_{1/2})}{\lambda\rho\nu}=\frac{\ln(\beta/a_0)}{\lambda\rho\nu},
\label{eq:Tbound}
\end{equation}
which grows only with the logarithm of $\beta$. For $\nu=1$ the bracket equals 1 and the bound is the exact solution. Under net feedback, too, every meeting teaches something, because a meeting in which nobody speaks gives the observation 0. In meetings within one's own camp, where the voices heard agree and count $-\eta$, the observation is at most 0, so $C$ falls at least as fast as with $\nu=1$. The time is then at most $\ln(1/C_{1/2})/(\lambda\rho)$, with $a_0$ and $\beta$ calibrated for net feedback: 8--17 rounds for $1.5\times$ to $5\times$, against $1/(\lambda\rho)=7.4$ rounds.

\begin{table*}[!t]
\caption{Escape from a silent start: median number of rounds until the speaking share reaches one half, in simulations of the full model ($N=500$, $\varepsilon=0.3$ so that the camps stay apart, start at $C_i=1$ without warm-up, 12 runs per point, times recorded every 10 rounds), the ODE~\eqref{eq:escape} with $\bar k=1.94$, $\rho=0.68$ and $C^*=0$, and the mean field~\eqref{eq:lessons} for members who differ, with the same values. $^a$10 of 12 runs ($m=0.05$) and 12 of 12 runs ($m=0.2$) did not escape within 8000 rounds.}\label{tab:escape}
\centering
\small
\begin{tabular}{lrrrrrrrr}
\toprule
$\beta$ / calibrated $\beta$ & 1.5 & 2 & 2.5 & 3 & 3.5 & 4 & 4.5 & 5\\
\midrule
Core rule ($\nu=0$), simulation, $m=0.05$ & 30 & 60 & 110 & 210 & 515 & 1375 & 3790 & $>8000^a$\\
Core rule ($\nu=0$), simulation, $m=0.2$ & 40 & 80 & 150 & 280 & 560 & 1625 & 4880 & $>8000^a$\\
Core rule ($\nu=0$), integral~\eqref{eq:Tint} & 12 & 30 & 80 & 233 & 725 & 2350 & 7800 & 26{,}400\\
Core rule ($\nu=0$), approximation~\eqref{eq:Tapprox} & 7 & 20 & 61 & 192 & 628 & 2090 & 7060 & 24{,}200\\
Core rule ($\nu=0$), members who differ~\eqref{eq:lessons} & 11 & 25 & 57 & 138 & 357 & 967 & 2704 & 7714\\
$\nu=0.05$, simulation, $m=0.2$ & 40 & 70 & 100 & 130 & 160 & 190 & 220 & 240\\
$\nu=0.05$, ODE & 11 & 24 & 43 & 66 & 87 & 107 & 124 & 139\\
$\nu=0.2$, simulation, $m=0.2$ & 30 & 50 & 60 & 70 & 80 & 90 & 100 & 110\\
$\nu=0.2$, ODE & 9 & 16 & 23 & 30 & 35 & 40 & 44 & 48\\
$\nu=1$, simulation, $m=0.2$ & 20 & 20 & 30 & 30 & 30 & 40 & 40 & 40\\
$\nu=1$, ODE & 5 & 7 & 9 & 10 & 11 & 12 & 13 & 14\\
Net feedback ($\eta=1$), simulation, $m=0.2$ & 20 & 20 & 20 & 20 & 30 & 30 & 30 & 30\\
\bottomrule
\end{tabular}
\end{table*}

\textbf{Comparison with simulations.} Table~\ref{tab:escape} compares these times with simulations, which show the three features of the ODE. Under the core rule the time grows exponentially with $\beta$, and at $5\times$ most runs did not escape within 8000 rounds. With $\nu>0$ the time grows only slowly over the range we tested, to 240 and 110 rounds at $5\times$ for $\nu=0.05$ and 0.2. With $\nu=1$ and under net feedback it stays at 20--40 rounds for every $\beta$ we tested. Runs at $\varepsilon=0.6$ and 0.7, where the camps can merge, give similar times (1030--1280 rounds at $4\times$ for $m=0.05$ and 0.2, 40 runs per point, Appendix~\ref{app:robust}). The time hardly depends on $N$ (at $3\times$ and $m=0.05$: 230, 210, 220 and 210 rounds for $N=250$, 500, 1000 and 2000), so the escape is local, as the ODE assumes.

The ODE leaves out four things, which we measured in extra runs with the same set-up (three runs per point). (i) $C^*$ is not zero at the start. With camps of spread $s_0=0.2$ and $\delta=\varepsilon=0.3$, about 30\% of the pairs within a camp disagree, and while the speaking share is below 0.1, $C^*$ of the majority is 0.1--0.6 in the runs that reach a speaking share of one half (0.71 in the run that does not). The few voices that are heard pull each camp together, and when the majority escapes, its $C^*$ has fallen to 0.02--0.18. (ii) A team memory moves only in the meetings of its team, so $\hat C$ lags behind $C$, by at most 0.06--0.12. (iii) The camps do not escape together. Once the majority speaks, the minority hears disagreement in mixed meetings and stays silent: in part at $2\times$ and almost fully from $3\times$ upward with $m=0.2$, and at $4\times$ also with $m=0.05$ (in one run of three, the minority escaped and the majority stayed silent). A speaking share of one half then needs the majority to speak with a probability of 0.76--0.80, not one half. (iv) Expectations differ between members. A member who hears a voice moves $\lambda=0.2$ of the way toward it at once, and since $\pi$ is convex in $C$ in the silent range ($C>a_0/\beta$), members with a lower $C$ speak much more than a member with the mean $C$. While the speaking share is below 0.1, the majority speaks on average 1.3--1.4 times as much as a member with its mean expectation at $2\times$, 2.7--3.6 times as much at $3\times$ and 5--10 times as much at $4\times$ (1.6 times in the run that does not reach one half).

The first three slow the simulations down and matter most where the escape is fast. There the simulated times are two to three times the ODE times, and the 10-round records of Table~\ref{tab:escape} add another 5--20 rounds. The fourth speeds them up, more so for larger $\beta$. Together they make the simulated time grow more slowly with $\beta$ than the ODE: its logarithm grows by 0.60 ($m=0.05$) and 0.58 ($m=0.2$) per unit of $\beta$, against 0.81 for the integral~\eqref{eq:Tint} between $1.5\times$ and $4.5\times$. The ODE is 1.4--3.3 times too fast up to $2.5\times$, close at $3\times$, and 1.3--2.1 times too slow from $3.5\times$ to $4.5\times$.

\textbf{Members who differ.} Point (iv) can be built into a mean field. With $C^*=0$, every meeting in which a member hears at least one voice, which we call a lesson, multiplies its expectation by $1-\lambda$. A member that started at $C=1$ and has had $j$ lessons therefore expects $C=(1-\lambda)^j$. We assume that the lessons of each member come as a Poisson process whose rate changes in time but is the same for all members. The number of lessons of a member then follows a Poisson distribution with a mean $\Lambda(t)$. A member hears a voice if at least one of the $\bar k$ others present speaks, and each of them speaks with the mean probability $\bar\pi$ of the population, so that
\begin{equation}
\frac{d\Lambda}{dt}=\rho\,\big[1-(1-\bar\pi)^{\bar k}\big],\qquad \bar\pi=\sum_{j\ge0}\frac{\Lambda^j e^{-\Lambda}}{j!}\,\sigma\big(a_0-\beta(1-\lambda)^j\big),
\label{eq:lessons}
\end{equation}
with $\Lambda(0)=0$. The escape time is the time at which $\bar\pi=1/2$. The Poisson form treats the lessons of different members as independent. In the model a single voice teaches all the other members of its meeting at once, and members of a team that recovers learn together, so lessons are not independent, and Eq.~\eqref{eq:lessons} is only an approximation. Eq.~\eqref{eq:escape} amounts to giving every member the same number of lessons. While the speaking probability is small, it rises faster and faster with each lesson. The few members who have had several lessons therefore raise $\bar\pi$ more than the same number of lessons shared out evenly would, and this speeds up the escape. Eq.~\eqref{eq:lessons} gives 11 to 2704 rounds from $1.5\times$ to $4.5\times$ (Table~\ref{tab:escape}). The logarithm of this time grows by 0.69 per unit of $\beta$, which closes about half of the gap between the ODE (0.81) and the simulations (0.58--0.60). From $3\times$ upward, where the escape is slow, the slope is 0.74, against 0.72 in the simulations and 0.88 for the integral~\eqref{eq:Tint}. In this range the simulations are 1.4--1.5 times slower than Eq.~\eqref{eq:lessons} at $m=0.05$, and 1.6--2.0 times at $m=0.2$, where the minority stays silent [point (iii)]. Points (i)--(iii) thus slow the escape by a factor that changes little with $\beta$, while point (iv) sets how fast the time grows with $\beta$. The rest of the difference in slope comes from weak norms, where (i)--(iii) and the 10-round records weigh most.

None of these differences changes the conclusion. When silence cannot be seen, the time to leave a silent state grows exponentially with the strength of the norm, and when it can be seen, even slightly, it does not.

\section{Robustness and further checks}\label{app:robust}

\textbf{Speaking share.} We repeated the calibration for speaking shares of 60\%, 75\% and 80\% and ran the four versions and the landing point again (Table~\ref{tab:shares}). The lowest share follows the finding that about four in ten Americans do not feel free to speak their mind \citep{Gibson2023}. The results are of the same kind. At every share there is a small shift of the threshold ($+0.009$ to $+0.017$), a clear slowing, a gap of 0.09--0.14 between the speaking of members who are in the minority and in the majority within their meeting, and the same landing point. More silence gives more slowing, and more of the shift comes from the amount of silence. At 60\% all of it does. A lower share needs a weaker norm to give $R=0.10$. For the effects of silence as a whole, the value of 87.5\% is therefore the conservative choice, since lower shares give equal or larger effects. The part of the shift due to who is silent and when, however, becomes smaller.

\begin{table*}[!t]
\caption{Calibration and main results at four speaking shares ($r=0.3$, 200 runs per point). Shift: $\epsc$ with selective silence minus $\epsc$ with everyone speaking (paired standard error about 0.001). Amount: the part of the shift due to random silence of the same share. Slowing: the largest ratio of the time to halve the gap, selective silence against everyone speaking (random silence at the same $\varepsilon$ in brackets), among the values of $\varepsilon$ at which at least half of the runs of every version halve the gap. Minority / majority: speaking of members in a local minority or majority, in runs in which the camps stay apart. $w_B$: weight of the minority in the consensus at $\varepsilon=0.7$ and \tb{1} (0.30 with everyone speaking).}\label{tab:shares}
\centering
\small
\fitto{\textwidth}{\begin{tabular}{cccc|cccccc}
\toprule
share & $a_0$ & $\beta$ & $R$ (polarized) & $m$ & shift & amount & slowing & minority / majority & $w_B$\\
\midrule
0.60 & 0.50 & 1.59 & 0.16 & 0.05 & $+0.011$ & $+0.011$ & 9.8 (5.6) & 0.48 / 0.57 & 0.290\\
 & & & & 0.2 & $+0.017$ & $+0.017$ & 13.6 (5.8) & 0.43 / 0.53 & 0.271\\
0.75 & 1.16 & 2.11 & 0.21 & 0.05 & $+0.010$ & $+0.009$ & 4.1 (2.5) & 0.57 / 0.70 & 0.289\\
 & & & & 0.2 & $+0.014$ & $+0.012$ & 5.1 (2.3) & 0.52 / 0.65 & 0.271\\
0.80 & 1.45 & 2.28 & 0.23 & 0.05 & $+0.009$ & $+0.008$ & 3.1 (2.0) & 0.62 / 0.75 & 0.290\\
 & & & & 0.2 & $+0.013$ & $+0.011$ & 3.7 (1.8) & 0.56 / 0.70 & 0.270\\
0.875 & 2.01 & 2.67 & 0.26 & 0.05 & $+0.009$ & $+0.006$ & 2.1 (1.5) & 0.69 / 0.83 & 0.290\\
 & & & & 0.2 & $+0.010$ & $+0.006$ & 2.4 (1.7) & 0.64 / 0.78 & 0.274\\
\bottomrule
\end{tabular}}
\end{table*}

\textbf{Minimal model.} The minimal model, with new groups in every round and no team memory, gives nearly the same threshold without silence and, at the calibrated $\beta$, a similar shift, slowing and landing point [Fig.~\ref{fig:landing}(a)]. Under strong norms its lock is stronger, as expected for groups that change often, and the final opinion moves further toward the majority ($w_B=0.11$ against 0.16 at \tb{4} and $m=0.2$). The SM gives the full comparison.

\textbf{Equal camps.} With equal camps ($r=0.5$) the shift is $+0.008$, $+0.007$ and $+0.012$ for $m=0.05$, 0.1 and 0.2, and the slowing near the transition is 1.9 to 2.1.

\textbf{Three checks of realism.} Three parts of the model rest more on convenience than on data (SM): the step $\mu=1$, the all-or-nothing bound, and one norm for all. We changed each in turn and calibrated the model again (Table~\ref{tab:realism}). With $\mu=0.4$, members move 40\% of the way to the mean of what they hear. With a soft bound, the pull of a heard set falls linearly from full at a variance of $\varepsilon^2/4$ to none at $3\varepsilon^2/4$. With certainty, $\beta_i=\beta(1-|x_i|)$, so the norm weighs fully on a member at the center and not at all on one at $\pm1$. In all three, selective silence still raises the threshold, slows consensus more than random silence of the same share, and moves the final opinion toward the majority. The part of the threshold shift that comes from when people are silent stays small with $\mu=0.4$, as in the base model (0 to $+0.002$), is zero with the soft bound and grows under certainty ($+0.009$ and $+0.017$). With $\mu=0.4$ the slowing by silence is smaller (1.6 instead of 2.1--2.4), and so is the fall of $w_B$ at \tb{4}. The soft bound lowers the threshold by about 0.09, to just below $\varepsilon=0.47$, at which a group of six with a lone outsider at the distance between the camps stops pulling, which is the same relation to the largest bridging groups as under the hard bound. It makes the slowing and the shift of the landing point stronger, but the shift of the threshold smaller. Under certainty, members near the center, who form the bridges, are silent most often, and all three effects are stronger. At \tb{4} the minority keeps almost no weight in the final opinion ($w_B=0.04$). With everyone speaking, its runs equal those of the base model, as they should. The base model lies within the range of the variants for all three results.

\begin{table*}[!t]
\caption{Three checks of realism ($r=0.3$, 200 runs per point, 40 for $w_B$). Each variant is calibrated again ($a_0$, $\beta$). $\epsc$: everyone speaking. Shift: selective silence minus everyone speaking, with the part due to when people are silent in brackets (paired standard errors 0.0004--0.0011). Slowing: as in Table~\ref{tab:shares}, with random silence of the same share in brackets. $w_B$: weight of the minority in the final opinion at $\varepsilon=0.7$ under selective silence, at $\beta$ and \tb{4} (0.30 with everyone speaking).}
\label{tab:realism}
\centering
\small
\begin{tabular}{lcc|ccccc}
\toprule
variant & $a_0$ & $\beta$ & $m$ & $\epsc$ & shift (when) & slowing & $w_B$\\
\midrule
base & 2.01 & 2.67 & 0.05 & 0.557 & $+0.009$ ($+0.002$) & 2.1 (1.5) & 0.29 / 0.26\\
 & & & 0.2 & 0.539 & $+0.010$ ($0.000$) & 2.4 (1.7) & 0.27 / 0.16\\
$\mu=0.4$ & 2.01 & 2.77 & 0.05 & 0.551 & $+0.009$ ($+0.002$) & 1.6 (1.3) & 0.29 / 0.27\\
 & & & 0.2 & 0.525 & $+0.013$ ($0.000$) & 1.6 (1.3) & 0.28 / 0.18\\
soft bound & 1.99 & 3.96 & 0.05 & 0.465 & $+0.003$ ($0.000$) & 4.0 (2.0) & 0.28 / 0.26\\
 & & & 0.2 & 0.452 & $+0.009$ ($0.000$) & 5.3 (3.3) & 0.26 / 0.13\\
certainty & 2.02 & 4.41 & 0.05 & 0.557 & $+0.016$ ($+0.009$) & 2.3 (1.5) & 0.29 / 0.25\\
 & & & 0.2 & 0.539 & $+0.029$ ($+0.017$) & 4.3 (1.5) & 0.26 / 0.04\\
\bottomrule
\end{tabular}
\end{table*}

\textbf{Checks that follow from the comparison with empirical studies.} Three points of Sec.~\ref{sec:discussion} were tested in the model (SM). First, revealing the true opinions. After a start in which everyone expects disagreement, a poll of five rounds brings half of the agents back to speaking within 60--130 rounds, against 1030--1280 rounds without it at \tb{4} and more than 3000 at \tb{5}. In most settings it restores consensus. At $\varepsilon=0.7$, the probability rises from 0.53--0.65 to 1 at \tb{4} and from 0 to 1 at \tb{5}. A poll at round 200 works as well as one at round 1. Revealing at every meeting silences mixed meetings, where it shows real disagreement (at $\varepsilon=0.6$, $m=0.05$ and \tb{4} the probability of consensus falls from 1 to 0.10), and it removes the shift of the landing point ($w_B=0.28$ instead of 0.16 at $\varepsilon=0.7$, $m=0.2$ and \tb{4}). Second, limited attention: each member attends to at most three other voices, drawn at random in each meeting, so that no group pulls a lone outsider further than a group of four. Calibrated again at the same distance above its threshold as the base model ($a_0=2.01$, $\beta=3.61$), the threshold with everyone speaking rises from 0.557 to 0.622 ($m=0.05$) and from 0.539 to 0.565 ($m=0.2$). The shift by silence is $+0.018$ and $+0.021$, the slowing 1.4, and at \tb{4} the minority keeps $w_B=0.19$ ($\varepsilon=0.8$, $m=0.2$). A first calibration, at a point that turned out to lie far above the threshold, gave a norm 2.2 times as strong and larger effects. Third, a speaking share of 60\% (Table~\ref{tab:shares}) makes the shift and the slowing larger, although the shift then comes entirely from the amount of silence, and leaves the landing point unchanged.

\textbf{Variants and sensitivity.} The SM gives 22 variants of the model, each changing one assumption: deciding in turn (each member also uses the voices already heard in the meeting), no team memory, no warm-up or opinions that change during it, a disagreement distance different from $\varepsilon$, other values of $N$, $\lambda$, $\mu$, $s_0$ and $r$, the pairwise rule, and the options of anchoring to the initial opinion, conviction and differences in talkativeness. In 20 of them, selective silence at the calibrated $\beta$ raises the threshold by $+0.004$ to $+0.019$ wherever the camps merge in the tested range (with anchoring they do not merge at $m=0.05$). Two variants differ. Under the pairwise rule, in which each voice within $\varepsilon$ pulls on its own, the camps merge only at a much larger $\varepsilon$ (0.647 at $m=0.2$, above 0.70 at $m=0.05$), and silence lowers the threshold a little ($-0.004$), so the small rise of the threshold by silence depends on the group rule. When opinions change during the warm-up, most runs that reach consensus do so before silence starts, and the shift almost disappears ($+0.002$ and $+0.001$). A disagreement distance of 0.5 or $\varepsilon/2$ instead of $\varepsilon$ gives shifts of $+0.006$ and $+0.008$ at $m=0.05$ and of $+0.013$ and $+0.019$ at $m=0.2$, against $+0.006$ and $+0.012$ with $\delta=\varepsilon$ in the same set of runs. Runs without warm-up give $+0.009$ and $+0.010$ (100 runs per point in all variants). A Morris screening shows that consensus depends mostly on $\varepsilon$, $p$, $o$, $m$, $s_0$ and $k_{\max}$, and the effect of silence mostly on $k_{\max}$, $m$, $s_0$ and $q$.

\textbf{Contact data: pairs, spread and start point.} Our first runs on contact data started at the beginning of each recording. In the workplace the threshold was then well below the bound (0.660--0.672 against 0.707), and taking the lone outsider out of the groups of four did not move it, against our predictions. Three checks explain this (SM). (i) Pair meetings between the camps are not the reason: taking them all out raised $\epsc$ by only 0.02. (ii) With camps that start as points ($s_0=0$), the threshold matches the bound in all three data sets, within the values of $\varepsilon$ we tested, also after the knock-out: no run reached consensus at 0.005 below the bound, and all did at 0.003 above it. As the spread grows, $\epsc$ falls below the bound, by up to 0.047 in the workplace and 0.015 in the schools. (iii) The threshold depends on where a run starts. With runs started at the first round of each recorded day and at eight evenly spaced points, $\epsc$ ranges from 0.662 to 0.703 in the workplace, from 0.623 to 0.702 in the first split of the primary school and from 0.690 to 0.700 in the high school. The first round of the workplace recording, which is followed by a burst of contact between the camps, gave the lowest threshold of all start points. Averaged over start points, the workplace (0.687) is like the schools (0.682 and 0.694). All contact-data results in the main text therefore use random start points.

\textbf{Run length.} Three checks show that the results are not caused by the early stop: long runs without early stop (15,000 rounds), school runs of 30 passes that stop only after a whole pass without change, and school runs of 30 and 100 passes without any stop. In the contact-data runs of Table~\ref{tab:schools}, a run stops after a whole pass in which no opinion moves by more than $10^{-4}$. With the stricter limit of $10^{-6}$, the thresholds differ by at most 0.004.

\section{Proof of Proposition 2}\label{app:proof}

The first part follows from Proposition~1. For the second, we write the opinions after round $k$ as a vector $x(k)$, and let $\mathcal G_k$ be everything that happened up to round $k$: opinions, expectations, teams and voices. Let $\mathcal H_k$ add to this the meetings of round $k+1$, that is, which teams meet and who attends, before anyone decides to speak. In the full model how likely a member is to speak depends on the team it meets in, through Eq.~\eqref{eq:mix}, so the speaking probabilities are known given $\mathcal H_k$ but not given $\mathcal G_k$. A member $i$ that moves takes the mean of its heard set $H_i$ [Eq.~\eqref{eq:opinion}], so it puts the weight $\mu/|H_i|$ on each other member of $H_i$ and the weight $1-\mu+\mu/|H_i|$ on itself. A member that does not move, and an agent who is in no meeting, keeps its opinion. Since each agent attends at most one meeting per round, $x(k+1)=W(k+1)\,x(k)$, where $W(k+1)$ has nonnegative entries, rows that sum to one and $W_{ii}\ge1-\mu+\mu/K\ge1/K$ for every agent. Below, $W$ stands for $W(k+1)$.

\emph{Step 1: the opinions converge.} Take two members $i$ and $j$ of a meeting, and let $S'$ be the speakers among the other members, with $n'=|S'|$. If $j$ speaks, then $H_i=S'\cup\{i,j\}$, whether $i$ speaks or not, so $W_{ij}=\mu/(n'+2)$ if this set passes the test of Eq.~\eqref{eq:opinion}, and $W_{ij}=0$ otherwise. If $j$ is silent, $W_{ij}=0$. The same holds for $W_{ji}$ with $i$ and $j$ exchanged, with the same set and the same test. Given $\mathcal H_k$, the members decide independently and $S'$ does not depend on what $i$ and $j$ do, so
\begin{align}
\mathsf E[W_{ij}\,|\,\mathcal H_k]&=\pi_j\,c_{ij},\qquad \mathsf E[W_{ji}\,|\,\mathcal H_k]=\pi_i\,c_{ij},\nonumber\\
c_{ij}&=c_{ji}=\mu\,\mathsf E\big[\chi_{ij}/(n'+2)\,\big|\,\mathcal H_k\big],
\label{eq:pairrule}
\end{align}
where $\chi_{ij}=1$ if $S'\cup\{i,j\}$ passes the test and $\chi_{ij}=0$ otherwise, and $c_{ij}=0$ when $i$ and $j$ are not in the same meeting. Since $\pi_{\min}\le\pi_i,\pi_j\le1$, every pair has $\mathsf E[W_{ij}\,|\,\mathcal H_k]\ge\pi_{\min}c_{ij}\ge\pi_{\min}\,\mathsf E[W_{ji}\,|\,\mathcal H_k]$. For a set $S$ of agents and its complement $\bar S$, let $W_{\bar SS}=\sum_{i\in\bar S,\,j\in S}W_{ij}$ be the weight that the members of $\bar S$ put on those of $S$. Adding the pairs gives
\begin{equation*}
\mathsf E[W_{\bar SS}\,|\,\mathcal H_k]\ \ge\ \pi_{\min}\,\mathsf E[W_{S\bar S}\,|\,\mathcal H_k].
\end{equation*}
Taking the mean of both sides given $\mathcal G_k$, and then given only the past opinions and matrices, $\mathcal F_k=\sigma\big(x(0),W(1),\dots,W(k)\big)$, which are part of $\mathcal G_k$, keeps the inequality. The process $\{W(k)\}$ is therefore balanced with respect to $\mathcal F_k$, with constant $\pi_{\min}$, and its self-loops are at least $1/K$. By Theorem~1 of \citet{Touri2014}, $x(k)$ converges with probability one. We use only this convergence from the theorem.

\emph{Step 2: the limit is a single value.} We first show that every pair and every set of $K$ agents keeps meeting with all members speaking. Fix such a set $U$, with $n$ members, and split time into blocks of $L$ rounds. Given everything up to the start of a block, $U$ meets as a whole group in the block with a probability of at least $\delta$, and at its first meeting there, given the past and the meetings of that round, all $n$ members speak with a probability of at least $\pi_{\min}^n$. So, whatever happened before, the block contains a meeting of $U$ in which all speak with a probability of at least $q=\delta\,\pi_{\min}^n>0$. The probability that $B$ blocks in a row, after any given block, contain no such meeting is at most $(1-q)^B$, which tends to zero as $B$ grows. Such meetings therefore happen infinitely often with probability one. There are finitely many sets $U$, so with probability one this holds for all of them at once, and the opinions converge. We now fix a run in which all this happens.

Call a cluster a set of agents with the same limit, and suppose that there are at least two. Every update is an average, so all opinions stay in the interval between the two starting points, of length $d$.

(a) No cluster has $K-1$ or more members. Otherwise take $K-1$ of its members, with limit $u$, and one member of another cluster, with limit $v$, and let $g=|u-v|$, so that $0<g\le d$. These $K$ agents keep meeting with all of them speaking. In such meetings the sample variance of their opinions tends to $g^2/K\le d^2/K<\varepsilon^2/2$, so from some point on the test is passed, and the outsider moves by an amount that tends to $\mu(K-1)g/K>0$. This contradicts the convergence of its opinion. For $K=2$ this already shows that there is a single cluster, since every cluster has at least one member. From now on let $K\ge3$, so that each cluster has at most $K-2$ members.

(b) Any two clusters are at least $\varepsilon$ apart. Otherwise take one member of each, with limits at distance $g<\varepsilon$. They keep meeting as a pair with both speaking. The sample variance tends to $g^2/2<\varepsilon^2/2$, and each of them moves by an amount that tends to $\mu g/2>0$, again a contradiction.

(c) Let $\ell\ge2$ be the number of clusters. By (b) they lie at least $\varepsilon$ apart in an interval of length $d<\varepsilon\sqrt{K/2}$, so $\ell-1\le d/\varepsilon<\sqrt{K/2}$. Since $\ell$ is an integer, $\ell\le\lceil\sqrt{K/2}\,\rceil$, and by (a) there are at most $(K-2)\lceil\sqrt{K/2}\,\rceil$ agents, against Eq.~\eqref{eq:Ncond}. Hence all opinions converge to one value. $\square$

\emph{The condition on groups.} Both synthetic versions of the model meet the condition on groups of Proposition~2, within two rounds, when $p<1$, $a>0$, $0<m<1$, both communities are non-empty, $N\ge K$, and groups of 2 and of $K$ members can form. All of this holds for our parameters. They draw their groups in the same way: as far as groups go, the minimal model is the full model with $p=0$, $o=1$ and $a=1$. The draws depend neither on opinions, expectations or voices nor on earlier draws. Take a set $T$ of two or of $K$ agents and one of the $M=\max\{1,\operatorname{round}(oN/\langle k\rangle)\}$ teams. Whatever happened up to round $k$, this team is replaced at the end of round $k+1$ with probability $1-p$, and the new team has exactly the members $T$ with a probability $q_T>0$ that does not depend on the past: every size from 2 to $K$ has a positive probability, either community can be the home community, and each member comes from the home community with probability $1-m$ and from the other with probability $m$, both positive, and is then drawn at random from it. In round $k+2$ this team is the first one visited with probability $1/M$ and meets with probability $a$. Since no agent is in a meeting yet, all of $T$ attend. Hence $T$ meets as a group within two rounds with a probability of at least $\delta=(1-p)\,a\,q_{\min}/M$, where $q_{\min}>0$ is the smallest $q_T$ over the finitely many sets $T$. This bound is very small, but the proof needs only that it is positive. In the code the teams of a run are drawn before it starts. This does not change their distribution, and the argument above looks at them round by round. The argument fails for $p=1$, where teams never change, and for the contact data, in which many pairs and sets of $K$ agents never meet as a group.

The proof uses the point-like start only to keep all opinions within a distance $d<\varepsilon\sqrt{K/2}$ of each other. With the other assumptions unchanged, it therefore also shows that from any start, consensus follows with probability one when $\varepsilon$ exceeds $\sqrt{2/K}$ times the full initial range of the opinions. This is a sufficient condition, not an exact threshold. The size condition~\eqref{eq:Ncond} cannot be dropped. For $K=6$ it asks for $N\ge9$. With $N=8$, four agents at 0 and four at 1, and $\varepsilon=0.6>\sqrt{1/3}$, every pair and every set of six agents can keep meeting with all members speaking, and yet no opinion ever changes: a heard set of at most six with members of both camps has a sample variance of at least 0.2 (one agent among five), above $\varepsilon^2/2=0.18$. The proposition says nothing about how long consensus takes. It does not cover deciding in turn, where speaking is not independent, nor limited attention, anchoring or the soft bound, which change the weights. The speaking rule of the model, Eq.~\eqref{eq:speak}, enters only through $\pi_{\min}=\sigma(a_0-\beta)>0$.


\makeatletter
\def\bibsection{\par\onecolumngrid@push\begingroup\baselineskip26\p@\bib@device{\textwidth}{245.5\p@}\endgroup\nobreak\@nobreaktrue\addvspace{10\p@}\par\onecolumngrid@pop}
\def\bibfont{\footnotesize\@clubpenalty\clubpenalty}
\makeatother
\bibliography{references}

\end{document}


\maketitle

\noindent This Supplemental Material (SM) gives the full description of the model, the empirical basis of each of its parts, the mean-field analysis of the speaking rule, and the data behind the checks that the main text summarizes. Equations, sections, figures and tables of the main text keep their numbers [for example Eq.~(2) or Sec.~IV\,C], and those of the SM carry the prefix S. Unless stated otherwise, runs use the full model with $N=500$, $r=0.3$, $s_0=0.2$, the calibrated $a_0=2.01$ and $\beta=2.67$, a warm-up of 50 rounds and up to 3000 main rounds, as in the main text. Values of $\epsc$ come from a logistic fit of the outcome of every run against $\varepsilon$, with standard errors from the delta method. Since runs have a finite length, they estimate the long-time threshold of Proposition~2. Times to halve the gap are compared only at values of $\varepsilon$ at which at least half of the runs of every version compared halve the gap. Values from different sets of runs differ by up to about 0.003, within their standard errors. The repository of the article \cite{Code} holds the code, the result files and the scripts that produce every number in this SM, and its README lists the script behind each table and figure. Tables that only list raw numbers are given there as CSV files, named in the text, for example \csvfile{S\_pairs}.

{\small\setlength{\parskip}{0pt}\tableofcontents}

\section{The model following the ODD protocol}\label{sec:odd}

This description follows the ODD protocol \citep{Grimm2020}. The equations are those of Sec.~II of the main text, and Appendix~A of the main text gives one run and one meeting in pseudocode.

\paragraph{Purpose and patterns.} The model asks when influence inside small groups lets two opinion camps merge, and how this changes when people may keep their views to themselves. It is evaluated by three patterns. The survey link between perceived support and speaking ($R=0.10$), together with a speaking share of 87.5\%, is used for the calibration (Sec.~\ref{sec:calibration}). The reduction to known models (the group bounded-confidence model of \citet{Hickok2022}, the Deffuant model and the expression model of \citet{Gaisbauer2020}) is checked exactly in the tests of the code, and the group-size bound is checked against synthetic groups and contact data.

\paragraph{Entities, state variables and scales.} Agents have a community ($A$ or $B$), an opinion $x_i\in[-1,1]$, a general expectation of disagreement $C_i\in[0,1]$, and, for each team they meet in, a team memory $C_{i\tau}$ and a count $f_{i\tau}$ of the meetings of that team they attended. Teams have a list of members and are replaced at random. A meeting is the set of team members who attend in a round. Time moves in rounds. With contact data a round is a 20-second window of the recording, and a run starts at a random round of the recording.

\paragraph{Process overview and scheduling.} In each round the teams are visited in random order. A team meets with probability $a$. Its members who are not yet in a meeting attend, and the meeting is held if at least two attend. In each meeting the members (1) decide at the same time whether to speak, (2) update their opinions from what they heard, using the opinions held at the start of the meeting, and (3) update their expectations from the voices they heard. At the end of each round each team is replaced by a new one with probability $1-p$, and the memories of the old team are deleted. A warm-up of 50 rounds, in which everyone speaks and opinions are fixed, comes first. With contact data, the meetings of a round are the maximal cliques of the contact graph in one 20-s window, and windows without any contact are left out. Cliques with the same members are the same team, so team memory builds up over their meetings, and team memories are never deleted, since the data are cycled. The cliques of a round are visited in random order (drawn from the seed), and a person who is in two cliques of the same window attends only the first.

\paragraph{Design concepts.} \emph{Basic principles:} bounded confidence in groups \citep{Hickok2022}, the spiral of silence \citep{NoelleNeumann1974} and learning whether to speak from feedback \citep{Gaisbauer2020}. \emph{Emergence:} misperception of the climate, the silence of the minority, where consensus lands, the lock under strong norms and the hard core of the minority. \emph{Adaptation and learning:} the decision to speak depends on expectations learned by a delta rule. \emph{Sensing:} agents sense only the voices in their meetings, and silence is not seen. \emph{Interaction:} only within meetings. \emph{Stochasticity:} initial opinions, teams, team turnover, which teams meet, and the speaking decisions. \emph{Observation:} consensus, $\epsc$, the time to halve the gap between the camps, the weight $w_B$ of the minority in the final opinion, speaking rates and misperception.

\paragraph{Initialization.} A share $r$ of the agents is in community $B$. Opinions start at $x_i(0)=\operatorname{clip}_{[-1,1]}(\varsigma_i x_0+\xi_i)$ with $\varsigma_i=+1$ in $A$ and $-1$ in $B$, $x_0=0.5$ and $\xi_i\sim\mathcal N(0,s_0^2)$ [Eq.~(1)]. Teams are drawn as in Sec.~II\,C of the main text. All expectations start at $C_i=0$ before the warm-up. When an agent first meets in a team, its team memory starts at $C_{i\tau}=C_i$ with $f_{i\tau}=0$.

\paragraph{Input data.} None for synthetic groups. For the contact data, the SocioPatterns recordings of a high school, a primary school and a workplace \citep{Mastrandrea2015,Stehle2011,Genois2018}. Groups are the maximal cliques of the contact graph of each 20-second window. Section~\ref{sec:contact} also uses connected components and the cliques of 60-second windows.

\paragraph{Submodels.}
\begin{enumerate}
\item \emph{Speaking.} Member $i$ speaks with probability $\pi_i=\sigma(a_0-\beta\hat C_i)$, where $\hat C_i=w_{i\tau}C_{i\tau}+(1-w_{i\tau})C_i$ and $w_{i\tau}=f_{i\tau}/(f_{i\tau}+f_0)$ [Eqs.~(2) and (3)]. All members decide at the same time, from what they learned before the meeting.
\item \emph{Opinion change.} Let $S$ be the speakers and $H_i=S\cup\{i\}$. Member $i$ moves to $x_i+\mu(\bar x_{H_i}-x_i)$ if $|H_i|\ge2$ and the sample variance of $H_i$ (with denominator $|H_i|-1$) is below $\varepsilon^2/2$ [Eq.~(4)].
\item \emph{Learning.} If $n_i\ge1$ other members spoke and $d_i$ of them are further than $\delta=\varepsilon$ from $x_i$ (opinions at the start of the meeting), member $i$ observes $o_i=d_i/n_i$ and moves both $C_{i\tau}$ and $C_i$ a share $\lambda$ of the way toward $o_i$ [Eq.~(5)]. If nobody else spoke, nothing is learned. Then $f_{i\tau}$ grows by one.
\end{enumerate}

\paragraph{Options} (off by default, used in the main text or as checks).
\begin{itemize}
\item \emph{Visibility of silence} $\nu$: $o_i=d_i/(n_i+\nu(k-1-n_i))$ in a meeting of size $k$, and a meeting in which nobody else speaks gives $o_i=0$ at the rate $\nu\lambda$.
\item \emph{Net feedback with weight $\eta$} \citep{Gaisbauer2020}: each other member present counts $+1$ if it voiced disagreement, $-\eta$ if it voiced agreement and 0 if it was silent, so $o_i=[d_i-\eta(n_i-d_i)]/(k-1)$, and this is learned in every meeting. Each rule is calibrated in the same way.
\item \emph{Deciding in turn}: members decide one after another in random order, and member $i$ uses $\hat C_i'=(w_0\hat C_i+d_i')/(w_0+n_i')$, where $n_i'$ members spoke before it and $d_i'$ of them disagree with it. The learned expectation counts as $w_0$ voices.
\item \emph{Anchoring}: after an update, $x_i$ also moves by $\alpha\,(x_i(0)-x_i)$.
\item \emph{Conviction}: $\beta_X|x_i|$ is added to the argument of $\sigma$ in the speaking rule.
\item \emph{Talkativeness}: each agent has its own $a_0$, drawn from $\mathcal N(a_0,\sigma_a^2)$.
\end{itemize}

\paragraph{Versions and controls.} The selective run is the model itself. The controls use the same seed, and so the same initial opinions and teams, and make members speak at random. In \emph{random silence} they speak with the overall speaking share of the selective run, and in \emph{random silence per agent} with the share of each agent in that run. The control \emph{per agent and meeting type} uses the share of each agent separately in meetings with only its own camp and in mixed meetings. The control \emph{per agent and position} uses it separately in own-camp meetings, in mixed meetings in which the agent is not outnumbered and in mixed meetings in which it is outnumbered, that is, in which fewer than half of the other members are of its camp. The last control, \emph{per agent, position and time}, also copies the timing. In each of 15 time windows of a run (rounds 1--10, 11--20, \dots, 91--100 after the warm-up, then 101--150, 151--200, 201--250, 251--300 and the rest), each rate of the per-agent-and-position control is multiplied by a factor that makes each camp, in each position, speak as much as in the selective run with the same seed. \emph{Everyone speaks} sets $\pi_i=1$. A further control changes $\beta$ and sets $a_0$ again, so that the speaking share stays at 87.5\%.

\paragraph{Measures.} Consensus: at the end, the gap between the mean opinions of the camps is below 0.1 and at least 90\% of the agents are within 0.1 of the median opinion. $\epsc$: the $\varepsilon$ at which a logistic fit of the outcome of every run against $\varepsilon$ gives probability one half. Half-time: the time until the gap is half its value at the end of the warm-up, averaged over the runs in which this happens. $w_B$: Eq.~(6). Misperception: the expected share of disagreement $\hat C_i$ when deciding, minus the real share among the others present.

\section{The empirical basis of each part of the model}\label{sec:basis}

Table~\ref{tab:basis} lists each part of the model, its form, the empirical evidence for it, and the checks that vary it. We call a part \emph{supported} when studies show the relation that the model assumes, \emph{partly supported} when the evidence is mixed or only qualitative, and a \emph{modeling choice} when no study fixes it. The values set by hand are checked by the variants and the sensitivity analysis of Sec.~\ref{sec:variants}. Three parts rest on the weakest ground. The size of the step ($\mu=1$) is larger than the moves measured in experiments on advice. The hard confidence bound, with its all-or-nothing rule for groups, is a stylized form of evidence that is mixed. And the climate is learned only from meetings, without the mass media. The first two are varied in the checks, but the third is not.

{\footnotesize
\setlength{\tabcolsep}{4pt}
\renewcommand{\arraystretch}{1.15}
\begin{longtable}{>{\raggedright\arraybackslash}p{0.11\linewidth}>{\raggedright\arraybackslash}p{0.17\linewidth}>{\raggedright\arraybackslash}p{0.343\linewidth}>{\raggedright\arraybackslash}p{0.31\linewidth}}
\caption{The empirical basis of each part of the model.}\label{tab:basis}\\
\toprule
Part & Form and value & Evidence & Status and checks\\
\midrule
\endfirsthead
\toprule
Part & Form and value & Evidence & Status and checks\\
\midrule
\endhead
\bottomrule
\endlastfoot
Communities and camps & two communities, each an opinion camp; minority share $r=0.3$ & People mostly associate with similar others, so opinion camps often coincide with social groups \citep{McPherson2001}. In the contact data the camps are classes, grades or a department, not measured opinions. & Scenario. $r=0.5$; $r\in[0.2,0.5]$ in the sensitivity analysis.\\
Initial opinions & Gaussian around $\pm0.5$ with spread $s_0=0.2$ & No specific evidence; the scale is arbitrary (Sec.~II of the main text). & Modeling choice. $s_0$ from 0 (point-like camps) to 0.3.\\
Group sizes & $P(k)\propto0.6^{k-2}$, $k=2,\dots,6$: 43, 26, 16, 9 and 6\% & Freely forming conversation groups have two to five members in 54, 27, 14 and 5\% of cases, rarely more \citep{Dunbar1995}; pairs and triads dominate face-to-face data \citep{Cencetti2021,Iacopini2024}. Cliques of 20-second windows are smaller (91--95\% pairs). & Supported; a little larger than conversation groups. $k_{\max}$ and $q$ in the sensitivity analysis; contact data.\\
Mixing & a member comes from the other community with probability $m=0.05$--0.2 & Homophily \citep{McPherson2001}. The share of group-mates from the other camp is 9, 18 and 32\% here, and 1\% (high school) and 4--7\% (primary school) in the contact data. & Supported in kind; our values are on the mixed side. $m\in[0,0.4]$ in the sensitivity analysis.\\
Teams that recur & $o=3$ teams per agent, meeting probability $a=0.5$, persistence $p=0.95$ & Groups recur and have memory in face-to-face data \citep{Gallo2024}; activity is bursty \citep{Holme2012}. & Form supported; values set by hand. $p$ up to 1 (Sec.~\ref{sec:variants}); $o$, $a$ and $p$ in the sensitivity analysis; the minimal model has no teams.\\
Speaking probability & $\pi=\sigma(a_0-\beta\hat C)$ & Willingness to speak out falls with perceived disagreement, weakly but consistently \citep{Matthes2018}. The logistic form follows from a choice with random utility (a logit choice). & Supported. A threshold is the limit $\beta\to\infty$; deciding in turn is a variant.\\
Expectation for a team & $\hat C=wC_\tau+(1-w)C$, $w=f/(f+f_0)$, $f_0=1$ & The link between climate and speaking is stronger for close ties, with a correlation of 0.29 against 0.10 overall \citep{Matthes2018}; teams hold a shared climate for voice \citep{Edmondson1999}. $w$ is the weight of $f$ observations against a prior worth $f_0$. & Form supported; $f_0$ set by hand. No team memory ($f_0=\infty$) is a variant; $f_0$ in the sensitivity analysis.\\
Calibration & $\beta$ and $a_0$ from $R=0.10$ and a speaking share of 87.5\% & Meta-analysis \citep{Matthes2018}; 86\% were willing to discuss an issue in at least one in-person setting \citep{Hampton2014}. & Supported, but surveys measure stated willingness, often in hypothetical situations. Shares of 60, 75 and 80\%; strengths up to \tb{8}. The odds by perceived agreement point to a weaker norm (Sec.~\ref{sec:calibration}).\\
One norm for all & the same $a_0$ and $\beta$ for every agent & People differ in how much the climate matters to them; it matters less to those who are certain of their view \citep{Matthes2010}. & Simplification. Options: differences in talkativeness, conviction, and a norm that weighs less on extreme views (certainty, Sec.~\ref{sec:variants}), which strengthens the effects of silence.\\
Opinion update & group bounded confidence on the heard set, $\var(H_i)<\varepsilon^2/2$ & People move toward the opinions they meet. The pull weakens with distance in some experiments \citep{Moussaid2013}, but not in others \citep{Takacs2016}. A unanimous majority pulls strongly, and a single dissenter removes much of the pull \citep{Asch1955}. & Partly supported: the hard bound and the all-or-nothing rule for groups are stylized. Variants: the pairwise rule, anchoring and a soft bound, which lowers the threshold and makes the slowing and the shift of the final opinion stronger but the shift of the threshold smaller (Sec.~\ref{sec:variants}).\\
Size of the step & $\mu=1$ & In experiments on advice, people move on average 39\% of the way toward a single advice \citep{Bailey2023}. & Not supported as a value. Chosen as in \citet{Hickok2022}: a meeting stands for a whole conversation, and the bound does not depend on $\mu$. Variants: $\mu=0.5$, and $\mu=0.4$ calibrated again, with a smaller slowing by silence (Sec.~\ref{sec:variants}); $\mu\in[0.3,1]$ in the sensitivity analysis.\\
Silent members listen & silent members move, but pull nobody & Comments that people only read change both what they think others think and their own opinion \citep{Neubaum2017}. & Supported.\\
Learning rule & delta rule with $\lambda=0.2$ & The delta rule of reinforcement learning; posting online follows reward learning \citep{Lindstrom2021}. & Form supported; $\lambda$ set by hand. $\lambda=0.05$ and 0.5 are variants; $\lambda$ in the sensitivity analysis.\\
What counts as disagreement & a voice further than $\delta=\varepsilon$ & One latitude of acceptance separates the positions that can persuade from those that are rejected \citep{SherifHovland1961}; people read the climate from the voices they meet \citep{NoelleNeumann1974,Neubaum2017}. & Supported in kind. $\delta=0.5$ and $\varepsilon/2$ are variants.\\
Silence not seen & visibility $\nu=0$ & Most users of online communities never post, about 80\% in four health communities \citep{vanMierlo2014}; people misread the views of their peers \citep{Prentice1993}. Face to face, silence is partly visible. & Supported online, partly offline. $\nu$ from 0.05 to 1; $\nu=0.2$ in the contact data.\\
Climate from meetings only & no mass media & In the spiral of silence the mass media are a second source of the climate \citep{NoelleNeumann1974}. & Not covered. Not tested.\\
Warm-up & 50 rounds in which everyone speaks and opinions are fixed & Procedure: agents start with the climate they would see if everyone spoke. & Procedure. Runs without warm-up are a variant.\\
Groups in contact data & maximal cliques of 20-second windows & Standard \citep{Cencetti2021,Iacopini2024}, but questioned \citep{Peixoto2026}. & Convention. Connected components and 60-second cliques (Sec.~\ref{sec:contact}).\\
\end{longtable}
}

\section{The results against empirical findings}\label{sec:empirical}

Table~\ref{tab:basis} concerns the inputs of the model, and Table~\ref{tab:empirical} turns to its outputs, with each main result, the empirical findings it can be compared with, whether they agree, and why. Most comparisons concern direction, not size, because few studies measure the same quantity as the model. Results that have not been measured are listed as predictions.

\begin{table}[p]
\footnotesize
\setlength{\tabcolsep}{4pt}
\renewcommand{\arraystretch}{1.15}
\caption{The results of the model against empirical findings.}\label{tab:empirical}
\begin{tabular}{>{\raggedright\arraybackslash}p{0.23\linewidth}>{\raggedright\arraybackslash}p{0.32\linewidth}>{\raggedright\arraybackslash}p{0.09\linewidth}>{\raggedright\arraybackslash}p{0.293\linewidth}}
\toprule
Result of the model & Empirical finding & Relation & Why\\
\midrule
The local majority has about twice the odds of speaking of the local minority (odds ratio 2.0--2.2); members who expect mostly agreement, 4.0--6.5 times the odds of those who expect mostly disagreement & People who thought their audience agreed with them had 1.4 to 2.9 times the odds of joining a conversation, depending on the setting \citep{Hampton2014}. & Agrees by position; above the survey by perceived agreement & The second comparison is the matching one (main text, Sec.~IV\,B); at half the calibrated $\beta$ its odds ratio is 2.0--2.6 (Table~\ref{tab:odds}). By position, it is in the survey range at a 60\% share (1.4--1.5) and with limited attention (2.5--2.9).\\
The side that speaks less counts less in the final opinion ($w_B$ from 0.30 to 0.27, and 0.16 under strong norms) & Speaking time predicts who emerges as leader in small groups \citep{MacLaren2020}; information held by one member only is rarely voiced or used in the decision \citep{StasserTitus1985}. & Agrees, in direction & Silent members pass nothing on, so their views enter the outcome only through the members they later meet.\\
Size of this effect & The option that most members favor before a discussion usually wins \citep{StasserTitus1985}. & Weaker in the model & Group decisions are choices between options, made under open pressure; our members average what they hear.\\
The timing of silence, not its amount, moves the final opinion & The decision can move toward the first position advocated \citep{Weisband1992}; one early up-vote raised final ratings by 25\% \citep{Muchnik2013}. & Agrees, in direction & Early voices shape what is heard later. Under strong norms the outcome in the model also depends on early expectations (path dependence).\\
Silence is concentrated in mixed meetings and hides disagreement; overall speaking stays high & Americans hide political views from those who disagree, so their networks seem more alike than they are \citep{CowanBaldassarri2018}; disagreement in one's network lowers participation, mainly to avoid conflict \citep{Mutz2002}; on average, climate and speaking are weakly linked \citep{Matthes2018}. & Agrees & The minority falls silent where it is outnumbered, which is rare in averages over all meetings.\\
When the norm weighs less on extreme views, members near the center fall silent most and the effects of silence grow (Sec.~\ref{sec:variants}) & The spiral of silence holds for people with low or moderate certainty, not the most certain \citep{Matthes2010}; people overestimate polarization, most of all those with extreme views \citep{Westfall2015}. & Agrees, in mechanism & Members near the center form the bridges. When they are silent, the voices heard are more extreme than the people.\\
Mixed groups help only if they are large enough and everyone in them is heard & Moderated small groups of about 13 voters from both parties, in which everyone was heard, reduced polarization \citep{Fishkin2021}; contact reduces prejudice, more under favorable conditions \citep{Pettigrew2006}. & Agrees, in direction & Not tested: the size of the mixed groups and who speaks in them were not varied in these studies.\\
The distance over which a group pulls a lone outsider grows as $\sqrt K$ & Social influence grows sublinearly with the number of sources \citep{Latane1981}; in Asch's experiments conformity stopped rising beyond a majority of three \citep{Asch1955}; the shape depends on whether answers are public \citep{Bond2005}. & Partly & Sublinear growth agrees, but the variance rule has no ceiling, so the model may overstate the help of large groups; with attention limited to three other voices, the threshold rises by 0.03--0.07 and the effects of silence stay (Sec.~\ref{sec:variants}).\\
No polarization within like-minded groups & Like-minded groups become more extreme after discussion \citep{Isenberg1986}. & Disagrees & Members move toward the mean of what they hear. Producing this needs the exchange of arguments \citep{Flache2017}.\\
Revealing true opinions: no effect at the calibrated strength (Sec.~\ref{sec:interventions}); a short poll breaks the lock after a start in which all expect disagreement; shown at every meeting, they silence mixed meetings and remove the landing-point shift (Sec.~\ref{sec:variants}) & Correcting misperceived norms changed behavior in field experiments \citep{Bursztyn2020,SchroederPrentice1998}; people who know that their discussion partners disagree take part less \citep{Mutz2002}. & Agrees if the climate is misread; prediction if disagreement is real & A poll corrects expectations that are wrong. Where the disagreement is real, showing it keeps people silent, and where consensus rests on a few mixed meetings, this prevents it.\\
Expectations follow what is heard, within a few meetings & When people learned what others really thought, they changed what they believed others thought, and acted on it \citep{Bursztyn2020}. & Agrees & Expectations are learned from observed voices and change when new information arrives.\\
Under strong norms that cannot be seen, silence lasts & Self-censorship in the US has risen to about four in ten people, and seems driven more by fear of alienating friends and family than by the wider political climate \citep{Gibson2023}. & Consistent, not tested & In the model the climate is learned in small groups. At a speaking share of 60\% the shift is $+0.011$ and $+0.017$, and consensus 10 to 14 times slower (Sec.~\ref{sec:variants}).\\
Silence slows consensus about twofold near the transition & No measurement known to us. & Prediction & Testable in experiments where groups must agree and the minority can stay silent, against groups where speaking is assigned at random.\\
The largest bridging groups that recur set the threshold & No measurement known to us. & Prediction & Testable with contact data combined with measured opinions.\\
Visible silence removes the lock & The link between climate and speaking is not weaker online \citep{Matthes2018}. & Tension & Online and offline settings differ in more than the visibility of silence.\\
\bottomrule
\end{tabular}
\end{table}


\section{Calibration}\label{sec:calibration}

\begin{figure}[H]
\centering
\includegraphics[width=\linewidth]{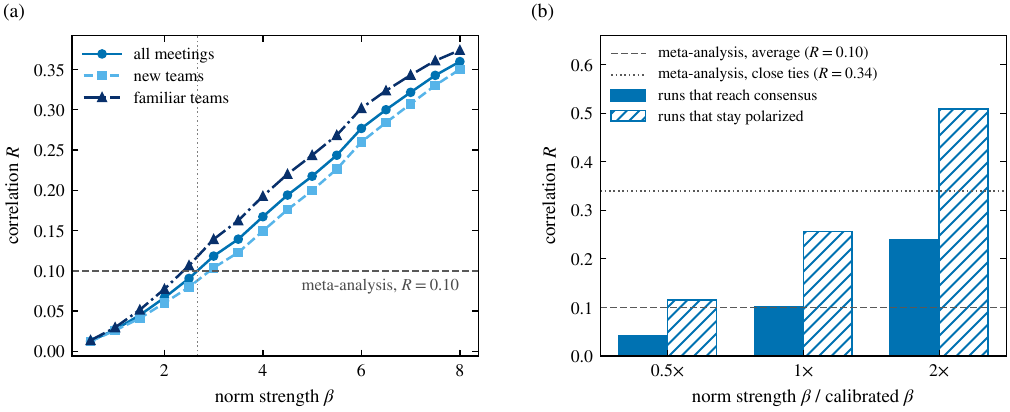}
\caption{Calibration. (a) Correlation $R$ between perceived support and speaking against $\beta$, with $a_0$ set for a speaking share of 87.5\%, in all meetings, in new teams and in familiar teams. Dashed: the meta-analytic average, $R=0.10$ \citep{Matthes2018}; dotted vertical line: the calibrated $\beta$. (b) $R$ in runs that reach consensus (filled bars) and in runs that stay polarized (hatched bars), at 0.5, 1 and 2 times the calibrated $\beta$. Dashed: the meta-analytic average; dotted: the value for close ties, $R=0.34$.}
\label{fig:calibration}
\end{figure}

For each $\beta$ on a grid from 0.5 to 8, $a_0$ is set by bisection so that members speak in 87.5\% of their meetings. The correlation between perceived support, $1-\hat C$, and speaking (0 or 1) is then measured over all simulated meetings after the warm-up, and $\beta$ is chosen where it crosses the meta-analytic value $R=0.10$ \citep{Matthes2018}, by linear interpolation between grid points [Fig.~\ref{fig:calibration}(a), with the grid in \csvfile{S\_calibration\_grid}]. The runs use $N=500$, $\varepsilon=0.6$, $r=0.3$, $m=0.05$ and 600 main rounds without early stop, 16 runs per grid point. This gives $\beta=2.672$ and $a_0=2.008$. The close-ties value $R=0.29$ gives $\beta=6.28$ (2.35 times the calibrated $\beta$), and the largest value, 0.34, gives $\beta=7.44$ (2.8 times). The correlation is a little higher in familiar teams than in new ones.

\paragraph{The correlation depends on the regime.} In runs that reach consensus the correlation is about 0.10 at the calibrated $\beta$. In runs in which the camps stay apart it is much larger, because expectations, and so speaking, then differ strongly between agents (Table~\ref{tab:calcheck}, Fig.~\ref{fig:calibration}(b)). With the speaking share fixed, the $\beta$ that gives $R=0.10$ lies between 0.8 and 1.9 times the calibrated value in runs that reach consensus, and below 0.6 times in polarized runs, where the close-ties values 0.29 and 0.34 are reached at about 1.1 and 1.3 times. The survey range thus extends to between 1.3 and 2.8 times the calibrated $\beta$, depending on the regime.

\begin{table}[H]
\centering\small
\fitto{\linewidth}{\begin{tabular}{ccc|ccc|c}
\toprule
$m$ & $\varepsilon$ & share of runs with consensus & $R$ at $0.5\times$ & $1\times$ & $2\times$ & $\beta$ for $R=0.10$ (times calibrated)\\
\midrule
0.05 & 0.45 & 0 & 0.09 & 0.21 & 0.40 & 0.53\\
0.05 & 0.55 & 0.1--0.2 & 0.09 & 0.20 & 0.39 & 0.56\\
0.05 & 0.60 & 1 & 0.04 & 0.09 & 0.22 & 1.05\\
0.05 & 0.65 & 1 & 0.02 & 0.06 & 0.14 & 1.48\\
0.05 & 0.70 & 1 & 0.02 & 0.05 & 0.11 & 1.87\\
0.2 & 0.45 & 0 & 0.14 & 0.31 & 0.62 & $<0.5$\\
0.2 & 0.55 & 0.4--0.55 & 0.11 & 0.27 & 0.60 & $<0.5$\\
0.2 & 0.60 & 1 & 0.06 & 0.14 & 0.37 & 0.76\\
0.2 & 0.65 & 1 & 0.04 & 0.11 & 0.25 & 0.92\\
0.2 & 0.70 & 1 & 0.04 & 0.10 & 0.22 & 1.01\\
\bottomrule
\end{tabular}}
\caption{The correlation between perceived support and speaking in different regimes ($r=0.3$, speaking share 87.5\% at every $\beta$, 20 runs per point; the rows for $\varepsilon=0.5$ are as for 0.45). Last column: linear interpolation in the multiple of $\beta$.}
\label{tab:calcheck}
\end{table}

\paragraph{The odds of speaking.} In the survey of \citet{Hampton2014}, people who thought that the others in a setting agreed with them had 1.42--2.92 times the odds of joining a conversation. Perceived agreement is there a dummy in a logistic regression that also holds the perceived agreement of five other audiences and demographic controls. The matching measure in the model is the disagreement $\hat C$ that a member expects when it decides, and Table~\ref{tab:odds} compares members with $\hat C<0.5$ and $\hat C\geq0.5$, as well as members of the local majority and minority of mixed meetings, the comparison made in the main text. By position the model lies within the survey range at the calibrated $\beta$ (2.1--2.2). By perceived agreement it lies above it (4.0--6.5), and within it at half the calibrated $\beta$ (2.0--2.6), where the correlation in the calibration setting falls from 0.09--0.14 to 0.04--0.06. Two features explain the larger value. Few members expect mostly disagreement (about 1\% of the decisions in the calibration setting, 4\% and 21\% in runs in which the camps stay apart), so a weak correlation goes with a large gap between the two groups. And a regression over six audiences with noisy answers gives lower odds ratios than a comparison of two groups whose members know their expectation exactly. The two survey numbers together place the norm between about half and the full calibrated strength.

\begin{table}[H]
\centering\small
\fitto{\linewidth}{\begin{tabular}{ccc|cccc|c}
\toprule
$\varepsilon$ & $m$ & $\beta$ & $R$ & speaking, $\hat C<0.5$ / $\geq0.5$ & decisions with $\hat C\geq0.5$ & odds ratio, perceived & odds ratio, position\\
\midrule
0.5 & 0.05 & \tb{0.5} & 0.09 & 0.87 / 0.74 & 4.3\% & 2.4 & 1.47\\
 & & \tb{1} & 0.21 & 0.86 / 0.53 & 3.9\% & 5.5 & 2.19\\
 & & \tb{2} & 0.39 & 0.84 / 0.17 & 3.5\% & 26 & 3.85\\
0.5 & 0.2 & \tb{0.5} & 0.14 & 0.85 / 0.74 & 22\% & 2.0 & 1.43\\
 & & \tb{1} & 0.31 & 0.82 / 0.53 & 21\% & 4.0 & 2.07\\
 & & \tb{2} & 0.64 & 0.80 / 0.13 & 24\% & 27 & 3.02\\
0.6 & 0.05 & \tb{0.5} & 0.04 & 0.88 / 0.75 & 0.6\% & 2.5 & --\\
 & & \tb{1} & 0.09 & 0.88 / 0.54 & 0.6\% & 6.1 & --\\
 & & \tb{2} & 0.22 & 0.87 / 0.17 & 0.8\% & 33 & --\\
0.6 & 0.2 & \tb{0.5} & 0.06 & 0.88 / 0.74 & 1.2\% & 2.6 & --\\
 & & \tb{1} & 0.14 & 0.88 / 0.52 & 1.4\% & 6.5 & --\\
 & & \tb{2} & 0.38 & 0.87 / 0.11 & 3.5\% & 55 & --\\
\bottomrule
\end{tabular}}
\caption{The odds of speaking by perceived agreement and by position ($r=0.3$, $N=500$, full model, $a_0$ as calibrated, 40 runs per point; at $\varepsilon=0.5$ the camps stay apart in all runs, at 0.6 they merge). $R$: correlation between perceived support and speaking, as in the calibration. Odds ratio, perceived: speaking with $\hat C<0.5$ against $\hat C\geq0.5$, all meetings, pooled over the runs (95\% intervals from a bootstrap over runs are within 5\% of the value, except 46--65 for the last row). Odds ratio, position: local majority against local minority in mixed meetings, as in the main text; it is given only where the camps stay apart. The survey range is 1.42--2.92.}
\label{tab:odds}
\end{table}


\section{The threshold: bound, finite size and end states}\label{sec:threshold}

\paragraph{The bound against the largest group size.} With everyone speaking, equal camps and $m=0.05$, the threshold follows the bound $\sqrt{2/K}$ as the largest group size $K$ grows (Table~\ref{tab:boundK}). Table~\ref{tab:bound13} gives the ratio of $\epsc$ to the bound in the setting of Fig.~2 of the main text. With point-like camps the probability of consensus jumps from 0 to 1 between 0.98 and 1.02 times the bound, for every $K$ and with or without silence. Runs with $x_0=0.25$, and $\varepsilon$ and $s_0$ halved, give exactly the same numbers, as the scaling of Sec.~II says.

\begin{table}[H]
\centering\small
\begin{tabular}{lccccc}
\toprule
largest group size $K$ & 2 & 3 & 4 & 6 & 10\\
\midrule
$\epsc$, everyone speaks & 0.760 & 0.694 & 0.641 & 0.558 & 0.446\\
bound $\sqrt{2/K}$ & 1.000 & 0.816 & 0.707 & 0.577 & 0.447\\
$\epsc\sqrt{K}$ (bound: $\sqrt2=1.414$) & 1.08 & 1.20 & 1.28 & 1.37 & 1.41\\
\bottomrule
\end{tabular}
\caption{The threshold against the lone-outsider bound (everyone speaks, $r=0.5$, $m=0.05$; $\epsc$ found by bisection with 40 runs per step).}
\label{tab:boundK}
\end{table}

\begin{table}[H]
\centering\small
\begin{tabular}{lcccccc}
\toprule
largest group size $K$ & 2 & 3 & 4 & 6 & 8 & 10\\
\midrule
$s_0=0$, everyone speaks & 1.00 & 1.00 & 1.00 & 1.00 & 1.00 & 1.00\\
$s_0=0$, selective silence & 1.00 & 1.00 & 1.00 & 1.00 & 1.00 & 1.03$^b$\\
$s_0=0.2$, everyone speaks & $<0.70^a$ & 0.75 & 0.83 & 0.93 & 0.97 & 0.99\\
$s_0=0.2$, selective silence & $<0.70^a$ & 0.76 & 0.85 & 0.95 & 0.99 & 1.03$^b$\\
\bottomrule
\end{tabular}
\caption{$\epsc$ divided by the bound $\sqrt{2/K}$ ($r=0.3$, $m=0.2$, $\varepsilon$ from 0.7 to 1.1 times the bound, 40 runs per point; standard errors about 0.004). $^a$Below the range of the runs. $^b$Meetings of ten in which all members are present and heard are so rare that 3000 rounds are not enough; with 15{,}000 rounds and no early stop, all ten test runs at 1.02 times the bound reach consensus (median 4447 rounds).}
\label{tab:bound13}
\end{table}

\paragraph{Stronger norms move the threshold toward the bound.} When $a_0$ is set again so that the speaking share stays at 87.5\% for every $\beta$, the threshold rises toward the bound as $\beta$ grows (Table~\ref{tab:toward}).

\begin{table}[H]
\centering\small
\begin{tabular}{lccccc}
\toprule
$\beta$ / calibrated $\beta$ & 0 & 0.5 & 1 & 2 & 4\\
\midrule
$\epsc$, $m=0.05$ & 0.561 & 0.564 & 0.566 & 0.567 & 0.568\\
$\epsc$, $m=0.2$ & 0.542 & 0.545 & 0.548 & 0.552 & 0.574\\
\bottomrule
\end{tabular}
\caption{$\epsc$ at a fixed speaking share of 87.5\% (200 runs per point; bound 0.577).}
\label{tab:toward}
\end{table}

\paragraph{Finite size.} With a fine grid of $\varepsilon$ at $m=0.2$, the shift of the threshold stays at about 0.012 for $N$ from 500 to 4000, and the width of the transition falls as $N^{-0.50}$ with everyone speaking and as $N^{-0.52}$ with selective silence (Table~\ref{tab:fss}), so silence moves the transition but does not change its kind. A width that falls as $N^{-1/2}$ fits a sharp transition rounded by the random start, since the camp means fluctuate as $s_0/\sqrt N$. Near the transition the slowing grows with $N$: at $\varepsilon=0.56$, the half-time with selective silence is 2.2, 2.8, 2.9 and 2.9 times that with everyone speaking for $N=500$, 1000, 2000 and 4000.

\begin{table}[H]
\centering\small
\begin{tabular}{lcccc}
\toprule
$N$ & 500 & 1000 & 2000 & 4000\\
\midrule
$\epsc$, everyone speaks & 0.5375 & 0.5363 & 0.5355 & 0.5354\\
$\epsc$, selective silence & 0.5496 & 0.5482 & 0.5485 & 0.5474\\
shift & 0.0121 & 0.0119 & 0.0130 & 0.0120\\
width of the transition & 0.009 & 0.006 & 0.0045 & 0.003\\
\bottomrule
\end{tabular}
\caption{Finite size ($m=0.2$, 100 runs per point; standard errors of $\epsc$ about 0.001). The width is the scale of the logistic fit.}
\label{tab:fss}
\end{table}

\paragraph{End states.} Long runs without early stop show how the runs end (Table~\ref{tab:endstates}). In all 80 runs without consensus, the distance between the centers of neighboring clusters lies between 1.742 and 1.950 times $\varepsilon$ (median 1.83), above $\sqrt{K/2}=\sqrt3=1.732$, the smallest gap that two clusters can keep when $K-1$ members of one keep meeting one member of the other (Sec.~III). Test runs with the usual early stop gave the same outcomes, so the early stop does not create the lock. Below the bound, failures at the calibrated $\beta$ are two intact camps. At \tb{4} and \tb{6} most of the minority joins the majority and only a core is left. Above the bound, strong norms fail only in this second way.

\begin{table}[H]
\centering\small
\begin{tabular}{lccccc}
\toprule
$\beta$ / calibrated $\beta$ & $\varepsilon=0.55$ & 0.60 & 0.625 & 0.65 & 0.70\\
\midrule
1 & 0.45 / 0 / 0.55 & 1 / 0 / 0 & 1 / 0 / 0 & 1 / 0 / 0 & 1 / 0 / 0\\
2 & 0.30 / 0.05 / 0.65 & 1 / 0 / 0 & 1 / 0 / 0 & 1 / 0 / 0 & 1 / 0 / 0\\
4 & 0 / 0.75 / 0.25 & 0.50 / 0.50 / 0 & 0.90 / 0.10 / 0 & 1 / 0 / 0 & 1 / 0 / 0\\
6 & 0 / 1 / 0 & 0.15 / 0.85 / 0 & 0.35 / 0.65 / 0 & 0.90 / 0.10 / 0 & 1 / 0 / 0\\
\bottomrule
\end{tabular}
\caption{Share of runs that end in consensus / with a core of the minority left behind / as two camps ($m=0.2$, 15{,}000 rounds without early stop, 20 runs per point; bound 0.577).}
\label{tab:endstates}
\end{table}


\section{Mean fields of the speaking rule}\label{sec:meanfield}

In this section opinions are frozen, so that only speaking and learning run.

\paragraph{Net feedback.} With frozen opinions, net feedback and no team memory ($f_0=\infty$), each agent has one expectation $C_i$, a running average of its observations. In the limit of slow learning ($\lambda\to0$) it settles where it equals the expected observation,
\begin{equation}
C_i=\sum_j w_{ij}\,v_{ij}\,p_j,\qquad p_j=\sigma\big(a_0-\beta C_j\big),
\label{eq:mf}
\end{equation}
where $w_{ij}$ is how often $i$ meets $j$, normalized so that $\sum_jw_{ij}=1$ (in a meeting of size $k$, each other member has weight $1/(k-1)$), and $v_{ij}$ is $+1$ if $j$ disagrees with $i$ and $-\eta$ if it agrees. The weights must come from the meetings that actually take place, which differ from the team lists because an agent attends at most one meeting per round. With the team lists the mean field misses the runs by about 0.05, with the real weights by less than 0.01.

\begin{figure}[H]
\centering
\includegraphics[width=\linewidth]{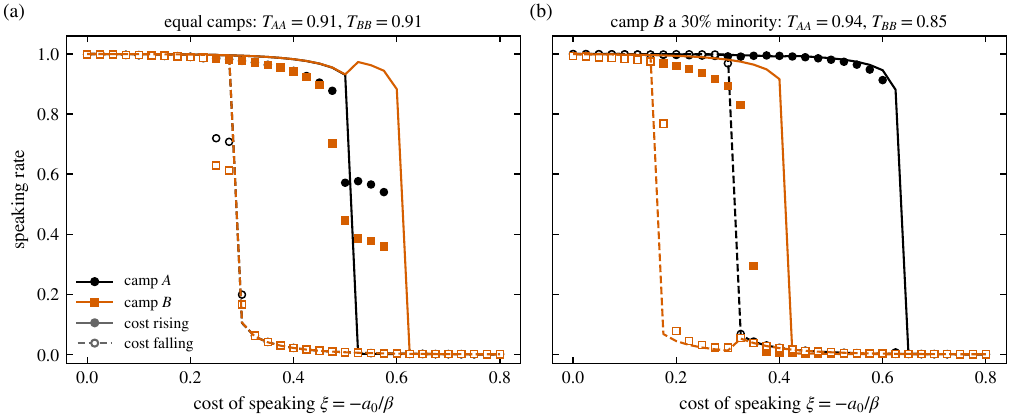}
\caption{The reduced model (frozen opinions, pairs, fixed teams, net feedback with $\eta=1$, $\beta=10$, $m=0.05$, $o=20$, $N=1000$) against the mean-field equations~\eqref{eq:cc}. Markers: runs (circles: camp $A$; squares: camp $B$); lines: the mean field. The cost $\xi$ rises step by step (filled markers, solid lines) and then falls (open markers, dashed lines), with 800 rounds per step and 3 runs. The values of $T_{AA}$ and $T_{BB}$ come from the meetings of the runs. (a) With equal camps, camp $A$ falls silent first and camp $B$ later, as the symmetry breaking predicts; speaking comes back only below $\xi\approx0.28$. (b) The 30\% minority falls silent at $\xi\approx0.35$--0.40 and speaks again only below $\xi\approx0.15$.}
\label{fig:mfnet}
\end{figure}

For two camps in which every agent has the same mix of partners, Eq.~\eqref{eq:mf} reduces to two equations. Let $T_{gg}$ be the share of a member's partners that belong to its own camp $g$, $Q_g=-C_g-\xi$ the value of speaking and $\xi=-a_0/\beta$ its cost. Then
\begin{equation}
\frac{dQ_A}{dt}=\eta\,T_{AA}\,p_A-(1-T_{AA})\,p_B-Q_A-\xi,\qquad
\frac{dQ_B}{dt}=\eta\,T_{BB}\,p_B-(1-T_{BB})\,p_A-Q_B-\xi,
\label{eq:cc}
\end{equation}
with $p_g=\sigma(\beta Q_g)$. For $\eta=1$ these are the two-group mean-field equations of the expression model of \citet{Gaisbauer2020} as written by \citet{Castillo2026}, and their continuous-time form follows the Boltzmann Q-learning of \citet{Kianercy2012}. Three properties follow. (i) For large $\beta$ there are costs at which ``both camps speak'' and ``both camps are silent'' are both stable, so the outcome depends on the past. (ii) With equal camps ($T_{AA}=T_{BB}=T$), a small difference between the camps grows if $\beta\,p(1-p)\,(\eta T+1-T)>1$ at the symmetric state: when one camp speaks more, its members hear more agreement and the others more disagreement, so one camp falls silent. (iii) For $\beta\to\infty$ the fixed points are the equilibria of a majority game \citep{Castillo2026}: camp $g$ speaks only if $\eta T_{gg}-(1-T_{gg})\,p_h>\xi$, where $p_h$ is 1 if the other camp $h$ speaks and 0 if it is silent. Figure~\ref{fig:mfnet} compares runs of the reduced model with these equations.

\paragraph{The rule of the model.} Under the rule of the model an expectation changes only when a voice is heard, so its fixed point is the expected share of disagreeing voices \emph{among the meetings in which a voice is heard}. Take opinions frozen as at the start, so that a voice disagrees with probability $q_s$ if it comes from one's own camp and $q_o$ if it comes from the other ($q_s\approx0$, $q_o\approx1$). For a member of camp $g$ in a team with $n_s$ other members of its camp and $n_o$ of the other camp $h$, each present with probability $\phi$,
\begin{equation}
c_g(n_s,n_o)=\mathbb E\!\left[\frac{q_sA+q_oD}{A+D}\;\middle|\;A+D\ge1\right],\qquad A\sim\mathrm{Bin}(n_s,\phi\pi_g),\quad D\sim\mathrm{Bin}(n_o,\phi\pi_h),
\label{eq:mfshare}
\end{equation}
with $\pi_g=\sigma(a_0-\beta C_g)$. Two limits can be solved. \emph{Teams that last forever:} each member uses its team memory, and each kind of team (size and composition) has its own fixed point $C_g=c_g(n_s,n_o)$. \emph{Groups that are new in every meeting:} there is one expectation per camp, the average of Eq.~\eqref{eq:mfshare} over all kinds of meetings, weighted by the probability that a voice is heard, $h_g=\Pr(A+D\ge1)$. This weight matters, because when a camp falls silent at home, its members learn mostly in meetings where the other camp speaks. The share of team members present is measured from the schedule ($\phi\approx0.75$).

Each mean field matches its own limit (Table~\ref{tab:mfshare}, all points in \csvfile{S\_meanfield\_share}). Runs with teams that never change are within 0.06 of the first, runs with new groups in every round within about 0.08 of the second, and the full model lies between the two at every point. The two differ much only where the minority is a sizeable part of mixed groups ($m=0.2$) and norms are strong. At \tb{2} and $a_0=1$ the minority speaks 0.45 of the time when teams last and 0.02 when they do not. A lasting team with members of both camps can have two stable states, in which either camp speaks while the other is almost silent. In a team with two members of each camp, at \tb{2}, $a_0=1$ and $m=0.2$, $C_A=0.11$ and $C_B=0.95$ or the reverse, while the state with $C_A=C_B$ is unstable. We follow each kind of team from two starts, one slightly in favor of each camp, and take the mean. Such teams hold at most 4\% of the members at $m=0.2$, so this changes the mean field by at most 0.012.

\begin{table}[H]
\centering\small
\fitto{\linewidth}{\begin{tabular}{lccccc}
\toprule
$\beta$, $m$, $a_0$ & mean field: teams forever & runs: $p=1$ & runs: full model & runs: new groups & mean field: new groups\\
\midrule
\tb{1}, 0.05, 0 & 0.400 & 0.417 & 0.388 & 0.364 & 0.355\\
\tb{1}, 0.2, 1 & 0.495 & 0.488 & 0.429 & 0.374 & 0.405\\
\tb{1}, 0.2, 0 & 0.305 & 0.311 & 0.203 & 0.144 & 0.159\\
\tb{2}, 0.05, 1 & 0.568 & 0.604 & 0.536 & 0.462 & 0.436\\
\tb{2}, 0.05, $-1$ & 0.173 & 0.220 & 0.146 & 0.009 & 0.003\\
\tb{2}, 0.2, 3 & 0.653 & 0.623 & 0.569 & 0.454 & 0.538\\
\tb{2}, 0.2, 2 & 0.565 & 0.549 & 0.312 & 0.088 & 0.075\\
\tb{2}, 0.2, 1 & 0.432 & 0.445 & 0.044 & 0.023 & 0.020\\
\tb{2}, 0.2, 0 & 0.266 & 0.300 & 0.010 & 0.008 & 0.007\\
\bottomrule
\end{tabular}}
\caption{Speaking rate of the minority with frozen opinions ($\varepsilon=0.5$, start expecting agreement, 3000 rounds, mean over the last third, 20 runs per point): the two mean fields against runs with teams that never change ($p=1$), the full model ($p=0.95$) and new groups in every round without team memory. For a kind of team with two stable states, the mean field of lasting teams takes the mean of the two.}
\label{tab:mfshare}
\end{table}

\paragraph{Changing groups carry silence over.} A new team starts from the general expectation of each member. For the minority this expectation is high, because it is learned mostly where the majority speaks, so its members start silent in a new team, nobody hears them, and nothing is learned before the team ends (runs in \csvfile{S\_turnover}). Silence is thus carried from old groups into new ones, which is why the spiral is strongest when groups are redrawn often, as in the minimal model (Sec.~\ref{sec:minimal}).

\paragraph{Leaving a silent state.} Appendix~B of the main text derives the ODE~(10) and the mean field~(B4) for members who differ, and lists four things that the ODE leaves out. The numbers quoted there come from runs with the set-up of Table~IV and are in \csvfile{S\_escape\_ode\_terms} and \csvfile{S\_escape\_fast}. At the start, 28--30\% of the pairs within a camp disagree. The first three points slow the escape and the fourth speeds it up.


\section{When and where people are silent}\label{sec:where}

The main text splits every effect of silence into the amount of silence, who is silent and when they are silent. Since selective silence makes the minority quiet in mixed meetings and where it is outnumbered, the ``when'' part could mostly measure \emph{where} people are silent. The finer controls of Sec.~\ref{sec:odd} split it further into the type of meeting (per agent and meeting type minus per agent), the position in the meeting (per agent and position minus per agent and meeting type) and the rest (selective minus per agent and position), which is timing within each type and position. All versions run on the same seeds, so differences between them are paired, and their standard errors come from a bootstrap over seeds (1000 resamples, the same seeds for every version).

\paragraph{Threshold and time.} Table~\ref{tab:pairederr} gives the parts of the shift of $\epsc$ in the runs of Fig.~3 of the main text. The shift and its part due to the amount of silence differ clearly from zero at every $m$. The part due to who is silent does not at $m=0.05$, and the part due to when people are silent does not at $m=0.1$ and 0.2. Type of meeting and position change $\epsc$ by at most 0.0012. In the other run sets of the article the paired standard errors of the shift and its parts are 0.0004--0.0018. Table~\ref{tab:where_time} gives the slowing at $\varepsilon=0.575$, the smallest value at which at least 77\% of the runs of all six versions halve the gap, and shows that the finer controls match the selective run in how much members speak in mixed meetings and when outnumbered. Averaged over $\varepsilon=0.575$ and 0.6, selective silence is 1.36--1.48 times slower than random silence per agent and 1.26--1.38 times slower than random silence per agent and position, so the finer controls remove between a sixth and a quarter of the gap.

\begin{table}[H]
\centering\small
\fitto{\linewidth}{\begin{tabular}{c|cccccc}
\toprule
$m$ & shift & amount & who & when & type of meeting & position\\
\midrule
0.05 & $+0.0086$ (0.0010) & $+0.0056$ (0.0009) & $+0.0011$ (0.0006) & $+0.0019$ (0.0007) & $+0.0011$ (0.0005) & $-0.0000$ (0.0005)\\
0.1 & $+0.0106$ (0.0011) & $+0.0070$ (0.0009) & $+0.0035$ (0.0007) & $+0.0002$ (0.0006) & $+0.0007$ (0.0005) & $-0.0002$ (0.0004)\\
0.2 & $+0.0104$ (0.0010) & $+0.0064$ (0.0010) & $+0.0040$ (0.0008) & $-0.0000$ (0.0007) & $+0.0012$ (0.0006) & $-0.0006$ (0.0005)\\
\bottomrule
\end{tabular}}
\caption{The shift of $\epsc$ and its parts, with paired standard errors from a bootstrap over seeds in brackets ($r=0.3$, 200 runs per point; the runs of Fig.~3 of the main text; $\epsc$ with everyone speaking is 0.557, 0.548 and 0.539 at $m=0.05$, 0.1 and 0.2). Amount: random silence minus everyone speaking; who: random silence per agent minus random silence; when: selective silence minus random silence per agent; type of meeting: per agent and type minus per agent; position: per agent and position minus per agent and type.}
\label{tab:pairederr}
\end{table}

\begin{table}[H]
\centering\small
\fitto{\linewidth}{\begin{tabular}{cc|cccc|cccc}
\toprule
 & & \multicolumn{4}{c|}{ratio of half-times, selective against} & \multicolumn{4}{c}{speaking in mixed meetings / when outnumbered}\\
$m$ & $\varepsilon$ & everyone & per agent & \begin{tabular}[b]{@{}c@{}}per agent,\\ type\end{tabular} & \begin{tabular}[b]{@{}c@{}}per agent,\\ position\end{tabular} & per agent & \begin{tabular}[b]{@{}c@{}}per agent,\\ type\end{tabular} & \begin{tabular}[b]{@{}c@{}}per agent,\\ position\end{tabular} & selective\\
\midrule
0.05 & 0.575 & 2.07 & 1.37 & 1.27 & 1.27 & 0.86 / 0.86 & 0.83 / 0.82 & 0.82 / 0.80 & 0.83 / 0.81\\
0.10 & 0.575 & 2.09 & 1.38 & 1.34 & 1.34 & 0.86 / 0.85 & 0.84 / 0.83 & 0.83 / 0.82 & 0.84 / 0.82\\
0.20 & 0.575 & 2.22 & 1.64 & 1.57 & 1.48 & 0.86 / 0.85 & 0.85 / 0.85 & 0.85 / 0.84 & 0.85 / 0.84\\
\bottomrule
\end{tabular}}
\caption{Time to halve the gap at $\varepsilon=0.575$, and the speaking share in mixed meetings and of members who are outnumbered in each version (same runs as Table~\ref{tab:pairederr}). The finest control matches the selective run in both.}
\label{tab:where_time}
\end{table}

\paragraph{Where consensus lands.} Table~\ref{tab:where_wb} gives $w_B$ for all versions, including the control \emph{per agent, position and time} (Sec.~\ref{sec:odd}), which also copies when each camp is silent, by position and time window. Matched by type of meeting and position but spread evenly over time, silence keeps $w_B$ within 0.005 of 0.30. The control that copies the timing reproduces 68--115\% of the fall from there to selective silence, and it is as slow as selective silence, or up to 14\% slower, at every value of $\varepsilon$ at which at least half of the runs of every version halve the gap (\csvfile{S\_time\_ratios}). In the first 60 rounds the minority speaks in mixed meetings about as rarely with it as with selective silence (0.80, 0.69 and 0.50 against 0.81, 0.70 and 0.52 at \tb{1}, \tb{2} and \tb{4} and $m=0.05$). The rest of the shift depends on which members are silent within a window.

\begin{table}[H]
\centering\small
\fitto{\linewidth}{\begin{tabular}{cc|cccccc|c}
\toprule
$m$ & $\beta$ & random & per agent & per agent, type & per agent, position & per agent, position, time & selective & share\\
\midrule
0.05 & \tb{1} & 0.299 & 0.298 & 0.299 & 0.301 & 0.292 & 0.290 & 0.83\\
0.05 & \tb{2} & 0.299 & 0.298 & 0.298 & 0.300 & 0.281 & 0.278 & 0.88\\
0.05 & \tb{4} & 0.299 & 0.296 & 0.297 & 0.302 & 0.258 & 0.263 & 1.15\\
0.2 & \tb{1} & 0.300 & 0.298 & 0.300 & 0.301 & 0.282 & 0.274 & 0.71\\
0.2 & \tb{2} & 0.301 & 0.296 & 0.298 & 0.300 & 0.246 & 0.224 & 0.71\\
0.2 & \tb{4} & 0.301 & 0.291 & 0.293 & 0.295 & 0.200 & 0.156 & 0.68\\
\bottomrule
\end{tabular}}
\caption{Weight of the minority in the final opinion, $w_B$, for the versions of the model ($\varepsilon=0.7$, 40 runs per point; all runs reach consensus; 0.300 with everyone speaking). The parts of the change follow by difference. Share: the part of the difference between the control per agent and position and selective silence that the control which also copies the timing reproduces.}
\label{tab:where_wb}
\end{table}

\paragraph{When the final opinion moves.} The runs at $m=0.2$ were repeated for selective silence and the control per agent and position with a record of every meeting (20 runs per point). Each run is split into four phases by the gap between the camps, relative to its value at the end of the warm-up. In the selective runs the minority is silent in the mixed meetings of the first phase, which lasts about 60 rounds, and speaks again as the camps draw together. In the control its speaking is the same in every phase (\csvfile{S\_phase\_speaking}). By Eq.~(8) of the main text the mean opinion moves only through silent members who are pulled, and its total drift gives $w_B$. Table~\ref{tab:phase_drift} splits the change of $w_B$ by phase. With selective silence, 71--73\% of it happens before the gap falls below a quarter of its initial value, and per round it is six to ten times faster in the two middle phases, in which the camps merge, than in the first. In the control the change stays within 0.003 of zero in every phase.

\begin{table}[H]
\centering\small
\begin{tabular}{cl|cccc|c}
\toprule
$\beta$ & version & above 3/4 & 1/2--3/4 & 1/4--1/2 & below 1/4 & $w_B$\\
\midrule
\tb{1} & selective & $-0.0078$ & $-0.0055$ & $-0.0044$ & $-0.0073$ & 0.275\\
\tb{1} & per agent, position & $-0.0010$ & $+0.0012$ & $+0.0019$ & $-0.0002$ & 0.302\\
\tb{2} & selective & $-0.0174$ & $-0.0179$ & $-0.0174$ & $-0.0196$ & 0.228\\
\tb{2} & per agent, position & $-0.0006$ & $+0.0014$ & $+0.0018$ & $-0.0013$ & 0.301\\
\tb{4} & selective & $-0.0266$ & $-0.0395$ & $-0.0382$ & $-0.0415$ & 0.154\\
\tb{4} & per agent, position & $-0.0020$ & $+0.0002$ & $-0.0001$ & $-0.0024$ & 0.296\\
\bottomrule
\end{tabular}
\caption{Change of $w_B$ in each phase of the merge (mean over 20 runs; same runs as \csvfile{S\_phase\_speaking}). The four phases add up to $w_B-0.30$.}
\label{tab:phase_drift}
\end{table}

\paragraph{An estimate of the drift with no fitted coefficient.} Section~III\,D of the main text gives a rule for who pulls whom [Eq.~(D1)] and its consequence for two narrow camps, $w_B\approx\langle\rho\rangle$ with $\rho$ of Eq.~(9). In a meeting, let $n'$ be the number of speakers other than $i$ and $j$. If $j$ speaks, its voice adds $(x_j-x_i)/(n'+2)$ to the step of $i$: a speaking $i$ moves to the mean of $n'+2$ voices, and a silent $i$ to the mean of $n'+1$ voices and its own opinion. In both cases $i$ moves only if the opinions of $i$, $j$ and the other speakers pass the confidence test, and the same test decides whether $i$ pulls $j$ when $i$ speaks. Given the past and the meeting, members decide independently, so the expected pull of $j$ on $i$ is $\pi_jc_{ij}(x_j-x_i)$, where $c_{ij}$ is the mean of $1/(n'+2)$ over the speaking of the others, counted as zero when the test fails, and the pull of $i$ on $j$ is $\pi_ic_{ij}(x_i-x_j)$. For two camps at single points with gap $G$, a mixed meeting therefore moves the sum of the opinions of $A$ by $-G\sum\pi_jc_{ij}$ and that of $B$ by $+G\sum\pi_ic_{ij}$, both sums over the pairs with $i$ in $A$ and $j$ in $B$. If the members of each camp speak with the same probability in these meetings, the two sums are in the ratio $\pi_B:\pi_A$, and the means of the camps, of sizes $(1-r)N$ and $rN$, move in the ratio $\pi_B/(1-r):\pi_A/r$. The majority thus makes the share $\rho$ of the expected closing of the gap, and $w_B$, its share of the whole closing, is about the mean of $\rho$ over the closing. This treats the camps as points and uses camp averages of how often people speak. Each phase of Table~\ref{tab:phase_drift} closes a quarter of the gap, so in each phase $\Delta w_B\approx(\rho-r)/4$, with the speaking shares of the phase (\csvfile{S\_drift\_law}). Over the first three phases this gives $-0.0170$, $-0.0493$ and $-0.1001$ at \tb{1}, \tb{2} and \tb{4}, against $-0.0176$, $-0.0527$ and $-0.1042$ in the runs (run by run, the correlation is 0.97), and a change within 0.002 of zero for the control. It misses the last phase, whose shares are averages over the long time after the merge while the last quarter of the gap closes early. Over the whole merge it gives 69--70\% of the fall of $w_B$.


\section{The minimal model}\label{sec:minimal}

\begin{figure}[H]
\centering
\includegraphics[width=\linewidth]{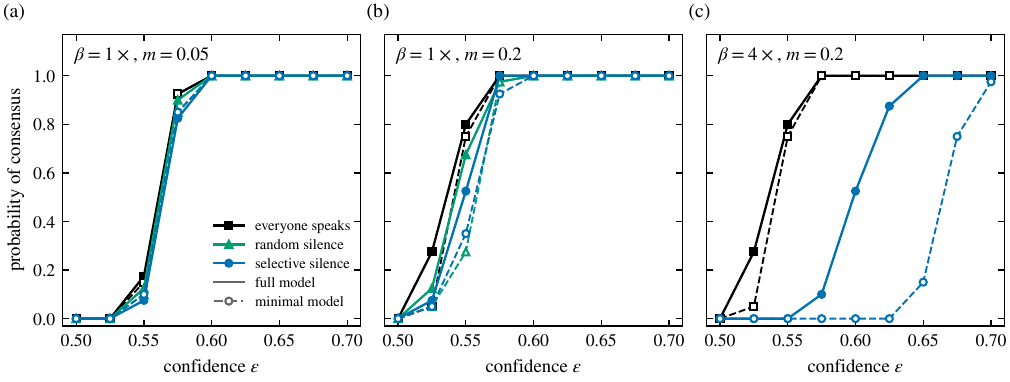}
\caption{The minimal model against the full model. Probability of consensus against $\varepsilon$ in the full model (solid lines, filled markers) and in the minimal model (dashed lines, open markers), with everyone speaking, random silence of the same share and selective silence. (a) Calibrated $\beta$, $m=0.05$. (b) Calibrated $\beta$, $m=0.2$. (c) \tb{4}, $m=0.2$; random silence was not run here.}
\label{fig:minimal}
\end{figure}

The minimal model draws new groups in every round, gives each agent at most one group per round and has no team memory ($p=0$, $o=a=1$, $f_0=\infty$). It gives nearly the same picture as the full model (Table~\ref{tab:minimal}, Fig.~\ref{fig:minimal}), with nearly the same threshold without silence, a similar shift at the calibrated $\beta$, the slowing, and the landing point. At $\varepsilon=0.7$ the minority weighs 0.296, 0.289 and 0.262 at \tb{1}, \tb{2} and \tb{4} for $m=0.05$, and 0.269, 0.194 and 0.112 for $m=0.2$ (full model: 0.290, 0.278, 0.263 and 0.274, 0.224, 0.156). Its lock under strong norms is stronger ($\epsc=0.666$ against 0.600 at \tb{4} and $m=0.2$), as Sec.~\ref{sec:meanfield} predicts for groups that change often. At the calibrated $\beta$ the shift in the minimal model comes from the amount of silence, since random and selective silence give the same $\epsc$, whereas with lasting teams who is silent adds to it. A version with a fixed group size $k=4$ gives the same picture around its own bound, $\sqrt{2/4}=0.71$.

\begin{table}[H]
\centering\small
\begin{tabular}{l|ccc|ccc}
\toprule
 & \multicolumn{3}{c|}{full model} & \multicolumn{3}{c}{minimal model}\\
 & everyone & random & selective & everyone & random & selective\\
\midrule
$\epsc$, \tb{1}, $m=0.05$ & 0.560 & 0.562 & 0.565 & 0.560 & 0.564 & 0.564\\
$\epsc$, \tb{1}, $m=0.2$ & 0.536 & 0.543 & 0.548 & 0.543 & 0.555 & 0.554\\
$\epsc$, \tb{4}, $m=0.2$ & 0.536 & -- & 0.600 & 0.543 & -- & 0.666\\
\bottomrule
\end{tabular}
\caption{Critical confidence in the full and the minimal model (40 runs per point; standard errors about 0.002; random: the same speaking share for everyone).}
\label{tab:minimal}
\end{table}

\section{Variants and sensitivity}\label{sec:variants}

\paragraph{Variants.} Table~\ref{tab:variants} gives $\epsc$ with everyone speaking and with selective silence for 22 variants of the model, each changing one assumption (100 runs per point, $\varepsilon$ from 0.5 to 0.7), and Appendix~C of the main text discusses them. When opinions change during the warm-up, most runs that reach consensus do so before silence starts, and the shift almost disappears. This is why opinions are fixed during the warm-up.

\begin{table}[H]
\centering\small
\begin{tabular}{l|ccc|ccc}
\toprule
 & \multicolumn{3}{c|}{$m=0.05$} & \multicolumn{3}{c}{$m=0.2$}\\
variant & everyone & selective & shift & everyone & selective & shift\\
\midrule
full model (reference) & 0.559 & 0.565 & $+0.006$ & 0.538 & 0.550 & $+0.012$\\
$N=250$ & 0.562 & 0.567 & $+0.005$ & 0.543 & 0.554 & $+0.011$\\
$N=1000$ & 0.557 & 0.564 & $+0.007$ & 0.535 & 0.549 & $+0.014$\\
$N=2000$ & 0.554 & 0.564 & $+0.010$ & 0.534 & 0.549 & $+0.015$\\
$N=4000$ & 0.556 & 0.566 & $+0.010$ & 0.532 & 0.548 & $+0.016$\\
minority share $r=0.2$ & 0.559 & 0.565 & $+0.006$ & 0.549 & 0.563 & $+0.014$\\
equal camps, $r=0.5$ & 0.558 & 0.566 & $+0.008$ & 0.533 & 0.547 & $+0.014$\\
spread $s_0=0.1$ & 0.566 & 0.573 & $+0.007$ & 0.555 & 0.566 & $+0.011$\\
spread $s_0=0.3$ & 0.548 & 0.557 & $+0.009$ & 0.521 & 0.529 & $+0.008$\\
$\mu=0.5$ & 0.552 & 0.561 & $+0.009$ & 0.528 & 0.542 & $+0.014$\\
$\lambda=0.05$ & 0.559 & 0.563 & $+0.004$ & 0.538 & 0.547 & $+0.009$\\
$\lambda=0.5$ & 0.559 & 0.566 & $+0.007$ & 0.538 & 0.550 & $+0.012$\\
disagreement distance $\delta=0.5$ & 0.559 & 0.565 & $+0.006$ & 0.538 & 0.551 & $+0.013$\\
disagreement distance $\delta=\varepsilon/2$ & 0.559 & 0.567 & $+0.008$ & 0.538 & 0.557 & $+0.019$\\
deciding in turn, $w_0=1$ & 0.559 & 0.568 & $+0.009$ & 0.538 & 0.553 & $+0.015$\\
deciding in turn, $w_0=5$ & 0.559 & 0.567 & $+0.008$ & 0.538 & 0.549 & $+0.011$\\
no team memory ($f_0=\infty$) & 0.559 & 0.564 & $+0.005$ & 0.538 & 0.549 & $+0.011$\\
no warm-up & 0.557 & 0.566 & $+0.009$ & 0.539 & 0.549 & $+0.010$\\
opinions change during the warm-up & 0.557 & 0.559 & $+0.002$ & 0.539 & 0.540 & $+0.001$\\
pairwise rule & $>0.70$ & $>0.70$ & -- & 0.647 & 0.643 & $-0.004$\\
anchoring, $\alpha=0.01$ & $>0.70$ & $>0.70$ & -- & 0.529 & 0.547 & $+0.018$\\
conviction, $\beta_X=1$ & 0.559 & 0.570 & $+0.011$ & 0.538 & 0.554 & $+0.016$\\
talkativeness, $\sigma_a=1$ & 0.559 & 0.565 & $+0.006$ & 0.538 & 0.550 & $+0.012$\\
\bottomrule
\end{tabular}
\caption{$\epsc$ in 22 variants of the model (100 runs per point; standard errors 0.001--0.002, larger for $N=4000$). $>0.70$: no transition in the range of the runs.}
\label{tab:variants}
\end{table}

\paragraph{Three checks of realism.} Table~VI of the main text changes three parts of the model that rest more on convenience than on data. The soft bound multiplies the pull of a heard set by a weight that falls linearly from 1 at a variance of $\varepsilon^2/4$ to 0 at $3\varepsilon^2/4$ (1/2 at the bound $\varepsilon^2/2$). The weight reaches zero on purpose, because a pull that never ends would join any two camps given enough time, and the threshold would then only measure the length of the runs. Certainty sets $\beta_i=\beta\max(0,1-|x_i|)$. Each variant was calibrated again with the procedure of the main text. The soft bound needs a stronger norm ($\beta=3.96$) because $\varepsilon=0.6$, where the calibration is made, lies further above its threshold, so the camps merge sooner and members meet less disagreement. Certainty needs one ($\beta=4.41$) because the average member feels about half of it. Under the soft bound the threshold lies at 0.99 and 0.96 times $\sqrt{2/9}=0.471$, the confidence at which a group of six stops pulling a lone outsider at the distance between the camps, against 0.96 and 0.93 times the bound 0.577 in the base model. Under certainty, members near the center speak 0.61--0.78 of the time just above the transition, against 0.73--0.84 in the base model, while members with extreme views speak more. All versions and the parts of the shift are in \resfile{27b\_thresholds.csv} and \resfile{27c\_landing.csv}.

\paragraph{Revealing the true opinions.} A silent start, in which every member expects disagreement ($C_i=1$, no warm-up) although its own camp agrees, stands for a misread climate. Table~\ref{tab:reveal} compares it with the normal start, without reveal, with the true opinions in the room shown from round 1 on, and with a poll of five rounds at the start or from round 200 (selective silence, 40 runs per point, 3000 rounds without early stop). After a silent start, the poll restores consensus in most settings, and the late poll works as well as the early one, because nothing moves while everyone is silent. At $\varepsilon=0.6$ and $m=0.2$, close to the threshold at these strengths, speaking returns but consensus does not. In the 90--130 rounds before most people speak again, meetings within each camp recover first and the camps draw together. Shown at every meeting, the true opinions expose the real disagreement in mixed meetings, where people then fall silent. At $\varepsilon=0.6$, $m=0.05$ and \tb{4}, speaking in mixed meetings falls from 0.83 to 0.14, and consensus, which here rests on rare mixed meetings, fails. At $m=0.2$, where mixed meetings are common and members overestimate the disagreement they face, it helps. It also removes the shift of the landing point, whereas a poll at the start does not. When speaking follows the meeting at hand, it depends only on who is present, as under random silence per agent and position, which leaves $w_B$ at 0.30 (Sec.~\ref{sec:where}).

\begin{table}[H]
\centering\small
\fitto{\textwidth}{\begin{tabular}{lll|ccc|cccc|cc}
\toprule
 & & & \multicolumn{3}{c|}{normal start} & \multicolumn{4}{c|}{silent start} & \multicolumn{2}{c}{$w_B$, normal start}\\
$\varepsilon$ & $m$ & $\beta$ & none & always & poll & none & always & poll & late poll & none & always\\
\midrule
0.6 & 0.05 & \tb{1} & 1.00 & 1.00 & 1.00 & 1.00 & 1.00 & 1.00 & 1.00 & 0.291 & 0.287\\
 & & \tb{4} & 1.00 & 0.10 & 0.95 & 0.15 & 0.05 & 0.97 & 0.95 & 0.258 & 0.276\\
 & & \tb{5} & 1.00 & 0.00 & 0.95 & 0.00 & 0.00 & 0.95 & 1.00 & 0.225 & --\\
 & 0.2 & \tb{1} & 1.00 & 1.00 & 1.00 & 1.00 & 1.00 & 1.00 & 1.00 & 0.258 & 0.268\\
 & & \tb{4} & 0.53 & 0.68 & 0.75 & 0.05 & 0.68 & 0.12 & 0.15 & 0.073 & 0.170\\
 & & \tb{5} & 0.25 & 0.38 & 0.45 & 0.00 & 0.25 & 0.05 & 0.00 & 0.074 & 0.267\\
0.7 & 0.05 & \tb{1} & 1.00 & 1.00 & 1.00 & 1.00 & 1.00 & 1.00 & 1.00 & 0.290 & 0.289\\
 & & \tb{4} & 1.00 & 1.00 & 1.00 & 0.53 & 1.00 & 1.00 & 1.00 & 0.263 & 0.281\\
 & & \tb{5} & 1.00 & 1.00 & 1.00 & 0.00 & 1.00 & 1.00 & 1.00 & 0.258 & 0.282\\
 & 0.2 & \tb{1} & 1.00 & 1.00 & 1.00 & 1.00 & 1.00 & 1.00 & 1.00 & 0.274 & 0.288\\
 & & \tb{4} & 1.00 & 1.00 & 1.00 & 0.65 & 1.00 & 1.00 & 1.00 & 0.156 & 0.284\\
 & & \tb{5} & 1.00 & 1.00 & 1.00 & 0.00 & 1.00 & 1.00 & 1.00 & 0.138 & 0.289\\
\bottomrule
\end{tabular}}
\caption{Revealing the true opinions: probability of consensus under selective silence after a normal start or a silent start, without reveal (none), with the true opinions shown from round 1 on (always), in a poll in rounds 1--5 (poll) or in rounds 200--204 (late poll; after a normal start it gives the same values as no reveal). Last columns: $w_B$ among the runs that reach consensus, after a normal start, without reveal and with the true opinions always shown (with a poll at the start, within 0.015 of no reveal).}
\label{tab:reveal}
\end{table}

\paragraph{Limited attention and a speaking share of 60\%.} Under limited attention a member who hears more than three other voices attends to three of them, drawn at random in each meeting, plus its own view, so that no group pulls a lone outsider further than a group of four. The variant was first calibrated at $\varepsilon=0.75$, which turned out to lie far above its threshold (0.622 at $m=0.05$) and gave a norm 2.2 times that of the base model. It was calibrated again at $\varepsilon=0.665$, which lies as far above its threshold as $\varepsilon=0.6$ lies above that of the base model, and Table~\ref{tab:emp_eps} gives both. With everyone speaking the threshold rises by 0.065 ($m=0.05$) and 0.026 ($m=0.2$), much less than the bound of a group of four (0.707) suggests, because spread camps let groups of four bridge between their inner tails. The odds ratios of speaking between local majority and minority are 2.9 and 2.5 under limited attention and 1.4 and 1.5 at a share of 60\%, within the survey range. Times and landing points are in \csvfile{S\_attention\_share60\_time}.

\begin{table}[H]
\centering\small
\fitto{\textwidth}{\begin{tabular}{ll|cccc|cccc}
\toprule
variant & $m$ & everyone & random & per agent & selective & shift & amount & who & when\\
\midrule
limited attention, $\varepsilon=0.75$ & 0.05 & 0.622 & 0.630 & 0.638 & 0.648 & $+0.026$ & $+0.008$ & $+0.008$ & $+0.010$\\
 & 0.2 & 0.565 & 0.580 & 0.601 & 0.612 & $+0.047$ & $+0.014$ & $+0.021$ & $+0.011$\\
limited attention & 0.05 & 0.622 & 0.629 & 0.635 & 0.639 & $+0.018$ & $+0.007$ & $+0.006$ & $+0.004$\\
 & 0.2 & 0.565 & 0.573 & 0.585 & 0.586 & $+0.021$ & $+0.008$ & $+0.012$ & $+0.001$\\
share 60\% & 0.05 & 0.557 & 0.568 & 0.569 & 0.568 & $+0.011$ & $+0.011$ & $+0.001$ & $-0.001$\\
 & 0.2 & 0.539 & 0.556 & 0.560 & 0.556 & $+0.017$ & $+0.017$ & $+0.004$ & $-0.004$\\
\bottomrule
\end{tabular}}
\caption{Limited attention and a speaking share of 60\%: $\epsc$ of the four versions ($r=0.3$; 200 runs per point; standard error 0.001) and the parts of the shift (amount: random silence minus everyone speaking; who: random silence per agent minus random silence; when: selective silence minus random silence per agent). Calibration: $a_0=1.98$, $\beta=5.93$ (limited attention, $\varepsilon=0.75$); $a_0=2.01$, $\beta=3.61$ (limited attention); $a_0=0.50$, $\beta=1.59$ (share 60\%). Base model: 0.557 and 0.539 with everyone speaking, shift $+0.009$ and $+0.010$.}
\label{tab:emp_eps}
\end{table}

\paragraph{Persistence of teams.} Long-lasting contacts slow down spreading on temporal networks \citep{Masuda2013}. With everyone speaking, lasting teams do not slow consensus here. Near the transition the half-time stays between 47 and 63 rounds for $p$ up to 0.99, while the probability of consensus rises (Table~\ref{tab:persistence}). When teams never change ($p=1$), many runs bring most but not all agents together, so fewer runs meet the consensus criterion. With selective silence, the slowing is 2.1 to 3.5 wherever enough runs halve the gap, and smaller at $p=1$.

\begin{table}[H]
\centering\small
\fitto{\linewidth}{\begin{tabular}{c|cccc|cccc}
\toprule
 & \multicolumn{4}{c|}{$m=0.3$} & \multicolumn{4}{c}{$m=0.4$}\\
$p$ & consensus & half-time & consensus, sel. & sel. / everyone & consensus & half-time & consensus, sel. & sel. / everyone\\
\midrule
0 & 0.69 & 61 & 0.47 & -- & 0.72 & 63 & 0.42 & --\\
0.5 & 0.68 & 59 & 0.43 & -- & 0.79 & 59 & 0.54 & 3.5\\
0.8 & 0.83 & 63 & 0.53 & 2.8 & 0.86 & 56 & 0.62 & 3.1\\
0.9 & 0.85 & 62 & 0.61 & 2.8 & 0.91 & 54 & 0.67 & 2.6\\
0.95 & 0.91 & 57 & 0.68 & 2.5 & 0.95 & 53 & 0.78 & 2.8\\
0.98 & 0.90 & 51 & 0.73 & 2.8 & 0.97 & 47 & 0.82 & 2.4\\
0.99 & 0.93 & 51 & 0.73 & 2.8 & 0.95 & 50 & 0.79 & 2.1\\
1 & 0.54 & 52 & 0.47 & 1.8 & 0.41 & 41 & 0.56 & 1.7\\
\bottomrule
\end{tabular}}
\caption{Persistence of teams ($\varepsilon=0.55$, $r=0.3$, 200 runs per point). Consensus: share of runs with consensus with everyone speaking (and with selective silence); half-time: mean time to halve the gap with everyone speaking, in rounds; sel. / everyone: ratio of half-times, shown where at least half of the runs of both versions halve the gap.}
\label{tab:persistence}
\end{table}

\paragraph{Silence that can be seen.} With a visibility of silence $\nu=0.2$ and the model calibrated again ($a_0=2.006$, $\beta=2.784$), $\epsc$ in synthetic groups ($m=0.2$) is 0.539 with everyone speaking, 0.548 with random silence per agent and 0.548 with selective silence (0.539, 0.549 and 0.549 with $\nu=0$), and the largest slowing is 2.45 (2.42 with $\nu=0$). In the contact data every threshold stays within 0.005 of its value with $\nu=0$ (\resfile{23c\_contact.csv}).

\begin{figure}[H]
\centering
\includegraphics[width=\linewidth]{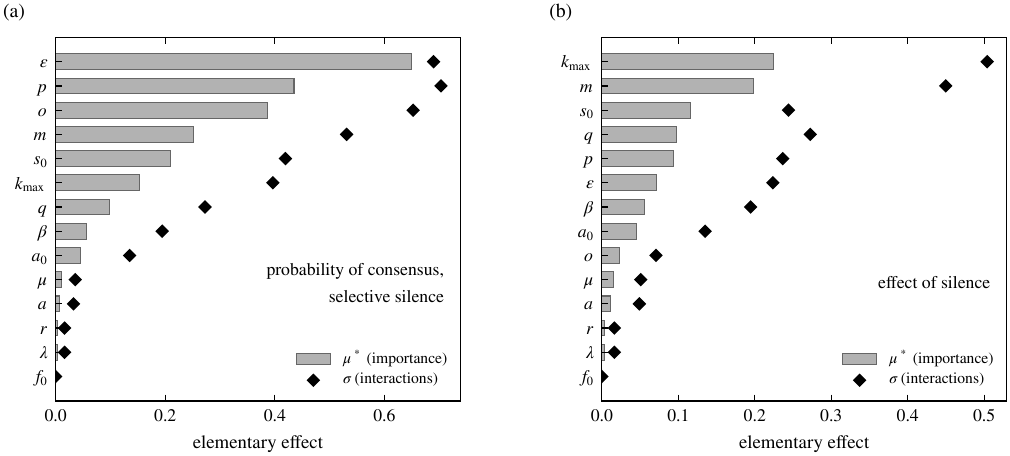}
\caption{Morris screening of the 14 parameters (symbols as in Table~II of the main text). Bars: mean absolute elementary effect $\mu^*$ (importance); diamonds: its standard deviation $\sigma$ (interactions and nonlinearity). (a) Probability of consensus with selective silence. (b) Effect of silence, that is, the probability of consensus with everyone speaking minus that with selective silence.}
\label{fig:morris}
\end{figure}

\paragraph{Sensitivity.} A Morris screening \citep{Morris1991} varies 14 parameters at once over wide ranges: $\varepsilon\in[0.4,0.9]$, $m\in[0,0.4]$, $p\in[0.5,1]$, $o\in[1.5,6]$, $k_{\max}\in[2,10]$, $q\in[0.3,0.9]$, $a\in[0.2,1]$, $\beta\in[0,8]$, $a_0\in[0,5]$, $f_0\in[0.25,5]$, $\lambda\in[0.05,0.5]$, $\mu\in[0.3,1]$, $s_0\in[0.05,0.3]$ and $r\in[0.2,0.5]$ (20 trajectories, 20 runs per point, 2000 main rounds). Two outcomes are screened: the probability of consensus with selective silence, and the effect of silence, that is, the probability of consensus with everyone speaking minus that with selective silence. Consensus depends mostly on $\varepsilon$, $p$, $o$, $m$, $s_0$ and $k_{\max}$, and the effect of silence mostly on $k_{\max}$, $m$, $s_0$ and $q$ (Fig.~\ref{fig:morris}). The effect of silence thus depends most on the size of the groups and on how often the camps meet, as the bound suggests.

\section{Contact data: further checks}\label{sec:contact}

The contact data, the camps and the bounds are described in Sec.~IV\,E of the main text, and the groups per pass in which one camp has a single member are in \csvfile{S\_lone\_outsiders}.

\paragraph{Pairs, spread and start point.} Appendix~C of the main text summarizes three checks of the first runs, which started at the beginning of each recording. Taking out all pair encounters between the camps (the same two people of different camps meeting as a pair, with gaps of at most three windows) raises $\epsc$ in the workplace by only about 0.02. With only groups of three left to join the camps it is 0.720, about 0.10 below their bound, and in the schools it changes by less than 0.004 (\csvfile{S\_pairs}). As the spread of the camps grows, $\epsc$ falls below the bound, much more in the workplace than in the schools (\csvfile{S\_spread}), because its minority meets the other camp 5.7 times per member before it has drawn halfway together, against 0 and 0.5 times in the primary and the high school, mostly in a burst of contact at the start of the recording, about 14 times the average rate. Runs started at the first round of each recorded day and at eight evenly spaced points of a pass show that the threshold depends on the start (\csvfile{S\_starts}). In the primary school, two starts with about the same early contact give 0.623 and 0.694, so what decides is the order of meetings in the first hours. Table~\ref{tab:randomstart} compares the random starts used in the main text with runs from the start of the recording. Since every seed has its own start, shared by all versions, the shifts can also be compared start by start. Selective silence lowers the lowest $\varepsilon$ with consensus for at most 15\% of the starts at \tb{1} and at most 5\% at \tb{4}.

\begin{table}[H]
\centering\small
\begin{tabular}{lcccc}
\toprule
 & high school & primary 1--2 $|$ 3--5 & primary 1--3 $|$ 4--5 & workplace\\
\midrule
everyone speaks & 0.695 (0.692) & 0.682 (0.699) & 0.629 (0.631) & 0.688 (0.672)\\
random silence & 0.697 (0.691) & 0.682 (0.698) & 0.636 (0.648) & 0.701 (0.669)\\
random silence per agent & 0.699 (0.692) & 0.683 (0.699) & 0.644 (0.652) & 0.707 (0.679)\\
selective, \tb{1} & 0.701 (0.696) & 0.687 (0.699) & 0.650 (0.654) & 0.718 (0.680)\\
selective, \tb{2} & 0.737 (0.733) & 0.692 (0.705) & 0.668 (0.671) & 0.735 (0.692)\\
selective, \tb{4} & 0.775 (0.768) & 0.698 (0.706) & 0.686 (0.692) & 0.751 (0.715)\\
knock-out, everyone speaks & 0.775 (0.769) & 0.740 (0.773) & 0.687 (0.699) & 0.728 (0.677)\\
\bottomrule
\end{tabular}
\caption{$\epsc$ within ten passes with a random start for every run (Table~III of the main text), and from the start of the recording in brackets. Knock-out: lone outsiders out of the groups of four (out of the groups of five in the second split).}
\label{tab:randomstart}
\end{table}

\paragraph{The one-child bridge.} The analysis of the bridge in the second split of the primary school (Sec.~IV\,E of the main text) uses runs from the start of the recording that never stop early (30 passes, 50 runs per point). Table~\ref{tab:bridge} gives the first move of the bridging child in a meeting with its four hosts and its speaking among its own camp before and after that move. Where the child ends in the runs that fail is in \csvfile{S\_bridge\_nostop}, and the runs in which chosen people are made to speak, shown in Fig.~6(d) of the main text, are in \resfile{15e\_outspoken.csv}. At \tb{1}, the child's speaking among its own camp after it has crossed (0.35) is close to that of a member who expects only disagreement, $\sigma(a_0-\beta)=0.34$.

\begin{table}[H]
\centering\small
\fitto{\linewidth}{\begin{tabular}{lcccc}
\toprule
selective silence & runs & \begin{tabular}[b]{@{}c@{}}child silent at\\ its first move\end{tabular} & \begin{tabular}[b]{@{}c@{}}hosts' move then\\ (share of the gap)\end{tabular} & \begin{tabular}[b]{@{}c@{}}child speaks at home,\\ before $\to$ after\end{tabular}\\
\midrule
\tb{1}, consensus & 256 & 5\% & 0.20 & 0.87 $\to$ 0.88\\
\tb{1}, no consensus, child crossed & 44 & 27\% & 0.14 & 0.87 $\to$ 0.35\\
\tb{4}, consensus & 140 & 38\% & 0.12 & 0.86 $\to$ 0.87\\
\tb{4}, no consensus, child crossed & 154 & 91\% & 0.02 & 0.86 $\to$ 0.13\\
\bottomrule
\end{tabular}}
\caption{The first move of the bridging child in a meeting with its four hosts, and its speaking in meetings with only its own camp before and after that move (same runs as \csvfile{S\_bridge\_nostop}; hosts' move for $\varepsilon=0.62$--0.70).}
\label{tab:bridge}
\end{table}

\paragraph{Groups built in other ways.} All contact-data runs above use the maximal cliques of the contact graph of each 20-second window (A0). We built the groups in two other ways, with the same camps: the connected components of the contact graph of each 20-second window (A1), which put every chain of contacts into one group, and the maximal cliques of 60-second windows (A2). A0 and A1 bracket the real conversation groups. Besides the largest group with a lone outsider ($K^*$), we defined before the runs the largest size whose bridging groups recur and have a way back ($K_{\mathrm{rec}}$): at least two groups of that size with a lone outsider per pass, and at least 50 groups per pass with $K_{\mathrm{rec}}-1$ or more members of one camp, since an outsider pulled across can pull its own camp only in a group of about that size. Table~\ref{tab:defs} gives the groups, and \csvfile{S\_thresholds\_group\_definitions} the thresholds of all twelve cases. With 60-second cliques, $\epsc$ with everyone speaking sits 0.005--0.014 below the bound of $K_{\mathrm{rec}}$ in all four cases, as with 20-second cliques. With components, it lies above the bound of $K^*$ (by 0.022--0.060) and below that of $K_{\mathrm{rec}}$ (by 0.011--0.087). The largest components with a lone outsider occur once per pass and cannot merge two camps on their own, but they help. In the high school, taking the lone outsider out of all components of at least $K_{\mathrm{rec}}=9$ members moves $\epsc$ within 30 passes from 0.384 to 0.493, just below the bound of the next size (0.500), while a control that takes a random member out of as many one-camp components changes nothing. Strong norms raise $\epsc$ within ten passes in eleven of the twelve cases, the exception being the second split with components, where silence lowers it by up to 0.05.

\begin{table}[H]
\centering\small
\fitto{\linewidth}{\begin{tabular}{ll|rrrrcccc}
\toprule
 & groups & rounds & groups & mean size & largest & $K^*$ (per pass) & bound & $K_{\mathrm{rec}}$ (per pass) & bound\\
\midrule
high school & A0 & 7375 & 172{,}035 & 2.05 & 5 & 4 (3) & 0.707 & 4 (3) & 0.707\\
 & A1 & 7375 & 130{,}133 & 2.37 & 26 & 19 (1) & 0.324 & 9 (2) & 0.471\\
 & A2 & 2460 & 88{,}930 & 2.09 & 6 & 4 (6) & 0.707 & 4 (6) & 0.707\\
\midrule
primary 1--2 $|$ 3--5 & A0 & 3100 & 101{,}549 & 2.10 & 5 & 4 (55) & 0.707 & 4 (55) & 0.707\\
 & A1 & 3100 & 58{,}542 & 2.85 & 31 & 22 (1) & 0.302 & 15 (3) & 0.365\\
 & A2 & 1035 & 63{,}546 & 2.20 & 5 & 5 (3) & 0.632 & 5 (3) & 0.632\\
\midrule
primary 1--3 $|$ 4--5 & A0 & 3100 & 101{,}549 & 2.10 & 5 & 5 (2) & 0.632 & 5 (2) & 0.632\\
 & A1 & 3100 & 58{,}542 & 2.85 & 31 & 19 (1) & 0.324 & 15 (2) & 0.365\\
 & A2 & 1035 & 63{,}546 & 2.20 & 5 & 5 (3) & 0.632 & 5 (3) & 0.632\\
\midrule
workplace & A0 & 18{,}488 & 73{,}823 & 2.03 & 4 & 4 (5) & 0.707 & 4 (5) & 0.707\\
 & A1 & 18{,}488 & 61{,}897 & 2.22 & 18 & 11 (1) & 0.426 & 7 (22) & 0.535\\
 & A2 & 6526 & 41{,}360 & 2.07 & 5 & 5 (11) & 0.632 & 5 (11) & 0.632\\
\bottomrule
\end{tabular}}
\caption{Groups under three definitions (per pass through the data). A0: maximal cliques of 20-second windows (main text); A1: connected components of 20-second windows; A2: maximal cliques of 60-second windows. $K^*$: largest group with a lone outsider; $K_{\mathrm{rec}}$: largest size with at least two such groups per pass and a way back (see text); in brackets, the number of groups of that size with a lone outsider per pass. Bound: $\sqrt{2/K}$.}
\label{tab:defs}
\end{table}

\paragraph{The order of meetings.} Putting the 20-second windows of each pass in a random order, a new order for every run, keeps the groups of every window and removes all temporal correlations \citep{Cencetti2021,Gallo2024} (\csvfile{S\_order\_thresholds}, while \csvfile{S\_order\_consensus\_time} adds a third order, in which blocks of 45 windows, 15 minutes, are shuffled, which keeps almost all encounters whole). Where many people bridge the camps, the order hardly matters for the threshold ($+0.004$ in the high school, $+0.010$ in the first split). Where the bridge rests on one or two people, shuffled windows raise $\epsc$ above the bound ($+0.048$ in the second split, $+0.027$ in the workplace). In the primary school the bridge is an episode, because its two groups of five come about 80 seconds apart, and with shuffled windows $\epsc$ moves close to its value without the bridge (0.677 against 0.687), while shuffled blocks keep most of the chance of consensus (with everyone speaking at $\varepsilon=0.65$, 0.83 in the original order, 0.20 with shuffled windows and 0.67 with shuffled blocks). Shuffled windows make consensus faster in seven of the eight comparisons, and strong norms raise $\epsc$ less with them in all four cases.


\section{Silence under a deadline: large and fixed groups}\label{sec:deadline}

Section~IV\,F of the main text sums up four sets of runs. They ask whether silence moves the threshold more in large groups or in fixed groups, and how this depends on the time available. All use the calibrated norm, $r=0.3$, $N=500$ and three versions: everyone speaks, random silence with the same speaking share for each agent, and selective silence. The confidence is given as a multiple $f$ of the bound $\sqrt{2/K}$.

\paragraph{Large groups drawn anew.} In the minimal model with all groups of $K=6$, 10 or 20 members ($m=0.05$ or 0.2, 30 runs of up to 3000 rounds per point), a lone outsider is pulled at the bound only when all $K-1$ others are heard, which at a speaking share of about 0.87 happens in about half of such meetings for $K=6$ and in 7\% for $K=20$. For camps that start as points, $\epsc$ with everyone speaking lies at the bound, and silence does not move it, except for $K=20$ and $m=0.2$ ($+0.024$ times the bound). For spread camps, silence raises it by about 0.02 times the bound at $m=0.05$ and by 0.043--0.049 at $m=0.2$, about the same for every $K$ and for both kinds of silence. What grows with $K$ is the slowing near the bound. At 1.02 times the bound, selective silence makes the mean time to consensus 1.29, 1.59 and 2.85 times as long as with everyone speaking for $K=6$, 10 and 20, and random silence 1.21, 1.38 and 2.25 times.

\paragraph{Fixed groups.} With the teams of the full model, all of $K=6$, 10 or 20 members, either replaced in every round ($p=0$) or fixed ($p=1$), with $m=0.01$ or 0.05 (30 runs per point), silence does not move the threshold for camps that start as points, and raises it by 0.002 to 0.033 times the bound for spread camps. The shift does not grow with $K$, and fixed teams give a larger shift than teams drawn anew for $K=6$ and 10 but not for $K=20$. At 1.10 times the bound, the mean time to consensus with fixed teams is 0.98 to 1.28 times as long with silence as with everyone speaking.

\paragraph{The number of bridging meetings.} With fixed teams ($p=1$, $m=0.01$, camps as points, no early stop) we lowered the number of meetings of the bridging teams, through their meeting probability and through the length of the run. With about 200 bridging meetings or fewer, no run merges at any $\varepsilon$ up to twice the bound, whoever speaks. With many more meetings than the merge needs, the camps merge at the bound and silence only slows. In between, silence turns a number of meetings that is just enough into one that is not. For $K=20$ and 300 rounds (about 1750 bridging meetings), 0.85 of the runs merge at the bound with everyone speaking and 0.05 with silence. A merge thus needs on the order of a thousand bridging meetings even with everyone speaking, and what matters is the time available compared with the time the merge needs.

\paragraph{The time available.} Last, we kept the structure fixed ($p=1$, $o=3$, $a=0.5$, $m=0.01$, camps as points, 40 runs of 3000 rounds without early stop per point) and read off, for every time $T$, the value $f_{50}$ at which half of the runs have merged within $T$ (Table~\ref{tab:window}). With everyone speaking, the median merge near the bound needs 1434, 1292 and 1099 bridging meetings for $K=6$, 10 and 20, or 195, 188 and 182 rounds. From $T=700$ on, $f_{50}$ differs between the versions by at most 0.001. In between, silence raises $f_{50}$ by whole missing voices. With $s$ of the $K-1$ other members heard, a lone outsider can be pulled only above $\sqrt{2/(s+1)}$, that is, at 1.095 and 1.225 times the bound for $K=6$ with one and two voices missing, at 1.054 and 1.118 times for $K=10$, and at 1.026, 1.054 and 1.085 times for $K=20$ with one, two and three voices missing. Near the bound ($f=1.005$) the median time to consensus with selective silence is 1.26, 1.54 and 2.93 times that with everyone speaking for $K=6$, 10 and 20, and with random silence 1.11, 1.29 and 1.86 times.

\begin{table}[!htb]
\centering\small
\fitto{\linewidth}{\begin{tabular}{c|ccc|ccc|ccc}
\toprule
 & \multicolumn{3}{c|}{$K=6$} & \multicolumn{3}{c|}{$K=10$} & \multicolumn{3}{c}{$K=20$}\\
$T$ & everyone & random & selective & everyone & random & selective & everyone & random & selective\\
\midrule
150 & -- & -- & -- & -- & -- & -- & 1.145 & 1.225 & --\\
200 & 1.004 & 1.080 & 1.225 & 1.002 & 1.050 & 1.160 & 1.002 & 1.041 & 1.090\\
300 & 0.999 & 0.999 & 1.000 & 0.999 & 0.999 & 1.002 & 0.999 & 1.017 & 1.026\\
400 & 0.998 & 0.998 & 0.998 & 0.997 & 0.998 & 0.999 & 0.998 & 1.002 & 1.015\\
500 & 0.997 & 0.997 & 0.998 & 0.997 & 0.998 & 0.999 & 0.998 & 0.999 & 1.007\\
700 & 0.997 & 0.997 & 0.997 & 0.997 & 0.997 & 0.997 & 0.998 & 0.998 & 0.999\\
1000--3000 & 0.997 & 0.997 & 0.997 & 0.997 & 0.997 & 0.997 & 0.998 & 0.998 & 0.998\\
\bottomrule
\end{tabular}}
\caption{The time available: $f_{50}$, the confidence in units of the bound at which half of the runs have merged within $T$ rounds, with everyone speaking, with random silence with the same speaking share for each agent (random) and with selective silence. --: fewer than half of the runs merge within $T$ at any $f$ up to 1.30. At $T=100$ no run merges. With everyone speaking the value lies just below 1 because the grid has no point between 0.99 and 1.005. Fixed teams ($p=1$, $o=3$, $a=0.5$, $m=0.01$), camps as points, calibrated norm, 40 runs per point.}
\label{tab:window}
\end{table}


\section{Interventions}\label{sec:interventions}

We tested two interventions in the full model with teams that last ($p=0.99$, a mean life of 100 rounds), at $\varepsilon=0.55$, just below the transition, and $m=0.05$. The first intervention, which we call bridging, swaps $B$ members between teams of the two communities, one swap per team and keeping team sizes, either right after the warm-up or 50 rounds later. Swaps are ranked in four ways \citep{Garimella2017,Musco2018}. The first uses the gain they bring to the second smallest eigenvalue $\lambda_2$ of the Laplacian of the meetings (not to be confused with the learning rate $\lambda$), which sets how fast the slowest disagreement disappears near consensus. The second uses the same gain on the pairwise projection of the teams, and the third the same gain with the camps inferred from voiced opinions only, which is what an organizer could observe. The fourth ranks them at random. Every ranked swap is tested in the full model, because contact with the other side can also backfire \citep{Bail2018}. The second intervention reveals the true opinions in the room from a given round on, as an anonymous poll would \citep{Matias2019}, so that members decide and learn from the real share of disagreement among those present.

\begin{figure}[!htb]
\centering
\includegraphics[width=\linewidth]{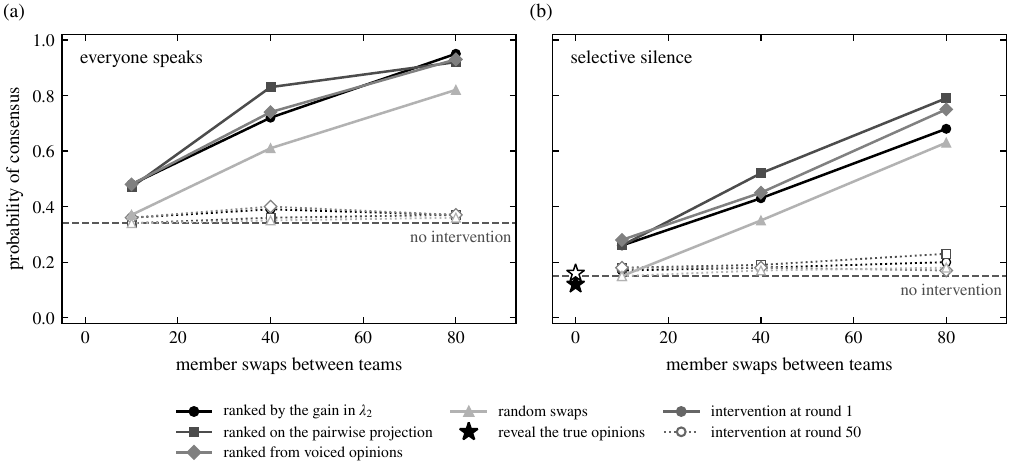}
\caption{Interventions (teams that last, $p=0.99$; $\varepsilon=0.55$, $m=0.05$; 100 runs per point). Probability of consensus after swapping members between teams of the two communities (one swap per team), against the number of swaps, with everyone speaking (a) and with selective silence (b). Swaps are ranked by the gain in $\lambda_2$ of the Laplacian of the meetings, on the pairwise projection, from voiced opinions only, or chosen at random (shades and markers in the legend). Solid lines, filled markers: swaps made at the first round of the main run; dotted lines, open markers: at round 50. Stars: revealing the true opinions in the room, from round 1 (filled) or round 50 (open). Dashed: no intervention.}
\label{fig:interventions}
\end{figure}

Bridges work only when they are made early (Fig.~\ref{fig:interventions}). Made right after the warm-up, 80 swaps raise the probability of consensus from 0.34 to 0.95 with everyone speaking (ranking by $\lambda_2$, against 0.93 from voiced opinions, 0.92 on the projection and 0.82 at random), and from 0.15 to 0.79 with selective silence (ranking on the projection, against 0.75 from voiced opinions, 0.68 by $\lambda_2$ and 0.63 at random). Made 50 rounds later they barely help (0.34--0.40 with everyone speaking, 0.15--0.23 with selective silence), because by then each camp has contracted and the camps are too far apart for the available groups. Selective silence lowers both the starting point and what bridges can reach. It also changes which ranking works best. The ranking by $\lambda_2$, which assumes that everyone is heard, loses most of its lead over random swaps, while a ranking from voiced opinions alone stays close to the best. Revealing the true opinions does not help either. The probability of consensus is 0.12 or 0.16 when the reveal starts at round 1 or round 50, against 0.15 without it. This follows from the setting. The camps really disagree, so the true opinions confirm what people expect. Correcting misperceptions can help when people misjudge a favorable climate, as in pluralistic ignorance \citep{Prentice1993}, but here people are kept silent by real disagreement, not by wrong expectations. Section~\ref{sec:variants} tests this reading. After a start in which everyone expects disagreement, a short poll breaks the lock.

\FloatBarrier
{\footnotesize\setlength{\bibsep}{1pt plus 0.3pt}\bibliographystyle{unsrtnat}
\bibliography{references}}